\documentclass[aps,prd,twocolumn,preprintnumbers,superscriptaddress,nofootinbib,floatfix,longbibliography]{revtex4-2}

\usepackage[T1]{fontenc}
\usepackage{amsmath}
\usepackage{newtxtext,newtxmath}
\usepackage{microtype,graphicx,booktabs}
\usepackage[table]{xcolor}
\definecolor{uclblue}{RGB}{25,54,98}
\definecolor{linkblue}{RGB}{20,70,150}
\usepackage[colorlinks=true,linkcolor=linkblue,citecolor=linkblue,urlcolor=linkblue]{hyperref}
\usepackage{orcidlink}

\makeatletter

\def\p@subsection{}
\newcommand{\subsecprefix}{}
\def\@seccntformat#1{\ifnum\pdfstrcmp{#1}{subsection}=0 \subsecprefix\fi\csname the#1\endcsname.\quad}
\makeatother

\newcommand{\dd}{\mathrm d}
\newcommand{\eps}{\epsilon}
\newcommand{\tr}{\operatorname{Tr}}
\newcommand{\ord}{\mathcal O}

\newcommand{\Aacc}{\mathcal A_{R,33}}
\newcommand{\Bfour}{\mathcal B}
\newcommand{\stat}{\operatorname{stat}}

\newcommand{\HH}{\mathcal H}
\newcommand{\doctitle}{Two-body gravity from self-consistent matching of nonlinear fields}
\hypersetup{pdftitle={\doctitle},
 pdfauthor={Jia Liu, Xiaolin Ma, Xiao-Ping Wang, Jing-Jun Zhang}}

\begin{document}

\preprint{CPTNP-2026-025, KEK-QUP-2026-0024}

\title{\doctitle}

\author{Jia Liu\,\orcidlink{0000-0001-7386-0253}}
\email{jialiu@pku.edu.cn}
\affiliation{School of Physics and State Key Laboratory of Nuclear Physics and Technology, Peking University, Beijing 100871, China}
\affiliation{Center for High Energy Physics, Peking University, Beijing 100871, China}

\author{Xiaolin Ma\,\orcidlink{0009-0007-1994-9493}}
\email{xlmphy@post.kek.jp}
\affiliation{International Center for Quantum-field Measurement Systems for Studies of the Universe and Particles (QUP, WPI), High Energy Accelerator Research Organization (KEK), Tsukuba, Ibaraki 305-0801, Japan}

\author{Xiao-Ping Wang\,\orcidlink{0000-0002-2258-7741}}
\email{hcwangxiaoping@buaa.edu.cn}
\affiliation{School of Physics, Beihang University, Beijing 102206, China}

\author{Jing-Jun Zhang\,\orcidlink{0009-0007-5228-5959}}
\email{zhang\_jingjun@stu.pku.edu.cn}
\affiliation{School of Physics and State Key Laboratory of Nuclear Physics and Technology, Peking University, Beijing 100871, China}

\begin{abstract}
In Einstein gravity, the gravitational field itself gravitates.
We construct the static interaction of two non-spinning point masses
with total mass $M=m_1+m_2$ by matching their nonlinear responses
in a common exterior.
The multipoles generated at either mass form the incident field
at the other.
This static analogue of multiple scattering determines the force
from a single regular field gradient.
In harmonic coordinates, the construction yields rational coefficients
at every order in Newton's constant $G$.
We calculate the potential through $G^{36}$ and obtain an all-order
integral representation at any fixed self-force order.
Three functions of the separation $r$ reproduce the potential
to within 7.124 parts per million for all mass ratios, including
equal masses, when $GM/(rc^2)\leq 0.12$.
For moving masses, the binding energy and pericentre advance
determine two four-loop contributions to the scattering angle
induced by a single gravitational deflection.
We obtain the complete second-order self-force contribution to the
retarded scattering half-angle at sixth post-Minkowskian and sixth
post-Newtonian order.
\end{abstract}

\maketitle

\noindent Even for masses at rest, the gravitational field itself contributes to the interaction. Each successive power of Newton's constant $G$ in the static potential brings another loop in the diagrammatic expansion~\cite{Goldberger:2004jt,Damour:2017ced,Blumlein:2019zku,Brunello:2025gpf}. Individual integrals contain transcendental constants, yet the known coefficients in harmonic gauge are rational. The interaction energy includes contributions from the gravitational field throughout space. The regular field gradient at either mass gives the force.

Recursive calculations of dressed sources organize repeated interactions in the post-Newtonian (PN) expansion~\cite{Kol:2009mj}. On a Schwarzschild background, the coupled linearized field equations with point-source matching yield the first self-force correction to the static potential~\cite{Monteiro:2026xos}. The stationary energy on an exact one-body background gives the same correction to all orders in $G$ and the arbitrary-mass potential through $G^{12}$~\cite{Liu:2026sib}. The second self-force correction is also known to all orders in $G$ in a family of harmonic gauges~\cite{Liu:2026bpp}.

Beyond linear response, two incident multipoles can jointly excite a new multipole at either mass. Its field at the companion changes the very multipoles that induced it. We construct the complete static interaction by matching the nonlinear responses of the two masses in a common exterior. This construction yields rational coefficients at every order in $G$. For moving masses, a single gravitational deflection allows a four-loop constant to survive in the observable scattering angle.
\section{The two-body field from boundary data}
\label{sec:boundary}
We consider two non-spinning point masses A and B, with masses $m_A$ and $m_B$, held at a fixed separation $r$ in Cartesian harmonic coordinates. We prescribe their worldlines and omit the stresses needed to hold them in place. The work required to separate the masses to infinity is $-V$, where $V$ is the static potential in these coordinates. We use unit-weight harmonic gauge fixing and dimensional regularization on the asymptotically flat weak-field branch (Methods~\ref{method:energy}). We set $c=1$.

Write the lapse as $e^\phi=\sqrt{|g_{00}|}$. We first replace the particle energies $m_i e^{\phi_i}$ by linear couplings $J_i\phi_i$, where $\phi_i$ is the value of $\phi$ at mass $i=A,B$ and $J_i$ is the source strength, and denote the stationary interaction energy by $W$. At fixed $J_A,J_B$, stationarity removes the implicit field variation from the auxiliary force $F_J=\partial_r W$. Moving either source outward, with $\mathbf n$ pointing from A to B, gives
\begin{equation}
 F_J=-J_A\,\mathbf n\cdot[\nabla\phi]_{\mathrm{reg},A}
     =J_B\,\mathbf n\cdot[\nabla\phi]_{\mathrm{reg},B}.
 \label{eq:gradient}
\end{equation}
The subscript $\mathrm{reg},i$ denotes the regular part at mass $i$. The gradient acts on the field at fixed source positions. Its regular part contains the nonlinear response of both masses.

\begin{figure*}[!t]
 \centering\includegraphics[width=\textwidth]{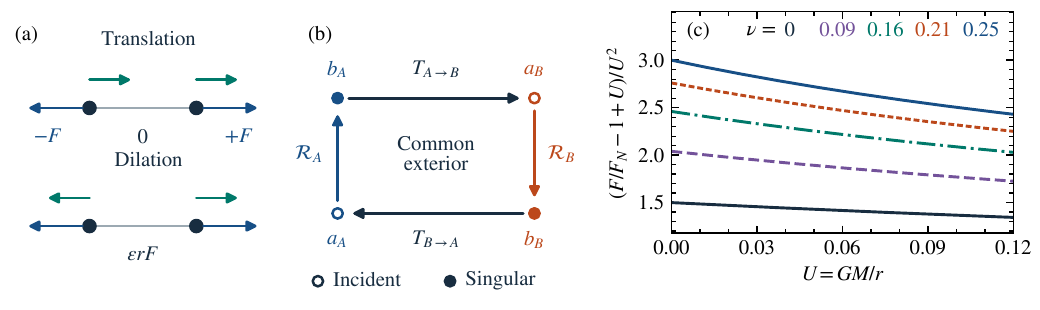}
 \caption{\textbf{From boundary data to the static force.} \textbf{a}, The holding forces (blue) do zero work under a common translation and work $\epsilon rF$ under a fractional dilation $\epsilon$ (green displacements). \textbf{b}, Each response $\mathcal R_i$ maps incident multipoles $a_i$ (open) to singular multipoles $b_i$ (filled). The arrows translate between expansions of the same static field. \textbf{c}, The holding force $F$ in units of $F_N=Gm_A m_B/r^2$, with the two leading terms removed and the remainder divided by $U^2$. Here $U=GM/r$ and $\nu=m_A m_B/M^2$. From bottom to top, $\nu=0,0.09,0.16,0.21,0.25$. The curves use the finite $G^{36}$ series, with $\nu=0$ denoting the probe limit. The error bounds for the potential do not extend to its derivative.}
 \label{fig:fig1}
\end{figure*}

The variation of the original particle energy fixes $J_i=m_i z_i$, with $z_i=e^{\phi_{\mathrm{reg},i}}$ the regularized clock rate. At these stationary source strengths the holding force is $F=F_J$. The total energy $E=m_A+m_B+V$ obeys
\begin{equation}
 \begin{aligned}
 \dd E&=z_A\dd m_A+z_B\dd m_B+F\dd r,\\
 V&=rF+\sum_{i=A,B}m_i(z_i-1).
 \end{aligned}
 \label{eq:energy}
\end{equation}
The mass derivatives are the static counterparts of the redshifts in the first law for circular binaries~\cite{Detweiler:2008ft,LeTiec:2011ab}. The second line follows by scaling both masses and $r$ together. The two holding forces do zero net work under a common translation and work $\epsilon rF$ under a fractional increase $\epsilon$ in separation (Fig.~\ref{fig:fig1}a). The conserved flux through a surface enclosing both masses retains the moment $rF$ even though the net force vanishes (Methods~\ref{method:energy}).

\paragraph{A common exterior}
The scalar gradients of A and B jointly source a spatial metric perturbation $h_{ij}$ through the coupling $h^{ij}\partial_i\phi_A\partial_j\phi_B$, where $\phi_A$ and $\phi_B$ here denote the fields sourced by A and B. The perturbed metric in turn changes $\phi$~\cite{Gilmore:2008gq}. This interaction extends throughout the space between the masses.

In the axisymmetric exterior, the field equations determine the transverse expansion of the fields from their values on each regular segment of the symmetry axis. We combine the axial data of the two centers through an ordered matrix product. At each order in the source strengths, the cross terms involve only known lower-order fields. After subtracting these terms, the remaining poles separate into two sets, one at each center. The condition at infinity fixes the regular part. The point-source conditions then determine the singular multipoles at each center from the field incident upon it (Methods~\ref{method:matching}).

\paragraph{Matching the incident multipoles}
On the axis near either source the field separates into a Taylor series and a sum of poles. Let $a_i$ denote the incident multipoles in the normalized axis expansion at center $i$. At fixed source strength $J_i$, the single-center response $\mathcal R_i$ maps them to the singular multipoles $b_i=\mathcal R_i[a_i]$, including the source monopole.

Both incident fields are initially unknown. The singular field of A is regular at B, where $T_{A\to B}$ re-expands it as $a_B$. Translating the response of B back to A must reproduce the original data multipole by multipole (Fig.~\ref{fig:fig1}b),
\begin{equation}
 a_A=T_{B\to A}\mathcal R_B\bigl[T_{A\to B}\mathcal R_A[a_A]\bigr].
 \label{eq:round}
\end{equation}

This is a static, nonlinear analogue of multiple scattering. The translations are spatial re-expansions of the same field. Each single-center response couples incident multipoles of different angular orders. Repeated translation and response determine the field at both masses self-consistently. To evaluate the field on a particle, we subtract the local self contributions before taking the three-dimensional limit (Methods~\ref{method:matching}).

Each local response carries at least one power of its own source. Each insertion lowers the radial degree of a scalar Taylor mode by at most one, so a mode of degree $k$ needs at least $k-1$ insertions to affect the gradient. Only finitely many round trips and multipoles contribute to any given mass coefficient. At every order, the nonlinear interaction throughout space is determined by matching the local responses of the two masses, without evaluating new two-center volume integrals.
\section{The static potential at all orders}
\label{sec:static}

At fixed masses, integrating the holding force with $V(\infty)=0$ determines the static potential. Define $X=Gm_A/r$ and $Y=Gm_B/r$. Since a term of mass degree $a+b$ scales as $r^{1-a-b}$, the static coefficients $c_{ab}$ satisfy
\begin{equation}
 \begin{aligned}
 GV/r&=\sum_{a,b\ge1}c_{ab}X^aY^b,\\
 [X^aY^b]\,GF&=-(a+b-1)c_{ab}.
 \end{aligned}
 \label{eq:table}
\end{equation}
Brackets extract a coefficient. For linear sources, define the dimensionless source strengths $x_s=GJ_A/r$, $y_s=GJ_B/r$ and the source coefficients $\bar\Gamma_{a,b}=a!\,b![x_s^a y_s^b](-GW/r)$. The auxiliary force then satisfies
\[
 [x_s^a y_s^b]\,GF_J=(a+b-1)\frac{\bar\Gamma_{a,b}}{a!\,b!}.
\]

For any $a,b$, finitely many iterations of equation~(\ref{eq:round}) determine $\bar\Gamma_{a,b}$ and, after conversion to physical masses, $c_{ab}$. Angular projection, multipole translation and the conversion of distances and sources preserve rationality. At a radial resonance the source drives a mode with the same radial power as a free multipole, so the divisor vanishes in three dimensions. We construct a local solution in pure powers of the distance to the source, so the numerator also vanishes. Taking the ratio before the three-dimensional limit gives a finite result. Under the continuation and boundary assumptions of Supplementary Note~\ref{note:rationality}, 
\begin{align}
\bar\Gamma_{a,b},c_{ab}\in\mathbb Q, \nonumber    
\end{align}
at every order. The transcendental constants of individual loop integrals therefore cancel in the static sum. Through $G^{36}$, exchange symmetry reduces the 666 ordered mass monomials to 342 independent coefficients (Supplementary Table~\ref{tab:static}).

At fixed total mass $M=m_A+m_B$, define the reduced mass $\mu=m_A m_B/M$, the symmetric mass ratio $\nu=\mu/M$, the weak-field parameter $U=GM/r$ and the normalized potential $P=-V/(\mu U)$. In units of the Newtonian force $F_N=\mu U/r$,
\begin{equation}
 \frac{F}{F_N}=P+U\partial_U P
 =1-U+\left(\tfrac32+6\nu\right)U^2+O(U^3).
 \label{eq:forceplot}
\end{equation}
The symmetric mass ratio first enters at $U^2$ (Fig.~\ref{fig:fig1}c).

\begin{figure*}[!t]
 \centering\includegraphics[width=\textwidth]{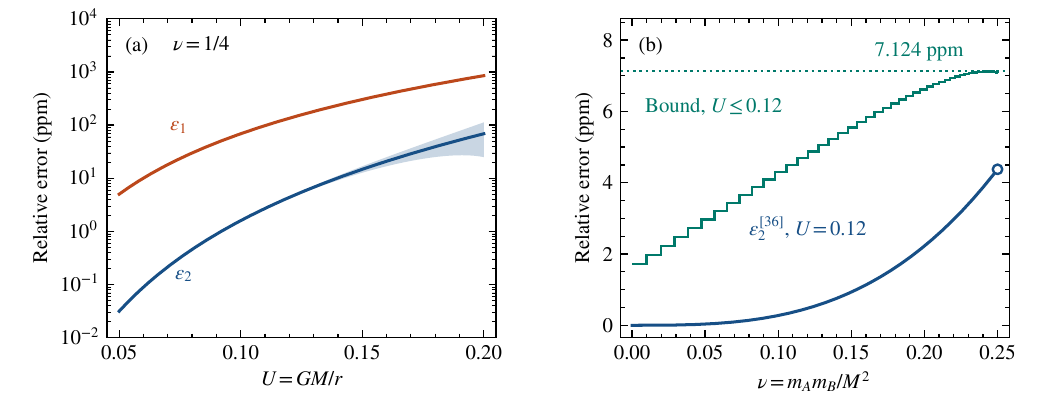}
 \caption{\textbf{Accuracy of the static potential.} \textbf{a}, At equal masses ($\nu=1/4$), the orange and blue curves show the relative errors $\epsilon_1$ and $\epsilon_2$ of the linear and quadratic approximations $\widetilde P_1$ and $\widetilde P_2$ to $P=-V/(\mu U)$, respectively. The shaded bands give pointwise bounds on $\epsilon_1$ and $\epsilon_2$. The curves join the arithmetic midpoints of these intervals. For $0<U\le0.2$, $\epsilon_2<115$ ppm and $\widetilde P_2$ recovers more than $99.21\%$ of the correction to the probe limit, $P-P_0$. \textbf{b}, At $U=0.12$, the blue curve shows the relative error of truncating the $G^{36}$ series at $\nu^2$, normalized by the full finite sum (4.376 ppm at equal masses). Green steps bound $\epsilon_2$ including the infinite remainder over $0\le U\le0.12$ in each of 50 mass intervals. The dotted line gives the uniform bound.}
 \label{fig:fig2}
\end{figure*}

\paragraph{All powers of the background coupling}
Holding $m_A$ and $r$ fixed instead, we expand in the mass ratio $q=m_B/m_A$. By equation~(\ref{eq:energy}), $\partial_{m_B}V=z_B-1$. The regularized clock rate at B gives the entire row of coefficients at self-force (SF) order $n$,
\begin{equation}
 \begin{aligned}
 V/m_B&=\sum_{n\ge0}q^n V_n(X),\\
 V_n(X)&=\frac{[q^n](z_B-1)}{n+1}
 =\sum_{a\ge1}c_{a,n+1}X^{a+n}.
 \end{aligned}
 \label{eq:row}
\end{equation}
The factor $n+1$ comes from differentiating $m_B^{n+1}$. In the probe limit $q\to0$ the Schwarzschild lapse gives $V_0=\sqrt{(1-X)/(1+X)}-1$.

At any fixed SF order $n$, we expand in $J_B$ at fixed $J_A$ and Weyl separation. The explicit factor of $J_B$ in the flux at B lets us compute its singular field at order $j$ from regular data through order $j-1$. We translate this field to A and solve the linearized equations on its exact background with nonlinear sources built from lower orders. Translating the response back to B fixes the regular field and its slopes at order $j$. Legendre generating functions sum the angular modes. After conversion to physical masses and harmonic separation, a finite set of nested integrals represents $V_n$ as a formal series to all orders in $G$ (Supplementary Note~\ref{note:self_force}). By stationarity~\cite{Gonze:1995pra,Bernard:2015njp,Liu:2026sib}, the field through order $q^k$ determines both $V_{2k-1}$ and $V_{2k}$. The second-order field gives 3SF and 4SF.

\paragraph{Three functions of separation}
Exchange of A and B extends $V_0,V_1,V_2$ to every entry with $\min(a,b)\le3$. The first entry outside this set is $c_{44}=-5852/9$ at $G^7$, in agreement with finite-order calculations~\cite{Brunello:2025gpf,Liu:2026sib}. In row $n$, the first coefficient inaccessible by exchange from lower rows is $c_{n+1,n+1}$ at $G^{2n+1}$. Thus $c_{18,18}$ at $G^{35}$ probes static 17SF.

At fixed $M$, we transform the first three rows using $U=(1+q)X$ and $\nu=q/(1+q)^2$. With $P_0(U)=-V_0(U)/U$ as the probe limit, the linear and quadratic approximations are
\[
 \widetilde P_i(U,\nu)=\sum_{k=0}^{i}\nu^k P_k(U),\qquad i=1,2.
\]
The functions $P_0,P_1,P_2$ (Methods~\ref{method:accuracy}) reproduce the transformed coefficients through $G^{36}$ (see Supplementary Fig.~\ref{fig:orders}a for the accuracy at each order). At $\nu=1/4$ and $U=0.12$, including the quadratic term reduces the relative error $\epsilon_i=|P-\widetilde P_i|/|P|$ from about 135 to 4.4 parts per million (ppm) (Fig.~\ref{fig:fig2}a). We bound the remainders of $P$ and $\widetilde P_2$ separately (Supplementary Note~\ref{note:bounds}). Including the infinite remainder gives $\epsilon_2<7.124$ ppm for the potential throughout $0\le U\le0.12$ and $0\le\nu\le1/4$ (Fig.~\ref{fig:fig2}b).

By exchange symmetry, $\nu^k$ cannot enter $P$ before $U^{2k}$ (Supplementary Note~\ref{note:self_force}). Thus $-\mu U\widetilde P_2$ reproduces $V$ through $G^6$. The leading term in $P-\widetilde P_1$ is $46\nu^2U^4/3$. For $\widetilde P_2$ the error starts two powers later. Combining the mass pairs at $G^7$ gives
\begin{equation}
 \begin{aligned}
 {}[U^7\nu^3]\,V/\mu
 &=c_{44}-2c_{53}+2c_{62}-2c_{71}\\
 &=-1520/9,\\
 P-\widetilde P_2&=\tfrac{1520}{9}\nu^3 U^6+O(U^7).
 \end{aligned}
 \label{eq:static6}
\end{equation}
Even at equal masses, $\nu^3=1/64$. The additional factor $U^6$ suppresses the first omitted term at large separations. Restoring $-\mu U$ places this interaction at sixth post-Newtonian order (6PN), alongside $G^6v_{\rm orb}^2$ and $G^5v_{\rm orb}^4$ for orbital speed $v_{\rm orb}^2\sim U$.
\section{From static forces to motion}
\label{sec:motion}
A radial displacement changes the magnitude of the static force. A transverse displacement changes its direction. At long wavelengths these variations fix the relative weights of radial and transverse motion in the overlap between the near and radiation zones. Let $\mathcal R_R$ and $\mathcal R_T$ be the infrared pole residues multiplying the squared radial and transverse relative velocities in the near-zone Lagrangian. At second order in time derivatives we find (Methods~\ref{method:overlap})
\begin{equation}
 \frac{\mathcal R_R}{\mathcal R_T}
 =\frac14\left(\frac{rF'}{F}\right)^2 .
 \label{eq:forceRatio}
\end{equation}
This relation holds in harmonic coordinates before imposing the orbital equations, with $F'=\partial_r F$ at fixed masses. The Newtonian inverse-square law gives equal weights. These poles cancel against those from the radiation zone~\cite{Porto:2017dgs,Foffa:2019yfl}. The finite response also depends on mass currents, acceleration and radiation.

\begin{figure*}[!t]
 \centering\includegraphics[width=\textwidth]{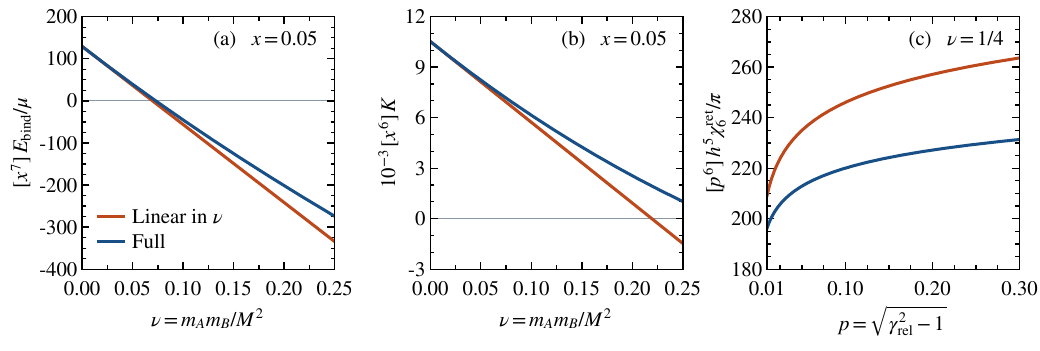}
 \caption{\textbf{Mass-ratio dependence of bound motion and retarded scattering at 6PN.} Orange curves retain terms through first order in $\nu$. Blue curves include all powers of $\nu$. Brackets extract the indicated power while retaining logarithms. \textbf{a,b}, 6PN coefficients of the circular binding energy per unit reduced mass $E_{\rm bind}/\mu$ and pericenter advance factor $K=\Omega_\phi/\Omega_r$ for small radial oscillations at $x=(GM\Omega_\phi)^{2/3}=0.05$. We use the Poincar\'e--Bertrand prescription with the ordinary tail. \textbf{c}, The 6PN coefficient of the rescaled sixth post-Minkowskian scattering half-angle $h^5\chi_6^{\rm ret}/\pi$ at equal masses, with $h=E_{\rm cm}/M$ and $p$ defined in Section~\ref{sec:scattering}. The gap includes both $\nu^2 S_6$ and the cubic term.}
 \label{fig:fig3}
\end{figure*}

\paragraph{Motion of both sources}
At 6PN all velocity-dependent terms in the potential region have $\min(a,b)\le3$. Even on a circular orbit, the transverse mass current sources a vector component of the metric absent at rest. In the near zone we expand in time derivatives and in $m_B$, keeping the exact static background of A~\cite{Pound:2021qin,Cheung:2023lnj,Kosmopoulos:2023bwc}. The metric perturbation $h_{i,s}$ of order $m_B^i$ with $s$ derivatives obeys
\begin{equation}
 \HH_0 h_{i,s}=\mathcal J_{i,s}[\text{lower fields, worldlines}] .
 \label{eq:hier}
\end{equation}
The same zero-frequency Green tensor inverts the second variation $\HH_0$ of the gauge-fixed action at every order. Mass currents and retardation enter the source $\mathcal J_{i,s}$.

A general ordered mass sector has 3, 13 and 52 new independent response functions at two, four and six derivatives, respectively (Supplementary Note~\ref{note:propagator}). At four derivatives, holding each body fixed in turn determines 11 of the 13. A product of the two accelerations vanishes in either test. Accelerating both bodies together supplies the two missing responses. At six derivatives the combined tests leave 15 undetermined. We compute the required orbital projections directly (Supplementary Notes~\ref{note:propagator}--\ref{note:orbit}).

At fixed separation and angular frequency, shifting the rotation center varies the common acceleration while preserving relative motion. For a common acceleration $a$ along the binary axis, the lapse $1+a\xi$ varies with position $\xi$. At fixed field the action per unit time is $S_0+aS_1+a^2S_2+\cdots$. Primes denote field variations at the static two-center solution. The stationary value satisfies
\begin{equation}
 [a^2]S_{\rm stat}=S_2-\tfrac12
 \langle S_1',(S_0'')^{-1}S_1'\rangle .
 \label{eq:acc}
\end{equation}
The lapse $N=1+a\xi$ contributes to $S_1$. At fixed field, the boost of the static field components generates $S_2$ (Supplementary Note~\ref{note:acceleration}). The second term in equation~(\ref{eq:acc}) describes how the induced field acts back on both masses. Expanding $(S_0'')^{-1}$ in $m_B$ reduces it to repeated applications of the one-body Green tensor in equation~(\ref{eq:hier}). For the $G^5m_A^3m_B^3$ interaction at four derivatives, the $\nu^3$ projection of the reduced circular Lagrangian removes pure relative rotation and isolates the common-acceleration response after lower-order subtractions (Methods~\ref{method:projections}).

\paragraph{Circular and radial motion}
For circular motion at angular frequency $\Omega_\phi$, let $x=(GM\Omega_\phi)^{2/3}$. Since the static interaction Lagrangian is $L_{\rm stat,int}=-V$, equation~(\ref{eq:static6}) contributes $+1520/9$ to the coefficient of $\nu^3x^7$ in the reduced circular Lagrangian $L_{\rm circ}/\mu$. Stationarity at fixed frequency lets us evaluate the new 6PN term on the Newtonian circle. Other near-zone terms and the local part of the ordinary tail~\cite{Damour:2014jta,Bini:2020hmy,Brunello:2026mkv} more than offset this contribution. With the Poincar\'e--Bertrand (PB) prescription for the finite contribution of two radiation modes, the local coefficient is approximately $-118.86$ (Supplementary Note~\ref{note:orbit}).

The calculation in Ref.~\cite{Bini:2020nsb} left four 6PN coefficients undetermined in the local effective-one-body (EOB) Hamiltonian~\cite{Buonanno:1998gg}. In the PB prescription, we subtract known orbital contributions from the $\nu^2$ and $\nu^3$ circular projections to determine $a_{72}$ and $a_{73}$, the coefficients of $\nu^2u^7$ and $\nu^3u^7$, in the EOB radial potential $A$, where $u=GM/r_{\rm EOB}$ and $r_{\rm EOB}$ is the EOB radial coordinate. A small radial oscillation at frequency $\Omega_r$ probes the term quadratic in radial momentum and fixes $\bar d_{62}$, the coefficient of $\nu^2u^6$ in the EOB potential $\bar D$ that enters this quadratic term~\cite{Barack:2010ny,LeTiec:2011bk}. Equation~(\ref{eq:exact6pn}) in Methods~\ref{method:radiation} gives all three coefficients analytically. The fourth multiplies a term quartic in radial momentum that drops out of the linearized motion. Its value comes from separate fifth post-Minkowskian matching (Methods~\ref{method:scattering}).

Restoring the nonlocal tail gives the binding energy $E_{\rm bind}$ and pericenter advance factor $K=\Omega_\phi/\Omega_r$ (Fig.~\ref{fig:fig3}a,b). At equal masses and $x=0.05$, terms beyond linear order in $\nu$ change the 6PN coefficient of $E_{\rm bind}/\mu$ from $-334.35$ to $-274.17$. For $K$, the 6PN coefficient changes sign, from $-1472.52$ to $+1019.71$. Including the factor $x^6$, the change in $K$ is $3.89\times10^{-5}$.

In the PB prescription, the $\zeta(3)$ term in $a_{73}$ originates from the finite two-radiation contribution (Supplementary Note~\ref{note:orbit}). By contrast, a four-loop spatial integral for relative motion contributes $\Bfour=\beta(4)+\pi^2\beta(2)/24$ to both $a_{72}$ and $\bar d_{62}$ even before radiation enters, where $\beta$ and $\zeta$ are the Dirichlet beta and Riemann zeta functions. A single gravitational deflection brings the same constant into the scattering angle.
\section{Gravitational deflection and scattering}
\label{sec:scattering}
A small oscillation about a circular orbit probes the interaction to second order in radial momentum. In a close encounter the quartic term also affects the scattering angle. The same local interaction governs bound and unbound motion~\cite{Kalin:2019rwq,Kalin:2019inp}. The radiation tail depends on the history of the orbit~\cite{Cho:2021arx}. A wave emitted before closest approach can influence the outgoing trajectory, so we evaluate the tail along the open orbit.

At fixed incoming center-of-mass energy $E_{\rm cm}$ and angular momentum $J$, we impose no independent incoming radiation. The retarded angle $\chi_{\rm ret}$ is the angle between the incoming and outgoing relative velocities. We use the normalized energy $h=E_{\rm cm}/M$, reduced angular momentum $j=J/(GM\mu)$ and relative momentum parameter $p=\sqrt{\gamma_{\rm rel}^2-1}$, where $\gamma_{\rm rel}$ is the incoming relative Lorentz factor. At fixed $p$ the post-Minkowskian (PM) expansion defines the second-order self-force (2SF) coefficient $S_6$,
\begin{equation}
 \frac{\chi_{\rm ret}}2=\sum_{m\ge1}\frac{\chi_m^{\rm ret}}{j^m},\qquad
 S_6=[\nu^2p^6]\,\frac{h^5\chi_6^{\rm ret}}{\pi}.
 \label{eq:angle}
\end{equation}
The brackets select the 6PM, 6PN term at order $\nu^2$ for fixed $M$, retaining logarithms of $p$.

The new static term in equation~(\ref{eq:static6}) is of order $G^7$ and cannot contribute directly at 6PM. A four-loop term of order $G^5$ reaches 6PM through a single gravitational deflection. With A fixed, the $G^5m_A^3m_B^3$ interaction at four time derivatives has six independent coefficients. For $\Bfour$, $\pi^2\ln2$ and $\zeta(3)$, only two traceless contractions remain, quartic in velocity ($H_4$) and quadratic in acceleration ($H_2$). 

In terms of the relative velocity $\mathbf v$, acceleration $\mathbf a$ and their radial components $v_r$ and $a_r$, with $v=|\mathbf v|$ and $a=|\mathbf a|$, these are
\begin{equation}
 \begin{aligned}
 H_4&=\frac{v^4-10v^2v_r^2+\tfrac{35}{3}v_r^4}{r^5},\\
 H_2&=\frac{a^2-3a_r^2}{r^3}.
 \end{aligned}
 \label{eq:traceless}
\end{equation}

After integration by parts, six differential operators act on a common four-loop kernel that reduces to $1/r$ in three dimensions. Four contain a Laplacian. For momentum-space coefficients regular as the spatial dimension $d$ approaches three, these four operators give only contact terms because $\nabla^2(1/r)=0$ at nonzero separation. A dimensional pole compensates this zero in the pure $\pi^2$ term. For each of $\Bfour$, $\pi^2\ln2$ and $\zeta(3)$, two amplitudes multiplying $H_4$ and $H_2$ reproduce all six coefficients before orbital projection (Supplementary Note~\ref{note:four_loop}).

On a straight path $H_2$ vanishes and $H_4=\tfrac19\,\mathrm d^4(1/r)/\mathrm dt^4$. The third derivative vanishes at both ends of the encounter, so the integral of $H_4$ along the entire path is zero. When gravity bends the trajectory, a time derivative also acts on the velocity. Integration by parts then introduces the Newtonian acceleration and hence one extra power of $G$. The resulting integrand is $GM(v_t^2-2v_r^2)/r^6$, where $v_t$ is the transverse speed. The weight $r^{-6}$ favors closest approach, where $v_r$ vanishes. The integral of $H_4$ is now positive (Methods~\ref{method:scattering} and Supplementary Fig.~\ref{fig:turn}). The two powers of acceleration in $H_2$ delay its contribution until 7PM.

The circular binding energy and pericenter advance weight $H_4$ and $H_2$ differently. Let $E_7=[\nu^2x^7](E_{\rm bind}/\mu)$ and $K_6=[\nu^2x^6]K$ in the prescription of Fig.~\ref{fig:fig3}a,b. The circular coefficient $a_{72}$ enters $E_7$ and $K_6$ with weights $-11/6$ and $-21/2$. Subtracting $63E_7/11$ from $K_6$ removes $a_{72}$. For all three constants this combination also eliminates $H_2$ and isolates the $H_4$ term sampled by a single deflection. For $\mathcal C\in\{\Bfour,\pi^2\ln2\}$, we obtain
\begin{equation}
 [\mathcal C]S_6=\frac5{32}[\mathcal C]\left(K_6-\frac{63}{11}E_7\right).
 \label{eq:boundangle}
\end{equation}
Here $[\mathcal C]$ extracts the coefficient of $\mathcal C$ in our integral basis. For $\zeta(3)$ the same combination on the right gives $680445/1024$. The open-orbit tail adds $-119685/256$, bringing the coefficient to $201705/1024$ (Supplementary Note~\ref{note:scattering}).

The full $S_6$ also depends on lower-order iterations and the quartic radial interaction fixed at 5PM. Combining all near-zone terms with the retarded radiation response gives (Methods~\ref{method:scattering})
\begin{equation}
 \begin{aligned}
 S_6&=-\frac{3518810595}{2097152}\Bfour+\frac{37815}{512}\pi^2\ln2\\
 &+\frac{2478461776226101}{138726604800}-\frac{6137889160013}{3523215360}\pi^2\\
 &-\frac{1741095}{8388608}\pi^4+\frac{201705}{1024}\zeta(3)\\
 &+\frac{6400}{21}\ln2-\frac{30655}{336}\ln(p/2).
 \end{aligned}
 \label{eq:S6}
\end{equation}

At this order, $[p^6]h^5\chi_6^{\rm ret}/\pi$ is a cubic polynomial in $\nu$. For equal masses and $p=0.30$, the terms through first order in $\nu$ give $263.66$, compared with the full result of $231.37$ (Fig.~\ref{fig:fig3}c). Including $\nu^2 S_6$ reduces the relative error from $14\%$ to $0.08\%$. The remaining cubic term contributes only $-0.19$. Direct integration along the open orbit and conversion of the local EOB dynamics to retarded boundary conditions agree term by term in $S_6$. Both calculations use the same near-zone integrals and radiation spectra.
\subsection*{Discussion}
\pdfbookmark[1]{Discussion}{discussion}
Each mass changes the field that its companion sends back to it. Matching the two nonlinear responses determines the static potential. At each order in $G$ only finitely many multipoles and round trips contribute. Under the continuation and boundary assumptions, the harmonic-coordinate coefficients are rational. At fixed self-force order the same construction retains all powers of $G$. Exchange symmetry delays the leading error in $\widetilde P_2$ to order $\nu^3 U^6$. For $U\le0.12$ the relative error is below 7.124 ppm even at equal masses.

Motion introduces special constants whose contributions to observables depend on the orbit. With one mass fixed, the regular four-loop coefficients of $\Bfour$, $\pi^2\ln2$ and $\zeta(3)$ yield only two long-range terms at four time derivatives because $1/r$ is harmonic away from the sources. The $G^5$ velocity term integrates to zero on a straight path.
A single deflection makes it contribute at $G^6$.
The binding energy and pericenter advance fix the coefficients of $\Bfour$ and $\pi^2\ln2$ in $S_6$. The coefficient of $\zeta(3)$ also receives an open-orbit tail contribution. The full $S_6$ provides a benchmark for second-order self-force calculations and EOB models.

In the static problem, the regular field gradient at either mass encodes the nonlinear response of both. In scattering, the deflection angle is sensitive to the entire history of the encounter through the gravitational-wave tail.

\clearpage
\onecolumngrid
\setlength{\tabcolsep}{7pt}
\raggedbottom
\section*{Methods}
\pdfbookmark[1]{Methods}{methods}
\subsection{From the local fields to the two-body energy}
\label{method:energy}
We use minimal point couplings and unit-weight gauge fixing in Cartesian harmonic coordinates. The potential depends on the coordinate choice. We hold the harmonic separation $r$ fixed and select the asymptotically flat weak-field branch without additional point multipoles. We continue the first-derivative action in the spatial dimension $d$~\cite{Blanchet:2003gy,Liu:2026sib}. At each endpoint we remove terms with explicit local charge insertions at generic $d$ before taking the three-dimensional limit. Supplementary Notes~\ref{note:virtual_work} and~\ref{note:rationality} specify the boundary conditions and the continuation used in the point-source variation.

For the lapse $e^\phi=\sqrt{|g_{00}|}$ write the regularized clock rate at mass $i$ as $z_i=\exp(\phi_{{\rm reg},i})$. Following Ref.~\cite{Liu:2026sib}, we replace $m_i e^{\phi_i}$ by $J_i\phi_i$. The auxiliary energy $W$, the stationary energy of the linear sources with isolated self-energies subtracted, obeys $\partial_{J_i}W=\phi_{{\rm reg},i}$. The exponential coupling is recovered by extremizing over $J_i$,
\begin{equation}
 V=\stat_{\{J_i\}}\left\{W+
 \sum_i[J_i-J_i\ln(J_i/m_i)-m_i]\right\}.
 \label{eq:leg}
\end{equation}
The stationarity conditions give $J_i=m_i z_i$. The implicit variation of $J_i$ with $r$ drops out of $\partial_r V$, so $F=(\partial_r V)_{m_A,m_B}=(\partial_r W)_{J_A,J_B}$ at the stationary point. Varying the masses gives $\partial_{m_i}V=z_i-1$. Homogeneity gives equation~(\ref{eq:energy}). With $V(\infty)=0$, integration gives $V=-\int_r^\infty F(s)\,\dd s$.

\paragraph{Conserved current on the exterior surface}
In the axisymmetric exterior, let $(\rho,z)$ be Weyl coordinates~\cite{Weyl:1917rtf}, $Z$ the original harmonic axial coordinate, and $C$ its gauge-fixing multiplier in the first-order action. In three spatial dimensions we combine $\phi$, $Z$ and $C$ in the exterior field matrix
\begin{equation}
 \mathsf M=e^\phi
 \begin{pmatrix}1+CZ&2Z+CZ^2\\C&1+CZ\end{pmatrix}.
\end{equation}
The determinant is $e^{2\phi}$. The exterior equations imply $\partial_i(\rho\,\mathsf J_i)=0$ for $\mathsf J_i=(\partial_i\mathsf M)\mathsf M^{-1}$, with $i=\rho,z$. We define the outward flux $Q=(4\pi)^{-1}\oint\mathsf J_i\,\dd S_i$ in the auxiliary flat space, including the azimuthal integral. For axial positions $Z_A$ and $Z_B$ of the two bodies with $Z_B-Z_A=r$, set $p_A=4GF$ and $p_B=-4GF$. The scalar charge and the variation of the source position fix the flux $Q^{(i)}$ through a small surface enclosing body $i$,
\begin{equation}
 Q^{(i)}_{21}=p_i,\qquad Q^{(i)}_{11}=GJ_i+ Z_i p_i, \qquad Q^{(i)}_{22}=GJ_i- Z_i p_i.
\end{equation}
Conservation gives $Q=Q^{(A)}+Q^{(B)}$. The translation component vanishes, $Q_{21}=0$, while the diagonal entries give
\begin{equation}
 E=\frac{\tr Q}{2G}+\frac{Q_{22}-Q_{11}}{8G}.
\end{equation}
The second term is $rF$, independent of the origin since $p_A+p_B=0$. Supplementary Note~\ref{note:virtual_work} includes the gravitational surface term.
\subsection{Construction of the static potential at all orders}
\label{method:matching}
\paragraph{Matching the two centers}
On a regular axis segment set $\mathsf M_0(z)=\mathsf M(0,z)$. With primes denoting $z$ derivatives, the conserved current of Methods~\ref{method:energy} gives
\begin{equation}
 \mathsf M(\rho,z)=\mathsf M_0+\frac{\rho^2}{4}
 \left(\mathsf M_0'\mathsf M_0^{-1}\mathsf M_0'-\mathsf M_0''\right)+\ord(\rho^4).
 \label{eq:axis}
\end{equation}
This recursion fixes the transverse field for given axis data. To match these data across the common Weyl exterior, remove the flat background and normalize the axial transport matrices $H_A$ and $H_B$ to the identity at infinity~\cite{Cardoso:2017cgi}. The ordered product $H_{AB}=H_BH_A$ gives at total source degree $n$
\begin{equation}
 H_A^{[n]}+H_B^{[n]}=H_{AB}^{[n]}-
 \sum_{k=1}^{n-1}H_B^{[k]}H_A^{[n-k]} .
\end{equation}
The right-hand side involves the combined data and lower orders. The principal parts at A and B fix the two terms on the left. Any ambiguity would be regular everywhere and vanish at infinity, and is therefore zero. The point-source conditions fix the pole coefficients.

We solve the local radial equations before taking $d\to3$. Inverting the Laplacian on $s^{\beta-2}Y_\ell$ at local radius $s$, with $Y_\ell$ the angular harmonic of degree $\ell$, requires division by $(\beta-\ell)(\beta+\ell+d-2)$. At a resonance a vanishing numerator can leave a finite contribution. In the quadrupole example of Supplementary Note~\ref{note:rationality} the result in units of the squared monopole length is $-2/3$. Setting $d=3$ before inversion would give $-2/9$.

Choose a local axial coordinate $w$ with the companion at one. Expanding $(1-w)^{-\ell}$ translates each pole to incident degree $k$ with coefficient $\binom{\ell+k-1}{k}$. Opposite orientations reverse the signs of $C,Z$ and preserve that of $\phi$. We subtract the unit slope of the normalized axial coordinate $\widehat Z$ (Supplementary Note~\ref{note:rationality}) and retain both offsets to recover $r$ from the Weyl separation $D_W$. Iterating equation~(\ref{eq:round}) determines the incident slopes. At B the axial Jacobian gives $F_J=J_B[\partial_w\phi]_{\rm reg}/[\partial_w Z]_{\rm reg}$, with dimensional $Z$ oriented from A to B.

\paragraph{From source strengths to masses}
At fixed total source degree we iterate the two responses, dropping modes that cannot reach a constant or a gradient within the remaining degree (Supplementary Note~\ref{note:rationality}). With the dimensionless source strengths $x_s=GJ_A/r$ and $y_s=GJ_B/r$, define the normalized auxiliary energy $\mathcal W$ and its coefficients by
\begin{equation}
 \mathcal W=-GW/r,\qquad w_{ab}=[x_s^ay_s^b]\mathcal W,\qquad
 \bar\Gamma_{a,b}=a!\,b!\,w_{ab}.
\end{equation}
Equivalently, $\mathcal W=\tr[\mathsf{K}(x_s)\mathsf{K}(y_s)]$, where $\mathsf{K}$ acts by pullback on functions and differential forms. An alternating sum over form degrees cancels the fixed-point Jacobian (Supplementary Note~\ref{note:rationality}). We evaluate the coefficients by matching directly. Only even total source degrees occur in $\mathcal W$. The mass conversion generates the even powers of $G$ from lower orders~\cite{Foffa:2019hrb,Brunello:2026anu}.

\paragraph{The mixed scalar and spatial metric interaction}
The H diagram couples the scalar gradients of the two sources through a spatial metric perturbation. In the matched gradient, the conversion from Weyl to harmonic separation multiplies the leading $x_sy_s$ by $1+4x_sy_s+\cdots$, and the inverse axial Jacobian by $1+2x_sy_s+\cdots$. At this order
\begin{equation}
 [x_s^2y_s^2]\,GF_J=4+2=6,\qquad w_{22}=6/3=2,\qquad \bar\Gamma_{2,2}=2!\,2!\,w_{22}=8 .
\end{equation}
Expressing the source strengths in terms of the masses adds $[X^2Y^2]x_sy_s=3$ from the leading interaction (Supplementary Note~\ref{note:rationality}). The physical force coefficient is 9, giving $c_{22}=-3$ by equation~(\ref{eq:table}).

For $X=Gm_A/r$ and $Y=Gm_B/r$, start at $(x_s,y_s)=(X,Y)$ and iterate the stationarity conditions of equation~(\ref{eq:leg}) with $\mathcal W_x=\partial_{x_s}\mathcal W$ and $\mathcal W_y=\partial_{y_s}\mathcal W$,
\begin{equation}
 x_s=Xe^{-\mathcal W_x},\qquad y_s=Ye^{-\mathcal W_y},\qquad
 c_{ab}=\frac1b[X^aY^b](y_s-Y).
\end{equation}
Each update fixes at least one more total degree. Through degree eight, the direct $-1304/9$ and the lower-order contribution $-4548/9$ give $c_{44}=-5852/9$.

\paragraph{Construction at fixed self-force order}
At fixed $J_A,D_W$ the heavy scalar on the exterior axis is $-\operatorname{artanh}(X_s/w)=-X_s\int_{-1}^1\dd t/[2(w-X_s t)]$, where $X_s=GJ_A/D_W$ and $w$ is measured from A in units of $D_W$. We keep this dependence exact while expanding in $J_B$. At each order the same static inverse acts on sources from lower orders. After translation and endpoint matching we re-expand at fixed $X$ and $q=m_B/m_A$. Equation~(\ref{eq:row}) then gives a finite sequence of nested integrals for each $V_n$, interpreted as a formal series to all orders in $G$ (Supplementary Note~\ref{note:self_force}).

For a parameter $\alpha$, let $\Gamma(\alpha)=S[g_*(\alpha),\alpha]$, where $g_*$ is the stationary field and subscripts on $S$ denote derivatives, with $S_g=0$ at fixed boundary data. After gauge fixing and removal of zero modes, differentiating the field equation gives
\begin{equation}
 \Gamma'=S_\alpha,\qquad
 \Gamma''=S_{\alpha\alpha}-S_{\alpha g}(S_{gg})^{-1}S_{g\alpha}.
 \label{eq:station}
\end{equation}
A field error of order $q^{k+1}$ changes the stationary action only at order $q^{2k+2}$ after elimination of the auxiliary sources. Thus $V_n$ requires the field through $\lceil n/2\rceil$, including the surface terms in the action. The same argument applies to a stationary orbit with fixed boundary data. Retarded propagation requires a separate boundary condition.
\subsection{Three functions of separation and their accuracy}
\label{method:accuracy}
To evaluate $\widetilde P_i$ put $t=U$, $D=1-t^2$, $L=\operatorname{artanh}t$, $\rho=e^{-L}$, $b=1-tL/3$ and $y=t^2/D$. Define $S(0)=T(0)=0$ with $S'=L/(t\sqrt D)$ and $T'=L/(tD)$. The convergent series $Y(y)=\sum_{j\ge1}a_j y^j$ has $a_1=1/3$ and $a_{j+1}=-8j^3a_j/[(2j-1)(2j+1)(2j+3)]$. Only $Y'$ denotes a derivative with respect to $y$. The remaining primes denote derivatives with respect to $t$. Define
\begin{equation}
\begin{aligned}
 g&=4t^2 b/D^2,\qquad a=g-t/D^2,\\
 H&=\frac{2t+4t^2(t/D-L)}{D^2}+\frac{24t^3(4b^2-2t^2 b/3)}{D^4}
 +\frac{16t^3}{D^3}\left[1-\left(2+\frac{8t^2}3\right)\frac Lt+tT+\frac{tS}{\sqrt D}+2(Y+yY')\right],\\
 c&=H-3tg'/D+6t^3/D^4+t/D^3,\qquad
 d_1=\rho-1,\quad d_2=-\rho^2a/2,\quad d_3=\rho^3(3a^2-c)/6 .
\end{aligned}
\end{equation}
The change from $V/m_B$ to $V/\mu=(1+q)V/m_B$ and from $X$ to $U=(1+q)X$ produces the derivative terms in
\begin{equation}
 P_0=-d_1/t,\qquad P_1=P_0+d_1'-d_2,\qquad
 P_2=2P_1+t(-d_1''/2+d_2'-d_3).
 \label{eq:three}
\end{equation}
We take continuous limits at removable endpoints. Define the weak-field coefficients $p_N(\nu)=[U^N]V/\mu$ and the recovered fraction $C_2=(\widetilde P_2-P_0)/(P-P_0)$ of the correction to the probe limit, away from zeros of the denominator. For $P=-\sum_{N\ge1}U^{N-1}p_N(\nu)$, write $P^{[m]}$ for the sum through $N=m$. The series for $d_1,d_2,d_3$ agree with 36, 35 and 34 ordered mass coefficients, respectively (Supplementary Note~\ref{note:bounds}). The error estimate uses these explicit functions and bounds on their tails. The bound does not require equality of the Taylor coefficients beyond these orders.

\begin{center}
\begin{tabular}{@{}lll@{}}
\toprule
Mass ratio & Domain & Result on the weak-field branch\\
\midrule
$|\nu|\le0.251$ & $|U|\le0.100$ & Analytic, $|P|<1.5$\\
$0\le\nu\le1/4$ & $0\le U\le0.1515$ & Continuation along the positive real axis\\
$0\le\nu\le1/4$ & $0\le U\le0.12$ & $\epsilon_2<7.124$ ppm\\
$\nu=1/4$ & $0<U\le0.2$ & $\epsilon_2<115$ ppm, $C_2>99.21\%$\\
\bottomrule
\end{tabular}
\end{center}
The first row covers a complex domain, and the second covers the real axis only. For $U\le0.12$ we compare $P^{[11]}$ with the degree-35 expansion of $\widetilde P_2$ on each mass interval and bound both remainders before division. At equal masses a stronger estimate extends the result to $U=0.2$ (Supplementary Note~\ref{note:bounds}). At this endpoint the finite series gives $(\widetilde P_2-P_0)/(P^{[36]}-P_0)\simeq99.53368\%$. The interval bound in the table also covers the uncomputed powers.
\subsection{Near-zone expansion and radiation overlap}
\label{method:overlap}
We assign a formal factor $e$ to each time derivative, so velocities are of order $e$ and accelerations of order $e^2$. Translating the spatial coordinates with body A induces a convective derivative. We expand the field equations of the gauge-fixed gravitational and worldline actions about the static one-body metric of A. To construct $\mathcal J_{i,s}$ in equation~(\ref{eq:hier}), we set $h_{i,s}=0$ and take minus the coefficient of $m_B^i e^s$ in the field equations. Time derivatives act on lower-order fields, source positions, and moving integration boundaries.

For each angular momentum, the Green tensor decomposes into five sectors. The time-even metric perturbations decompose into scalar, vector, and tensor harmonics, and the time-odd shift has longitudinal and transverse vector components~\cite{Martel:2005ir,Ishibashi:2011ws,Hui:2020xxx}. We retain the full gauge-fixed operator for prescribed worldlines. Matching to the point-source branch fixes the regular and singular solutions at the endpoints. In particular, the transverse mass current in a circular orbit sources a time-odd perturbation absent in the static solution.

\paragraph{Matching the near and radiation zones}
In $d=3+\eps$ spatial dimensions, let $\kappa=d-2$. We introduce radiation-zone coordinates $\mathbf Y=e\mathbf x$ and expand the near-zone sources in multipole moments. The wave kinetic term in the action scales as $e^{2-d}$, so each radiation propagator contributes a factor $e^\kappa$. For $\ell_w$ such propagators we retain $e^{\ell_w\eps}$ until the poles cancel. We Taylor expand the incident wave about the binary and subtract the common expansion of the two regions~\cite{Porto:2017dgs,Foffa:2019yfl}. We remove isolated worldline terms with the same subtraction. For the bare conservative action we take the real part of the sum of classical contributions with Feynman propagation on a single history. Finite matching also requires the local counterterms and the radiation boundary conditions.

For the stationary action we keep at least one member of every pair of field orders whose product can contribute. Supplementary Note~\ref{note:propagator} derives the truncation in the two regions. The multipole expansion recovers the circular binding-energy logarithms at 4PN and 5PN~\cite{Bernard:2016wrg,Foffa:2019eeb,Blanchet:2019rjs,Blanchet:2023bwj}.

\paragraph{The force and the overlap}
For the static Lagrangian $f=-M-V$, the time and distance rescalings in a uniform metric give the two incident-field vertices in Supplementary Note~\ref{note:propagator}. With relative velocity $\mathbf v=\mathbf v_B-\mathbf v_A$, $F^\prime=\partial_r F$ at fixed masses, $v_r=\mathbf n\cdot\mathbf v$ and $v_t^2=|\mathbf v|^2-v_r^2$, the near-zone infrared residue in the Lagrangian is
\begin{equation}
 \mathcal R_R v_r^2+\mathcal R_T v_t^2
 =G^2\left(M+V-\frac{rF}{3}\right)\left[(rF')^2v_r^2+4F^2v_t^2\right].
 \label{eq:res}
\end{equation}
Using $c_{31}=c_{13}=-1/2$ and $c_{22}=-3$ gives $V/\mu=-U+U^2/2-(1/2+2\nu)U^3+O(U^4)$. It follows that $rF/(\mu U)=1-U+(3/2+6\nu)U^2+O(U^3)$. Taking the ratio before expanding in $\nu$ gives
\begin{equation}
 \frac{\mathcal R_R}{\mathcal R_T}=\frac14\left(\frac{rF'}F\right)^2
 =1-U+\left(\frac94+12\nu\right)U^2+O(U^3).
 \label{eq:force}
\end{equation}
The mixed coefficient $c_{22}$ enters the $12\nu$ term through the derivative of the force. The spatial logarithm from this overlap is distinct from a local ultraviolet divergence at a particle.

At two, four and six derivatives the general ordered sector contains 3, 13 and 52 independent functions. Fixing each body in turn and adding common motion leaves 15 undetermined at six derivatives. We project directly onto the required orbits (Supplementary Notes~\ref{note:propagator}--\ref{note:four_loop}).
\subsection{From field responses to orbital projections}
\label{method:projections}
For a potential-region term at $(4n+2)$PN, the mass degree is at most $4n+4$. Suppose the order-$n$ off-shell fields about both bodies are known for accelerated worldlines in the same gauge-fixed action, together with the required orbital perturbations. Stationarity supplies rows with $\min(a,b)\le 2n+1$. The only missing pair is $(2n+2,2n+2)$, which is static. Extending this count to the potential region with the ordinary tail requires the static solution and consistent tail matching. The general finite two-radiation contribution requires a separate calculation.

At fixed $r$ and $\Omega_\phi$ we displace the midpoint by a signed distance $\sigma r$ from the rotation center. This changes the common acceleration while preserving the relative motion. Removing $G^5m_A^3m_B^3(r\Omega_\phi)^4/r^5$ from the direct four-derivative term leaves an even polynomial $F^{33}_4=c_0+c_2\sigma^2+c_4\sigma^4$ by exchange symmetry. Dividing by $\mu$ supplies a factor $\nu^2$ at fixed $M$. The Newtonian center of mass gives $\sigma^2=1/4-\nu$, so
\begin{equation}
 [\nu^3]\,\nu^2 F^{33}_4=-c_2-\tfrac12c_4 .
 \label{eq:select}
\end{equation}
Pure relative rotation, $c_0$, drops out. An instantaneous boost removes the midpoint velocity while leaving its acceleration. Once the static and two-derivative terms are known, the remaining contribution measures the response to common acceleration.

Normalize the symmetric interaction by $m_A^3m_B^3(g_d/r^\kappa)^5$, with $\kappa=d-2$ and $g_d$ the normalized $d$-dimensional coupling of Supplementary Note~\ref{note:virtual_work}, with $g_d\to G$ as $d\to3$. Let $S$ and $K_c$ be its static and quadratic velocity coefficients at the midpoint, and let $\Aacc$ denote the coefficient of the squared dimensionless common acceleration. Set $v_{\rm circ}=r\Omega_\phi$ and $\gamma_c=(1-\sigma^2v_{\rm circ}^2)^{-1/2}$. In the instantaneous rest frame of the midpoint the relative transverse speed is $\gamma_c^2v_{\rm circ}$ and the midpoint acceleration $a_*$ satisfies $ra_*=-\gamma_c^2\sigma v_{\rm circ}^2$. The conversion from proper to coordinate time gives the normalized interaction $F^{33}$, through fourth order,
\begin{equation}
 F^{33}=S/\gamma_c+\gamma_c^3(K_cv_{\rm circ}^2+\Aacc\sigma^2v_{\rm circ}^4)+c_0v_{\rm circ}^4+O(v_{\rm circ}^6).
 \label{eq:boost}
\end{equation}
Expanding in $v_{\rm circ}$ gives $c_4=-S/8$ and $c_2=3K_c/2+\Aacc$. With $S=141/4$, the response in equation~(\ref{eq:acc}), after restoring the physical masses, is
\begin{equation}
 \Aacc=-\frac{242}{9\eps^2}+\frac{37777}{135\eps}+\frac{11443427}{10800}-\frac{2663}{24}\pi^2+O(\eps).
\end{equation}
Together these terms give $-c_2-c_4/2=S/16-3K_c/2-\Aacc$ in equation~(\ref{eq:select}). Differentiating the same diagrams with respect to the position of the rotation center gives this combination directly (Supplementary Note~\ref{note:acceleration}).

At $x=(GM\Omega_\phi)^{2/3}$ we use the two circular projections $P_j^{\rm circ}$ and the projection $R_2$ of the ratio of radial to azimuthal frequencies,
\begin{equation}
 \begin{aligned}
 P_j^{\rm circ}&=[x^7\nu^j]\,L_{\rm circ}/\mu\quad(j=2,3),\\
 R_2&=[x^6\nu^2]\,\Omega_r/\Omega_\phi .
 \end{aligned}
 \label{eq:orb}
\end{equation}

For the quadratic mass projection, a shift from A to the Newtonian center of mass costs another power of $\nu$ in this sector. We can fix A to evaluate the circular amplitude $C$ and the quadratic radial amplitude $E_{\rm ep}$ of Supplementary Note~\ref{note:four_loop} by reduction to four-loop propagator integrals~\cite{Ruijl:2017cxj}. At fixed $\Omega_\phi$ we vary the radius and the rotation center, then eliminate the azimuthal and center-velocity harmonics in the radial oscillation. The vanishing of the remaining quadratic coefficient determines $\Omega_r/\Omega_\phi$, equal to $\sqrt{2-\kappa}$ at Newtonian order. In $(P_2^{\rm circ},P_3^{\rm circ},R_2)$, the dependence on the new finite parts is $(C_0,-\mathcal A_0,C_0-2E_0)$, where the subscript zero selects $\eps^0$ in $C,\Aacc,E_{\rm ep}$. The circular radius shift contributes $C_0$ to the last entry. Supplementary Notes~\ref{note:four_loop}--\ref{note:inversion} give the other sectors and lower-order iterations needed in the inversion.

The transverse and longitudinal inertias of an auxiliary accelerating pair with opposite-sign masses test the local dynamics at 3PN (Supplementary Note~\ref{note:acceleration}). For radiation we use the positive-mass orbit.
\subsection{Radiation matching and inversion at 6PN}
\label{method:radiation}
We subtract the same nonlocal tail in harmonic coordinates on both sides of the matching, using a time finite part at $2r$ and the reference length $GM/x$~\cite{Brunello:2026mkv}. In the order of equation~(\ref{eq:orb}), the near-zone and ordinary-tail residues obey
\begin{equation}
 {\rm Res}_{\rm near}=\left(\frac{41581}{315},\frac{1472}{45},-\frac{443782}{105}\right)
 =-{\rm Res}_{\rm tail}.
\end{equation}
We fix the finite local contribution using the incoming straight-line PB projection at fixed relative momentum and impact parameter. We retain the local polynomial through the required PM orders and iterate the 5PN terms on the 1PN orbit. Supplementary Note~\ref{note:orbit} gives the polynomial and the treatment of the free endpoint. A different choice of the radiative memory held fixed in the variation can move a finite term between the local generating function and the explicit radiation reaction. The two changes cancel in the retarded motion.

In the minimal local EOB representation~\cite{Bini:2020nsb,Bini:2020wpo,Porto:2026fsd}, let $u=GM/r_{\rm EOB}$, $j=J/(GM\mu)$ the reduced angular momentum and $p_r$ the reduced radial momentum. The coefficients $a_{7j}$ multiply $\nu^ju^7$ in $A$, and $\bar d_{62}$ multiplies $\nu^2u^6$ in $\bar D$. The squared reduced effective energy is $\gamma^2=A(1+j^2u^2+A\bar D p_r^2+Q_{\rm EOB})$, where $Q_{\rm EOB}=O(p_r^4)$ collects the terms beyond quadratic order in $p_r$. Denote by hats the local projections after subtraction of known lower-order terms. The circular condition and the linearized radial Hamiltonian give
\begin{equation}
 2\widehat P_2^{\rm circ}=-a_{72},\qquad
 2\widehat P_3^{\rm circ}=-a_{73},\qquad
 2\widehat R_2=21a_{72}+\bar d_{62}.
 \label{eq:invert}
\end{equation}
The factor 21 comes from two derivatives of $u^7$ and the Newtonian slope of $A$. Supplementary Note~\ref{note:inversion} gives the subtraction terms. The three local coefficients in this prescription are
\begin{equation}
\begin{aligned}
 a_{73}={}&\frac{5385697}{3780}-\frac{59181}{512}\pi^2+\frac{9583}{240}\zeta(3),\\
 a_{72}={}&-\frac{12144510127259}{2167603200}+\frac{209671895323}{495452160}\pi^2
 +\frac{2531913}{131072}\pi^4\\
 &+\frac{268531}{320}\zeta(3)+\frac{4745}{24}\pi^2\ln2-\frac{100974643}{32768}\Bfour,\\
 \bar d_{62}={}&-\frac{30891757948103}{309657600}+\frac{12877982915}{1572864}\pi^2
 +\frac{348219}{131072}\pi^4\\
 &-\frac{136089}{16}\zeta(3)-\frac{7563}{8}\pi^2\ln2+\frac{703762119}{32768}\Bfour .
\end{aligned}
\label{eq:exact6pn}\end{equation}

The local coefficients include the local part of the ordinary tail. For the bound observables in Fig.~\ref{fig:fig3} we restore its nonlocal part once, after the local inversion (Supplementary Notes~\ref{note:orbit} and~\ref{note:inversion}).
\subsection{From the local dynamics to retarded scattering}
\label{method:scattering}
\paragraph{A single deflection}
We factor $G^5m_A^3m_B^3$ out of the fixed-A interaction. For each constant $\mathcal C$ below, the six coefficients of Supplementary Note~\ref{note:four_loop} reduce to $A_4H_4+A_2^{(a)}H_2$ in equation~(\ref{eq:traceless}), with velocity amplitude $A_4$ and acceleration amplitude $A_2^{(a)}$. Write $D_{\mathbf u}=\mathbf u\cdot\nabla$ at fixed $\mathbf u$. The boundary term $D_{\mathbf v}^3(1/r)$ vanishes at both ends. Integrating its time derivative and inserting the Newtonian acceleration gives
\begin{equation}
 \int H_4\,\dd t=-\frac13\int D_{\mathbf a}D_{\mathbf v}^2(1/r)\,\dd t
 \simeq GM\int\frac{v_t^2-2v_r^2}{r^6}\,\dd t
 \simeq\frac{3\pi GMv_\infty}{16b_{\rm imp}^5}.
\end{equation}
The last two expressions retain the first deflection, with incoming speed $v_\infty$ and impact parameter $b_{\rm imp}$. Varying the action by $-\partial_J/2$ at fixed energy gives $15A_4/32$ in the half-angle normalization of equation~(\ref{eq:angle}). The circular and radial projections give $[\mathcal C](E_{\rm ep}-11C)=3A_4/2$. In both cases the term quadratic in the acceleration drops out.
\begin{center}
\begin{tabular}{@{}lrrrr@{}}
\toprule
$\mathcal C$ & $A_4$ & $A_2^{(a)}$ & $15 A_4/32$ & $[\mathcal C] S_6$\\
\midrule
$\Bfour$ & $-234587373/65536$ & $-10486313/4096$ & $-3518810595/2097152$ & $-3518810595/2097152$\\
$\pi^2\ln2$ & $2521/16$ & $3077/24$ & $37815/512$ & $37815/512$\\
$\zeta(3)$ & $45363/32$ & $15325/16$ & $680445/1024$ & $201705/1024$\\
\bottomrule
\end{tabular}
\end{center}
For the bound-orbit combination $\mathcal{K}_6=K_6-63E_7/11$ we obtain $15A_4/32=5[\mathcal C]\mathcal{K}_6/32$. The open-orbit tail adds $-119685/256$ to the $\zeta(3)$ coefficient. The $\pi^4$ term in $S_6-5\mathcal{K}_6/32$ comes from an iteration of the 3PN interaction (Supplementary Notes~\ref{note:inversion} and~\ref{note:scattering}).

At fixed incoming charges $h^2=1+2\nu(\gamma_{\rm rel}-1)$ and $b_{\rm imp}/(GM)=jh/p$. The quartic term in $Q_{\rm EOB}$ proportional to $\nu^2u^5p_r^4$ has coefficient $q_{45}^{(2)}=413903\pi^2/128-1671323279/50400$ from the 5PM local matching. For the 5PM potential and the nonlocal terms see Refs.~\cite{Bern:2025wyd,Porto:2026eae}. The 6PM projection in the minimal local prescription contains $-5(\bar d_{62}+3q_{45}^{(2)})/64$ in addition to lower-order terms. Scattering therefore requires $q_{45}^{(2)}$ in addition to the orbital projections in equation~(\ref{eq:invert}).

\paragraph{Matching on the open orbit}
We first calculate with bare interactions. Before eliminating accelerations we separate terms with an original vertex at order $G^5$ or above (H) from the remaining iterations (L) and denote their near-zone contributions by $P_H$ and $P_L$. We include the response of the orbit at fixed incoming charges. In units of $GM$, set $\Lambda=\ln[2j/(pr_0)]$, with $r_0$ the auxiliary length. Write $F_{62}^j$ for the near-zone finite coefficient after removing the overlap $W_{\rm ov}$ in the normalization of equation~(\ref{eq:angle}). We obtain
\begin{equation}
\begin{aligned}
 W_{\rm ov}&=\frac{30655}{1344}\left(-\frac2\eps+12\Lambda\right),&
 P_L+P_H&=F_{62}^j-W_{\rm ov}+O(\eps),\\
 \Delta_{\rm ext}&=W_{\rm ov}+C_{\rm tail}+\mathcal H+R_{\rm ret}+D_4+D_5+O(\eps),&
 S_6&=[\eps^0](P_L+P_H+\Delta_{\rm ext}).
\end{aligned}
\label{eq:assembly}
\end{equation}
Here $\Delta_{\rm ext}$ is the total exterior contribution, $C_{\rm tail}$ is the local finite conversion of the ordinary tail, $\mathcal H$ its history integral~\cite{Bini:2020rzn}, $R_{\rm ret}$ the retarded two-radiation contribution~\cite{Brunello:2026mkv}, and $D_4,D_5$ the responses to fourth- and fifth-order tail losses~\cite{Brunello:2026mkv,Brunello:2026gii}. The auxiliary length cancels, leaving $-30655\ln(p/2)/336$ in equation~(\ref{eq:S6}). A separate calculation starts from the PB local angle, removes its two-radiation terms including the free endpoint, and adds the same physical history and retarded contributions. Supplementary Note~\ref{note:scattering} compares the two results before and after adding the common terms.

In the 5PM amplitude a polynomial in momentum transfer has support only at contact. A dimensional pole multiplying a shifted power can leave a long-range logarithm~\cite{Bern:2026oqp}. Supplementary Note~\ref{note:scattering} compares our angle convention with the 5PM relative angle of Ref.~\cite{Bern:2026ygf}.

\paragraph{Consistency of the orbital and scattering calculations}
The near-zone and ordinary-tail poles cancel separately in each of the three orbital projections. The two calculations of $S_6$ agree in every constant and logarithmic term. They use the same reduced integrals and loss spectra but differ in how the local dynamics is matched to the retarded solution.

\subsection*{Data availability}
Supplementary Table~\ref{tab:static} lists the exact coefficients $c_{ab}$ through $G^{36}$. Equation~(\ref{eq:table}) gives the static force used in Fig.~\ref{fig:fig1}c. Supplementary Notes~\ref{note:self_force} and~\ref{note:bounds} describe the mass expansion and the interval bounds used in Fig.~\ref{fig:fig2}.

Supplementary Notes~\ref{note:orbit}, \ref{note:inversion} and~\ref{note:scattering} give the orbital projections and the contributions to the retarded scattering angle. The curves in Fig.~\ref{fig:fig3} follow by expanding the full binding energy, pericenter advance and rescaled angle in $\nu$ and truncating at the indicated order.

\subsection*{Acknowledgments}
The work of J.L. was supported by the National Natural Science Foundation of China under Grants No.~12235001 and No.~12475103, and by the State Key Laboratory of Nuclear Physics and Technology under Grant No.~NPT2025ZX11.
The work of X.M. was supported by the World Premier International Research Center Initiative (WPI), MEXT, Japan.
The work of X.P.W. was supported by the National Natural Science Foundation of China under Grant No.~12375095 and by the Fundamental Research Funds for the Central Universities.
Large language models were used under the authors' direction to assist in developing the proofs and editing the manuscript. The authors take full responsibility for the results and the final manuscript.

\subsection*{Note added}
While we were completing this work, two exact results for the static potential at second self-force order appeared~\cite{Liu:2026bpp,Monteiro:2026vgu}. In standard harmonic gauge, both agree with all 34 coefficients of \(V_2\) that we computed through \(G^{36}\). 

\clearpage
\section*{Supplementary Material}
\pdfbookmark[1]{Supplementary Material}{supplementarymaterial}
\setcounter{subsection}{0}
\renewcommand{\theHsubsection}{supp.\arabic{subsection}}
\renewcommand{\subsecprefix}{Supplementary Note }
\newcommand{\subnote}[1]{\paragraph{#1}}
\setcounter{equation}{0}
\renewcommand{\theequation}{S\arabic{equation}}
\renewcommand{\theHequation}{S.\arabic{equation}}
\setcounter{figure}{0}
\renewcommand{\thefigure}{S\arabic{figure}}
\renewcommand{\theHfigure}{S.\arabic{figure}}

\noindent We use $c=1$, $M=m_A+m_B$, $\mu=m_A m_B/M$, $\nu=\mu/M$, $U=GM/r$, $q=m_B/m_A$ and $X=Gm_A/r$. The static interaction energy $V$ excludes the two rest masses. The original harmonic separation is $r$ and the holding force is $F=\partial_r V$. Brackets extract coefficients at fixed values of the other expansion variables. The order $n$PN counts powers of the squared orbital velocity relative to the Newtonian term, and $n$PM counts powers of $G$. We expand the static potential $V/m_B$ in $q$ at fixed $m_A$ and $r$. For the normalized observables at fixed $M$, we label the coefficient of $\nu^n$ by $n$SF. EOB stands for effective one-body and PB for Poincar\'e--Bertrand.
\subsection{Virtual work on a surface enclosing both masses}
\label{note:virtual_work}
\subnote{Point-source prescription}
We use $d=3+\eps$ spatial dimensions, $\kappa=d-2$, and harmonic gauge fixing with weight $\lambda=1$. With signature $+---$, the static metric is
$\dd s^2=e^{2\phi}\dd t^2-e^{-2\phi/\kappa}\gamma_{ij}\dd X^i\dd X^j$.
Here $\gamma_{ij}$ is positive definite. In the original harmonic Cartesian coordinates $X^i$, the energy for auxiliary sources $J_i$ is
\begin{equation}
 E_J=\frac{1}{16\pi G_d}\int\dd^d X\sqrt{\gamma}
 \left[-R[\gamma]+\frac{\kappa+1}{\kappa}|\nabla\phi|_\gamma^2
 +\frac12\gamma_{ij}\Gamma^i\Gamma^j\right]
 +\sum_i J_i\phi_i+E_{\partial}.
\end{equation}
Here $\Gamma^i=\gamma^{jk}\Gamma^i_{jk}$, and $E_{\partial}$ converts the curvature term to the first-derivative convention. Subtracting scaleless self-energies from the stationary value gives $W$. With $G_d$ the gravitational coupling and $\Omega_{d-1}$ the area of the unit $(d-1)$-sphere, define $g_d=8\pi G_d/[(\kappa+1)\Omega_{d-1}]$. The scalar monopole at distance $s$ from source $i$ is $-g_d J_i/s^\kappa$. A Taylor term of radial degree $k$ with $n$ local source insertions scales as $s^{k-n\kappa}$. At generic $d$ this distinguishes the self-field from the regular Taylor expansion. We separate the two before taking $\kappa\to1$, so a term with $k=n>0$ is excluded from the regular constant.

\subnote{Translation and dilation}
In auxiliary coordinates let $D^{ab}=\nabla X^a\cdot\nabla X^b$. We linearize the gauge-fixing term by extremizing $-B_a\Delta_\gamma X^a-D^{ab}B_aB_b/2$ with respect to the auxiliary field $B_a$. The axial variables are $Z=X^\parallel$ and $C=B_\parallel$. In the three-dimensional Weyl exterior the conformal factor cancels, and the scalar equations reduce to
\begin{equation}
 \Delta\phi=0,\qquad \Delta Z=-C|\nabla Z|^2,\qquad
 \nabla\cdot(\nabla C-C^2\nabla Z)=0 .
\end{equation}
With $\mathsf M=e^\phi\bigl(\begin{smallmatrix}1+CZ&2Z+CZ^2\\C&1+CZ\end{smallmatrix}\bigr)$, decompose $\dd\mathsf M\,\mathsf M^{-1}=\dd\phi\,I+j$. Direct multiplication gives $j_{21}=\dd C-C^2\dd Z$ and $j_{11}=-j_{22}=Zj_{21}-C\dd Z$. The constraint fixing the axial coordinate of source $i$ contributes $-F_i(Z-Z_i)$, with $F_A=-F$ and $F_B=F$. Varying $Z$ gives $Q_{21}^{(i)}=-4GF_i$ for $Q=(4\pi)^{-1}\oint (\partial_i\mathsf M)\mathsf M^{-1}\dd S_i$. For a dilation, the term $-C\dd Z$ in $j_{11}$ ensures conservation of the current. In the absence of derivatives of delta functions in the sources, integration over the two small surfaces gives
\begin{equation}
 \tfrac12\tr Q=G(J_A+J_B),\quad Q_{21}=-4G\sum_iF_i=0,\quad
 \tfrac12(Q_{22}-Q_{11})=4G\sum_i Z_i F_i=4GrF .
\end{equation}
The last sum is the scalar virial. Under $Z_i\mapsto Z_i+b$ its variation is $b\sum_iF_i=0$. The torque vanishes separately because the two forces are collinear.

\subnote{Surface energy and an integrability check}
The trace of the field equations eliminates the bulk gravitational term on shell. Evaluating the surface term before taking $d\to3$ yields $r\partial_r W/\kappa$. Here $N$ denotes the total source degree, corresponding to order $G^{N-1}$. Homogeneity gives $r\partial_r W_N=-\kappa(N-1)W_N$. Together with $\partial_{J_i}W=\phi_{{\rm reg},i}$, these relations give
\begin{equation}
 W=\sum_iJ_i\phi_{{\rm reg},i}+\frac{r}{\kappa}\partial_rW,\qquad
 W_N=\frac1N\sum_iJ_i[\phi_{{\rm reg},i}]_{N-1}.
\end{equation}
At the stationary values of $J_i$ the terms $J_i\phi_{{\rm reg},i}$ cancel against the logarithmic terms in the transformation to physical masses. At $\kappa=1$ this gives $E=J_A+J_B+rF$. Equality of mixed derivatives provides the independent check $\partial_{m_B}F=\partial_r z_B$. In the probe limit $z_B=\sqrt{(1-X)/(1+X)}$ with $X=Gm_A/r$, and both derivatives equal $Xz_B/[r(1-X^2)]$.
\subsection{Local matching, rationality, and the trace representation}
\label{note:rationality}
\subnote{Rationality at fixed source degree}
We fix the harmonic separation and use the minimally coupled,
unit-weight, static point prescription of Note~\ref{note:virtual_work}. We work order by order
on the axisymmetric branch about flat space, without a strut, imposed
tides or additional point multipoles. We assume a common Weyl exterior with regular open axis segments,
decay of $\phi,C$, sublinear $Z-z$ at infinity and a fixed asymptotic frame.
At generic dimension we separate each local expansion by the number $j$
of explicit self-charge factors, with the incident data held fixed.
Only the $j=0$ terms define the regular value and gradient.

We use the flat decaying inverse of the first-derivative
action and the same meromorphic continuation for the classical trees,
their variations and their surface terms. We continue complete propagators
with independent powers, differentiate distributionally, and remove
these extra powers at generic $\kappa=d-2$ before expanding at $\kappa=1$.
We assume that this continuation supplies the stationary weak solution
with its Ward and variation identities, and meromorphic local
expansions with differentiable remainders to any required finite
order. We require these estimates and the flat falloff at infinity
to hold uniformly on a small $\kappa$-contour, with derivatives gaining
inverse powers at infinity.
The original Cartesian components of the regulated solution
need not be pole free.

Under these hypotheses the formal static coefficients $\bar\Gamma_{a,b}$
and $c_{ab}$ are rational. The local construction below establishes
the cancellation at resonances. Identifying its endpoint data with
the variation of the regulated point action also uses the assumed
Ward identities and uniform estimates.

\subnote{Translation between axis segments}
Choose an axial coordinate $w$ with the local center at zero and its companion at one. For a field component $X\in\{\phi,C,Z\}$, let $b_{X,\ell}$ denote the coefficient of the pole of order $\ell$. Expanding $(1-w)^{-\ell}$ gives the incident coefficient of degree $k$ in the full Laurent series at the companion,
\begin{equation}
 a_{X,k}=s_X\sum_{\ell\ge1}\binom{\ell+k-1}{k}b_{X,\ell},\qquad
 (s_\phi,s_C,s_Z)=(1,-1,-1).
\end{equation}
The signs account for the opposite orientations of the two axial coordinates. We translate the normalized fields defined below, subtracting the unit polynomial slope from $\widehat Z$. We retain the scalar constant and both coordinate offsets when restoring the harmonic separation. On a regular axis segment, let $\mathsf M_0$ denote the restriction of $\mathsf M$ to the axis. With primes denoting axial derivatives, the transverse expansion begins with
$\mathsf M=\mathsf M_0+\rho^2(\mathsf M_0'\mathsf M_0^{-1}\mathsf M_0'-\mathsf M_0'')/4+\ord(\rho^4)$.
For $\mathsf M=\mathsf M_0+\rho^2\mathsf M_2+\cdots$, the coefficient of $\rho$ in the current equation is
\[
 4\mathsf M_2\mathsf M_0^{-1}+
 \partial_z(\mathsf M_0'\mathsf M_0^{-1})=0 .
\]
This fixes the displayed term. At order $\rho^{2j-1}$ the new coefficient enters as $4j^2\mathsf M_{2j}\mathsf M_0^{-1}$. The recursion holds off the endpoints. The singular data still require the local source prescription.

For a scalar multipole $s^\beta Y_\ell$, the flat Laplacian lowers the radial exponent by two and multiplies the coefficient by $(\beta-\ell)(\beta+\ell+\kappa)$. At $\kappa=1$ each local source insertion lowers the radial degree of a Taylor mode by at most one. At least $k-1$ insertions are required for a term of degree $k$ to contribute to the gradient at the source. With the offsets $0,-1,1$ for $\phi,C,Z$, respectively, the local monomials needed through source degree $N$ satisfy $j+e_0,k+e_0\le N$. Here $j$ counts insertions, $k$ is the radial weight of the incident field, and $e_0$ is the minimum source degree of the regular factors. These bounds give a finite multipole expansion at each order.

\subnote{Dimension-dependent inversions}
A three-dimensional particular solution decides whether a resonant forcing is divisible by a vanishing radial eigenvalue. It cannot determine the finite homogeneous term. We first establish divisibility, then relate the limiting solution to the continued point-source prescription. The distinction matters because a pole multiplying the first dimensional derivative of the external data could otherwise leave a nonrational finite term.

\subnote{A log-free particular solution}
For arbitrary lower axis data we require a particular solution at the next order in pure powers of distance $s$ to the center. Uniqueness of the decomposition of a given two-center product would not establish existence.

Write $D=\operatorname{diag}(1,-1)$,
$U_0(b)=I+b\,e_{12}$, where $e_{12}$ is the matrix unit, and
$\mathsf{N}=e^{-\phi}\mathsf M D$. This gives $\mathsf{N}^2=I$. We prescribe $C,Z$ on the upper
axis as a formal perturbation of $0,z$, with finite Laurent data at
one center or rational data with poles at $a_i=0,1$ (here $a_i$ denotes a position) in units of the
Weyl separation. Polynomial parts are allowed. Substitute
\[
 \zeta=z+\tfrac12(\xi-\rho^2/\xi),\qquad
 r_i^2=\rho^2+(z-a_i)^2,\qquad u_i=r_i-z+a_i,\quad v_i=r_i+z-a_i
\]
in this axis matrix and factor $\mathsf{N}_{\rm ax}(\zeta)=\Psi_-^{-1}\Psi_+$.
For $\rho>0$, the minus part has poles only at $0,u_i$ and is
normalized to $I$ at infinity. The plus part has poles only at
$-v_i,\infty$. The vacuum factors are $U_0(\rho^2/\xi)$ and
$U_0(2z+\xi)D$. Multiply the datum on the left by the vacuum minus
factor and on the right by the inverse vacuum plus factor. It now
starts at $I$. At each positive degree the two new factor coefficients
enter as their difference, fixed uniquely by partial fractions in
these disjoint pole sets.

The physical field extracted from the plus factor stays regular
on approach to each open axis segment.
Indeed with $X_i=\xi/(\xi+v_i)$ and $Y_i=u_i/(\xi-u_i)$,
\[
 \frac1{\zeta-a_i}=\frac{1-X_i+Y_i}{r_i},\quad
 X_iY_j=d_{ij}(1-X_i+Y_j),\quad
 d_{ii}=\frac{u_i}{2r_i},\quad
 d_{ij}=\frac{u_j-u_i}{2(a_j-a_i)}\quad(i\ne j).
\]
The other mixed products reduce by $\xi Y_j=u_j(1+Y_j)$,
$(\rho^2/\xi)X_i=u_i(1-X_i)$ and $\xi(\rho^2/\xi)=\rho^2$.
Evaluation of the plus factor at zero uses only
$\rho^2,z,r_i^{\pm1}$ over the input coefficient ring.
At one center each homogeneous term is a radial power times
an angular polynomial. The construction therefore introduces no logarithm.

For completeness, $\xi\mapsto-\rho^2/\xi$ exchanges the pole sets
and fixes $\zeta$. Since $\mathsf{N}_{\rm ax}^2=I$, the two representations of
$\Psi_+(\xi)\Psi_-(-\rho^2/\xi)^{-1}$ are regular on complementary
domains and give one constant matrix $\mathsf{N}=\Psi_+(0)$ with $\mathsf{N}^2=I$.
It recovers $C=\mathsf{N}_{21}$ and $Z=-\mathsf{N}_{12}/(1+\mathsf{N}_{11})$.
On the upper axis $u_i\to0$, returning the prescribed data.
Both operators
\[
 E_1=\partial_z+(\xi/\rho)\partial_\rho,\qquad
 E_2=\partial_\rho-(\xi/\rho)\partial_z+(2\xi/\rho)\partial_\xi
\]
annihilate $\zeta$. The two expressions $(E_a\Psi_\pm)\Psi_\pm^{-1}$ agree and
are bounded at infinity. They are constant in $\xi$. Comparing zero
and infinity with $\Psi_-=I+P/\xi+\cdots$ gives
$P_\rho=\rho \mathsf{N}_z \mathsf{N}^{-1}$ and $P_z=-\rho \mathsf{N}_\rho \mathsf{N}^{-1}$.
Equality of mixed derivatives is precisely the exterior current
equation. The field $\phi$ uses ordinary harmonic multipoles.
At a first difference $\phi,C$ are harmonic, and $Z$ is harmonic
once $C$ agrees. A homogeneous axisymmetric harmonic is fixed by
its positive-axis value since $P_\ell(1)=1$ for the Legendre
polynomial. The construction extends the actual lower
orders. The new axis datum can be set to zero for a particular
solution, with the new $C$ fixed before solving for $Z$.

\subnote{Divisibility before the dimensional limit}
Put $\kappa=d-2$ and use the local metric
$e^{2K}(\mathrm d\rho^2+e^{2h}\mathrm dt^2)+\rho^2\mathrm d\Omega_{\kappa}^2$
with $h_{\rm reg}(0,t)=0$. Write $s^2=t^2+\rho^2$.
We set aside the constant offsets of $\phi$ and $Z$ only.
For $g=\partial_t Z_{\rm reg}(0)$ use
$(C,Z-Z_{\rm reg}(0))\mapsto(gC,(Z-Z_{\rm reg}(0))/g)$.
The constant incident $C$ is retained with weight one. The incident Taylor coefficients of $t^i$ in $\phi,C,Z$
have weights $i,i+1,i-1$, respectively. For weight $k$ and $j$
explicit local charge factors the power is $\beta=k-j\kappa+\sigma$,
where $\sigma=0,-1,1$, respectively, and $\sigma=0$ for $K,h$.
We use the charge length $g_dJ_i$ as variable throughout. The angular
equations have coefficients rational in $\kappa$ and the independent
regular data. For example, in descending powers of $t/s$, the
flat scalar equation gives
\[
  (\beta-\ell)(\beta+\ell+\kappa)f_\ell
    =b_\ell-(\ell+2)(\ell+1)f_{\ell+2},
\]
where $b_\ell$ is the forcing at radial power $\beta-2$.
The permanent kernels are the smooth Taylor data at $j=0$ and
the allowed scalar and multiplier monopoles at $j=1$.
In unscaled variables the latter have coefficients $-g_dJ_i$ and
$2(1+1/\kappa)g_dJ_i\,\partial_t\phi_{\rm reg}/\partial_t Z_{\rm reg}$.
The apparent multiplier kernel at $j=1,k=0$ has $\ell=1$.
It would give a derivative of a delta function in the multiplier
equation. The minimal point coupling and its position variation
supply only the scalar monopole and a force times a delta function.
No lower term can force this dipole since each incident multiplier
or nonconstant scalar carries positive weight. The coordinate
has no independent charge. Each nonpermanent scalar zero at $\kappa=1$
is simple. Induct on the local
monomials in the order $\phi,C,K,h,Z$. The log-free solution just
constructed for the lower data solves the limiting inhomogeneous
equation in powers, so its resonant projection vanishes. This
proves divisibility. The coefficient of the kernel solution is fixed by division
at generic $\kappa$, including all necessary derivatives of lower
coefficients with respect to dimension.

To check the metric part of the induction put
\[
 S_{ab}=(1+1/\kappa)\phi_a\phi_b+
 (C_a Z_b+C_b Z_a-C^2 Z_a Z_b)/2 .
\]
The angular and trace-free meridional Ricci equations give
$\rho h_\rho=(\kappa-1)(e^{2K}-1)$,
$\kappa K_t=\rho S_{\rho t}$ and
$\kappa(2K_\rho+h_\rho)=\rho(S_{\rho\rho}-e^{-2h}S_{tt})$.
The radial divisor for $K$ is $k-j\kappa+\kappa-1$. At $j=k=1$ the two
monopole--gradient stresses cancel in the full tensor by the charge
ratio. The mixed equation gives $K_t=0$, so a homogeneous term
would be proportional to $\rho^{1-\kappa}$, excluded by regularity on
the open axis at generic $\kappa$. At $j=k>1$, in Weyl coordinates the
one-form
\[
 \alpha=\tfrac{\rho}{2}(S_{\rho\rho}-S_{zz})\,\mathrm d\rho
            +\rho S_{\rho z}\,\mathrm dz
\]
is closed by the scalar equations. Its pullback at this weight
uses only lower coordinate changes. Its degree is zero, so
$\mathrm d(\iota_E\alpha)=0$ for the local dilation $E$.
The contraction vanishes on the open axis and is exactly the
limiting radial numerator.

For $\lambda_{\rm loc}=t/s$ one has $\rho\partial_\rho(s^\beta\lambda_{\rm loc}^\ell)
=(1-\lambda_{\rm loc}^2)(\beta-\ell)s^\beta\lambda_{\rm loc}^\ell$.
The radial equation makes $K$ vanish at $\lambda_{\rm loc}=\pm1$ by induction,
including the separately fixed $j=k=1$ case.
Divide $e^{2K}-1$ by $1-\lambda_{\rm loc}^2$ before taking its angular coefficients.
For $j=0$ this polynomial has degree at most $k-2$ and the axial
integration constant is fixed by $h_{\rm reg}=0$. For $j>0$ the
factor $(\kappa-1)/(k-j\kappa-\ell)$ in the equation for $h_\ell$
equals $-1/j$ at $\ell=k-j$. All other forced terms there vanish
in the limit. The surviving $h$ depends only on $t$ and is absorbed by
$z-a_i=\int_0^t e^{h(0,t')}\,\mathrm dt'$ before comparing axis
data. In particular the new $Z$ uses this same-order change,
whereas $S_{ab}$ needs only lower $Z$ because $C$ has no vacuum part.

To check consistency of the radial constraint at generic $\kappa$,
retain the full mixed equation at $j=k=1$. At a first nonzero
residual let $L$ be the trace reversal of $\operatorname{Ric}-S$.
Its meridional block is traceless by the angular equation.
The contracted Bianchi identity and the matter equations give
$\mathrm d\omega=0$ for
$\omega=\rho^\kappa(L_{\rho\rho}\mathrm d\rho+L_{\rho t}\mathrm dt)$.
The radial constraint gives $\iota_E\omega=0$, so homogeneity
forces $(k-j\kappa+\kappa-1)\omega=0$. The sole permanent exception
$j=k=1$ was treated using the mixed equation. The radial divergence fixes the
remaining angular residual.

\subnote{Determining the incident coefficients}
At each total degree a new smooth datum cannot enter a term
containing an explicit self charge at the same degree.
The rational local rule fixes the new singular terms
from lower orders. Use the two-center factorization to produce
a rational trial exterior with the same lower fields and zero
new upper-axis data. The difference from the dimensional limit
is harmonic first for $\phi,C$. Its principal parts on the positive
axis at each center are known by local subtraction. Remove the
corresponding decaying solid harmonics. The difference now extends
across both centers and has at most polynomial growth, so is a
harmonic polynomial. Its coefficients follow from the upper-axis
condition at infinity. We then use this $C$ in the trial solution and repeat the construction
for $Z$, fixing a common additive constant. This gives rational
axis data at both ends. The scalar charge normalization is regular
with $g_d\to G$, so it cannot multiply an uncanceled pole in
these reduced coefficients. To recover the regular Taylor data in $t$,
compose with the local coordinate change and subtract \emph{every}
$j>0$ term, including terms that have become nonnegative powers.
Only finitely many jets enter each specified coefficient by the
weight count above. The separation conversion has unit leading
slope and $J_i=m_i\exp(\phi_{{\rm reg},i})$ is tangent to the
identity. Their formal inverses and the source integral of
Note~\ref{note:virtual_work} preserve rationality. No interchange of a dimensional
limit and an infinite sum is required.

\subnote{From the Cartesian prescription to a finite reduced representative}
The distributional contacts fix how the endpoint Taylor coefficients enter the point-source variation.
In the unit gauge the free inverse is a constant tensor times the
scalar inverse, and the interactions in first-derivative form have
two derivatives on distinct legs. This follows on taking
$\sqrt{\gamma}\gamma^{ij}-\delta^{ij}$ as metric variable and
removing the curvature divergence. With $G_0=s^{-\kappa}/(\kappa\Omega_{d-1})$,
differentiation of a complete line retains
\[
 \partial_i\partial_jG_0=
 {\rm Pf}\,\frac{d n_i n_j-\delta_{ij}}{\Omega_{d-1}s^d}
 -\frac{\delta_{ij}}{d}\delta^{(d)} .
\]
Here $n_i$ is the radial unit vector and the finite part uses
round spheres.

A common starting domain exists for each finite energy tree with
undifferentiated source leaves at both centers. For real $\kappa$ close to one, give the external
propagators positive decay exponents summing to $3\kappa/4$ at each
center, and the internal lines exponent $\kappa-\delta$ with
$\delta>0$ sufficiently small. In a subtree let $b$ count
derivatives at the parent end of its outgoing edge and $e$ those
at the child end, each zero or one. Near either center the subtree
is bounded by a constant times $s^{-D_i-b}$, with $D_i$ its total
external exponent at that center. Indeed the incoming product costs
$D_i+2-e<d$, the edge costs $\kappa-\delta+e+b<d$, and convolution
recovers $d$ powers in the simultaneous scaling region.
In the radial regions well below and above the observation radius
the same bound follows by integrating powers, with $\delta$ to
spare. At infinity the corresponding decay exponent is at least
$\min(\kappa,D_A+D_B)-2m\delta+b$ for $m$ bulk vertices below and
including this edge's child. In fact, if the incoming exponents
before end derivatives sum to $B$, the compact and scaling regions
give $\kappa-\delta+e+b$ and $B-\delta+b$, with the tail converging
for $B+b>\delta$. The extra margin absorbs borderline logarithms.
At the root the sum of incoming bounds at $\delta=0$ exceeds $\kappa$
since the total external exponent is $3\kappa/2$ and there are several
nonempty branches. These strict inequalities persist for nearby
independent shifts. A single edge joining distinct points needs no
bulk integral. The estimates use iterated axial angular integration
with the remaining transverse tensor moments contracted isotropically.

Cut a source leg and integrate subtrees toward the cut.
Before differentiation at the parent end the singular powers
are $s^{k-j\kappa+\eta}$, $k\ge0$, with $\eta$ a sum of line shifts.
Indeed at a vertex let $e=0,1$ count derivatives at the child end
of the outgoing line. The incoming product loses $2-e$ powers and
the convolution restores them, apart from its shift. For a test
monomial of degree $a$ the near-source Mellin denominator is
$k+a+e+(1-j)\kappa+\eta$. For $j>0$ the sole possible identity at zero
shift is $j=1$, $k=a=e=0$. It cannot occur because one of the
two differentiated incoming legs must then be smooth, costing at
least one Taylor power. Parent derivatives act on the entire
convolution, including its contact. Smooth inputs are convolved
directly. At the moving diagonal, transfer derivatives onto the
smooth input and its cutoff, retaining the cutoff derivatives.
The remaining kernel has at most one derivative and is locally
integrable.

The outer Taylor expansion of the convolution kernel has denominators
$k-j\kappa+\eta'-\ell$, with $\eta'$ including the outgoing shift
and $\ell\ge0$. None vanishes identically for $j>0$. Evaluating
the cut leg at the source gives exactly the $\ell=0$ upper-end
term of that integral. The lower-end term belongs to the singular
branch at a displaced observation point. For example, if the
remainder after local subtraction is $O(s^{M-2+e})$, the error
from Taylor expansion through degree $L$ on $2s<v<s_0$ is bounded
up to a constant by
$s^{L+1}\int_{2s}^{s_0}v^{M+\operatorname{Re}\eta_0-L-2}\,\mathrm dv$,
where $\eta_0$ shifts the outgoing edge. Taking
$M+\operatorname{Re}\eta_0>L+1$ leaves room for logarithms from
parameter differentiation. The inner region costs
$O(s^{M+\operatorname{Re}\eta_0})$. The continued
endpoint value is the smooth Taylor constant. Marking the source
leg gives $\partial_{J_i}W=\phi_{{\rm reg},i}$ with the usual
multiplicity. At fixed $J_i$ the position variation marks a differentiated source leg.
In the differentiable remainder estimate take $L\ge1$ and retain the
linear Taylor coefficient. The continued contact term belongs to the
same differentiated convolution. With the assumed variation identity
this gives $\partial_{X_i^a}W=J_i[\partial_a\phi]_{{\rm reg},i}$.
The two outward derivatives have opposite orientations, as in Note~\ref{note:virtual_work}.
This counting uses the full continued tree and
does not prescribe finite parts for separate subintegrals.

A single explicit scalar charge has its leading power fixed by
the constant-coefficient Green function in the frozen regular
metric. The metric has no linear point coupling, and a scalar
gradient in its equation must pair with another gradient. The one-charge metric terms start at $k\ge1$.
In auxiliary coordinates the transverse multipliers vanish by
the adjoint equation with no transverse force and the decaying
inverse. The transverse coordinate functions still obey
$(\Delta_\gamma+C\nabla Z\cdot\nabla)Y^a=0$ but do not enter
the reduced equations. The axial monopole follows from canceling
the mixed stress of the scalar monopole and the uniform regular
gradient, or from the point-position variation. These give the
two charges used above.

Locally choose the area radius $\rho$ and solve for an orthogonal
$t$ by $\partial_\rho t=-(\gamma^{\rho z}/\gamma^{\rho\rho})\partial_z t$,
fixing the smooth axial parameter by $h_{\rm reg}=0$ and the origin
at the marked point. In a homogeneous polynomial angular basis the
radial primitive has denominators $k-j\kappa-\ell$ at output weight
$k$ and angular power $\ell$, invertible at generic $\kappa$ when $j>0$.
A singular free function of $t$ would be singular away from the
point. The displacement has $k\ge1$ and $k\ge2$ at $j=1$.
Every derivative in a Taylor pullback is accompanied by such a
displacement. The grades $j$ add, so the quotient by $j>0$ obeys
the ordinary chain rule, including for the inverse chart.
We retain the additional orders needed for subsequent derivatives
and negative powers, with disjoint cutoffs for the two local
charts. No singular transformation of a delta function is needed.

\subnote{Finiteness at fixed endpoints}
At the first source degree with a pole in the reduced fields,
take the highest Laurent coefficient jointly in the auxiliary
metric, $\phi,C,Z$, and call it $(H,f,c,z_1)$. The local divisibility
argument applies with independent smooth jets. The forced local
terms use only lower incident data, so all residues extend regularly
through both centers. This inference uses the differentiated remainder
bounds as well as the formal powers. The flat linearized equations
give $\Delta f=\Delta c=0$. Decay gives $f=c=0$, and then
$\operatorname{Ric}^{(1)}H=0$. In three dimensions the linearized
Riemann tensor vanishes. Integrating the curl-free
linearized connection on the filled space gives
$H=\mathcal L_\xi\delta$, with an affine adjustment to account for
a constant metric. Average over transverse rotations and reflections.
In the local charts the linearized metric constraints and the
regular axis with $h_{\rm reg}=0$ make $H$ zero in the retained
jets. The only invariant local Killing jet is an axial translation.

The axial translations at the two centers must agree. Covariance of the $Z$ equation
implies $\Delta(z_1-\xi^z)=0$ on the filled space. In the flat
frame take $H=O(R^{-\sigma})$, $\partial H=O(R^{-1-\sigma})$
and $\partial z_1=O(R^{-\sigma})$ for some $0<\sigma<1$.
Since $\partial^2\xi$ is the linearized connection, $\partial\xi$
has a constant antisymmetric limit after radial integration and
comparison along large spheres. Remove that rigid rotation.
The harmonic difference $z_1-\xi^z$ is then constant by sublinear growth.
The regular values of $z_1$ at both endpoints vanish because the
original positions were fixed. A common translation of $\xi$
now makes both local jets zero. Extend the invariant meridional
vector field to generic $\kappa$ by using a transverse component
proportional to the transverse position vector. The opposite
coordinate change at the current Laurent order removes both
residues and preserves the marked positions and asymptotic slopes.
Iterate down the pole orders and up the source degrees.

This proves finiteness of a reduced representative under the stated
assumptions. Poles of the passive transverse coordinates are allowed.
At $\kappa=1$ the area radius is harmonic on the meridional base.
Its conjugate $z$ exists on the simply connected open half-plane,
with the punctures on its boundary. The chart starts at the identity,
and its sublinear deviations preserve the exterior uniqueness
argument. The resulting Weyl separation is auxiliary. The fixed
distance is the difference of the regular values of $Z$.

\subnote{Normalization of the axial slope}
Set $D_W=1$ temporarily, orient $z$ from A to B and define the rescaled force
$P_f=4GF_J$. The rational continuation of the middle axis has
a different slope from the physical upper axis. To see this,
take the axis limit of the minus factor at fixed nonzero $\xi$.
On $0<z<1$ it is a matrix $T(\zeta)$ with poles only at B,
normalized at infinity. Indeed $\zeta=z+\xi/2$ there.
Combining $E_1,E_2$ gives
\[
 \left.\partial_z\Psi_-\right|_\zeta
  =\frac{\rho^2 \mathsf{N}_z-\xi\rho \mathsf{N}_\rho}{\xi^2+\rho^2}\mathsf{N}^{-1}\Psi_- ,
\]
which tends to zero at a regular point of this segment.
The involution relation
$\Psi_+(\xi)=\mathsf{N}\Psi_-(-\rho^2/\xi)$ then gives
$\mathsf{N}_{\rm mid}=T\mathsf{N}_{\rm ax}T^{-1}$.
In this limit $\rho^2/\xi$ and $Y_i$ under the involution become
$-\xi$ and $-X_i$, respectively. Sending $\xi$ to zero after the
axis limit gives $0$ and $(0,-1)$, exactly their values
in $T(z)$. The product $T \mathsf{N}_{\rm ax}$ is regular at B since
it is the axis limit of the plus factor. We obtain $\det T=1$ by
regularity there and normalization at infinity. For an explicit
choice of the transport matrices in Methods~\ref{method:matching} put
$L=\mathsf{N}_{\rm ax}U_0(2\zeta)D$ and
$H_{AB}=L\,L(\infty)^{-1}$, with the finite limit following
from the upper-axis falloff below. Then $H_B=T^{-1}$ has poles
only at B and $H_A=T H_{AB}$ only at A.

On the upper axis $P=0$ in $\Psi_-=I+P/\xi+\cdots$.
Integrating $\mathrm dP$ along a semicircle around B from the upper
to the middle segment gives $P_{21}=2Q^{(B)}_{21}=-2P_f$.
This gives $T_{21}=-P_f/\zeta+O(\zeta^{-2})$.
With $\det T=1$ the conjugation gives, for $B_T=T_{21}Z_++T_{22}$,
\[
 Z_{\rm mid}=\frac{T_{11}Z_++T_{12}}{B_T},\qquad
 C_{\rm mid}=C_+ B_T^2+2T_{21}B_T .
\]
Here $Z_+=z+O(1)$ by sublinear growth and rationality.
Inductively $C_+=O(z^{-2})$. Indeed lower $C$ terms decay at
least quadratically and the nonlinear forcing for $C$ is
$O(R^{-5})$ at large radius $R$. A possible $R^{-1}$ term is
a harmonic monopole. Its flux vanishes by the vanishing total flux of the $(2,1)$ current since the lower $C^2\nabla Z$ has vanishing
integrated flux there. This fixes $Z_{\rm mid}=z/A_*+O(1)$ and
$C_{\rm mid}=-2P_f A_*/z+O(z^{-2})$, where $A_*=1-P_f$.
These asymptotics refer to the rational continuation of that
segment. They do not impose alternative boundary conditions.

In units of $D_W$, the fields with unit polynomial slope are
$\widehat Z=A_*Z/D_W$ and $\widehat C=D_W C/A_*$.
After this normalization and a common translation the polynomial
part of $\widehat Z$ is $w-1/2$. In inward coordinates let $c_i$
be the simple-pole coefficient of $\widehat C$ at either end.
The two sign changes from axis reversal and expansion of
$(1-w)^{-1}$ give $c_A+c_B=-2P_f$, as in Note~\ref{note:bounds}.
Translation matches the nonnegative Laurent powers at full charge.
Endpoint values and derivatives instead use the regular Taylor
data, obtained by removing all explicit self grades before the
limit. If $z_i^*$ are the changes in the inward regular endpoint
constants relative to the polynomial background, then
$r/D_W=(1-z_A^*-z_B^*)/A_*$. For an inward coordinate field at
either end the positive holding force is
$F_J=-J_i A_*\,\phi'_{\rm reg}/(D_W\widehat Z'_{\rm reg})$.
Using the globally oriented dimensional $Z$ at B gives the
equivalent expression $F_J=J_B\phi'_{\rm reg}/Z'_{\rm reg}$.

\subnote{Two sensitive finite terms}
In the local quadrupole problem let $\mu_0$ denote the monopole length and $s_0$ the local isotropic radius on the positive axis. The constant harmonic has exponent $\beta=2-2\kappa$ and divisor $\beta(\beta+\kappa)$. The angular average at the resonance contains a numerator proportional to $\kappa-1$ multiplying a radial inverse proportional to $1/(2-2\kappa)$. In units of $\mu_0^2$ the finite constant harmonic is $-4/9$. The remaining quadrupole at the pole gives $1/9$, and rewriting $2s_0^2/3$ in the dimensional Weyl coordinate $w_{\rm loc}=s_0+\mu_0^2/(4s_0)$ gives $-1/3$. The sum is $-2/3$. Projecting at $d=3$ before inversion would give $-2/9$.

For a second check let $\lambda$ be the polar cosine and $L_{ij}$ the coefficient of $\phi_i\phi_j$ in the scalar logarithm of Note~\ref{note:bounds}, indexed by axial Laurent powers. The terms $L_{-1,1}=4(1-\lambda)$ and $L_{-2,1}=4(1-\lambda^2)$ must each be referred to the adjacent axis. Using the north value on both halves adds $\int_{-1}^0 8\cdot4(1-\lambda^2)\dd\lambda/(1-\lambda^2)=32$ to the coefficient of $\phi_{-2}\phi_{-1}\phi_1^2$ in the local functional. With the adjacent-axis subtraction the two pairings cancel.

\subnote{Eliminating the fixed-point Jacobian}
Let $F_z$ map the incident data at a center of dimensionless source strength $z$ to the incident data at its companion, including the change in separation. Write $R_z=F_z^*$ for the pullback. At the matched solution the local energy weight is $e_z=-z\phi_{\rm reg}-GF_J/2$. The two weights sum to $\mathcal W=-GW/r$. For a finite truncation, the Cauchy integral for the diagonal coefficients of the weighted composition produces $\det(I-DF)^{-1}$ at the fixed point of the composite map $F$. The trace of the pullback on $k$-forms contributes $\tr(\bigwedge^k DF)$. The alternating sum of these traces equals $\det(I-DF)$ and cancels the Jacobian. With $\Pi$ acting by $(-1)^k$ on $k$-forms and $M_e$ denoting multiplication by $e$, the result is
\begin{equation}
 \mathsf{K}(z)=\begin{pmatrix}0&R_z-R_0\\ \Pi M_{e_z}R_z&0\end{pmatrix},\qquad
 \mathcal W(x_s,y_s)=\tr[\mathsf{K}(x_s)\mathsf{K}(y_s)].
\end{equation}
The zero-source subtraction removes isolated terms. The identity applies coefficient by coefficient.

\subnote{Coefficient of the H diagram}
Let $x_s=GJ_A/r$ and $y_s=GJ_B/r$. Conversion to harmonic separation multiplies the incident scalar gradient by $1+4x_sy_s+\cdots$, and the inverse axial Jacobian contributes $1+2x_sy_s+\cdots$. The force is $GF_J=x_sy_s+x_s^3y_s+6x_s^2y_s^2+x_sy_s^3+\cdots$. In terms of $X=Gm_A/r$ and $Y=Gm_B/r$, the relations $x_s=Xe^{-y_s+\cdots}$ and $y_s=Ye^{-x_s+\cdots}$ give $[X^2Y^2]x_sy_s=3$. Including this correction to the Newtonian term raises the force coefficient from 6 to 9. Integration at fixed masses gives $[X^2Y^2]GV/r=-3$.
\subsection{All-order construction at fixed self-force order}
\label{note:self_force}
\subnote{Stationarity at fixed auxiliary sources}
Write the action as $S_A+\eta S_B$, with $\eta$ counting insertions of the lighter source. Let $g_0$ be the background of A and $h$ its linear perturbation due to B. The first-order equation is $S_A''h=-S_B'$, with functional derivatives evaluated at $g_0$. The stationary action $S_*$ satisfies
\begin{equation}
 [\eta^2]S_*=\tfrac12 S_B'[h],\qquad
 [\eta^3]S_*=\tfrac16 S_A'''[h,h,h]+\tfrac12 S_B''[h,h].
\end{equation}
At cubic order the second-order field $h_2$ multiplies $S_A''h+S_B'$ and drops out by the first-order equation. More generally the error in the metric truncated at order $j$ is $\ord(\eta^{j+1})$. Stationarity makes the action error quadratic in this remainder, so the action is exact through order $2j+1$ in $\eta$ as in Ref.~\cite{Liu:2026sib}. This argument includes the small-surface terms and the constraint on the physical separation.

To convert the Weyl separation $D_W$ to harmonic separation, define $(X_s,Y_s)=G(J_A,J_B)/D_W$, $R=r/D_W$, and $\mathcal U=-GW_{\rm trial}/D_W$ for the truncated field. Since $(x_s,y_s)=(X_s,Y_s)/R$, we have $R\mathcal W(x_s,y_s)=\mathcal U+\ord(Y_s^{2j+2})$. Inverting the common rescaling at fixed source ratio with $\mathcal D=X_s\partial_{X_s}+Y_s\partial_{Y_s}$ gives
\begin{equation}
 w_{al}=\frac{[X_s^a Y_s^l]}{a+l-1}R^{a+l-1}(\mathcal D-1)\mathcal U,\qquad l\le2j+1.
\end{equation}
This expression follows by applying the product rule to the Euler derivative in $R^{a+l}\mathcal D(\mathcal U/R)/(a+l)$ and using the fixed degree $a+l$ of the extracted monomial. Since $R-1=\ord(Y_s)$, only finitely many powers of $R-1$ enter at fixed $l$. Factors of $a$ can be represented by $X_s\partial_{X_s}$ without expanding in the source strength of A.

\subnote{Integral construction at fixed order}
Write $b=X_s$ for the fixed background strength. Use inward axial coordinates $w$ and write the three field components as $(\phi,\chi,Z)$ where $(\chi,Z)$ here denote the normalized inward fields $(\widehat C,\widehat Z)$ of Note~\ref{note:rationality}. Let $P_+$ retain nonnegative Laurent powers and $P_-$ retain poles. On a contour outside $w$, $P_+f(w)=\oint f(z)\dd z/[2\pi i(z-w)]$. Define $\mathcal T h(w)=(h_\phi,-h_\chi,-h_Z)(1-w)$ and let $\mathcal F$ be the source-scaling vector field of Note~\ref{note:bounds}, including its linear pole part. At light degree $j$ let $B_{<j}$ contain the lower light-center solutions and set $\mathcal Y=B_{<j}(0,w)$. The scaling variable $t$ runs from zero to one. The monopole flux and the regular incident data determine the new singular field,
\begin{equation}
 \eta_j=[Y_s^j]\left(-Y_s,4Y_s\frac{[w]\mathcal Y_\phi}{[w]\mathcal Y_Z},0\right),\qquad
 p_{B,j}(t)=\frac{t\eta_j}{w}+\int_0^t\frac{t}{s}[Y_s^j]P_-\mathcal F(B_{<j}(s))\frac{\dd s}{s}.
\end{equation}
Translate $p_{B,j}(1)$ to the heavy end. There the isolated background is $(-\operatorname{artanh}(b/w),0,w)$ in the rescaled variable $w$. Remove the two regular constants and normalize the coordinate slope. Let $\mathsf A_b$ and $-\mathsf B_b$ denote the regular and singular linearized generators after removing the monopole response $\mathcal P_1$. The inhomogeneous terms $f_j^\pm$ are the order-$j$ projections of the nonlinear source on the lower fields, with the slope variation removed and $\mathcal P_1 f_j^+$ subtracted on the negative side. Variation of constants gives
\begin{equation}
 a_j(t)=t^{\mathsf A_b}a_j(1)-\int_t^1(t/s)^{\mathsf A_b} f_j^+(s)\frac{\dd s}s,\qquad
 p_j(t)=\mathcal P_1 a_j(t)+\int_0^t(s/t)^{\mathsf B_b}f_j^-(s)\frac{\dd s}s .
\end{equation}
Here $\mathcal P_1 a=(0,4L_b O_b a_\phi/b,2bL_b O_b a_\phi/3)$, $L_b=\operatorname{artanh}(b/w)$ and $O_b f=[f(b)-f(-b)]/2$. To see how the angular sum becomes an integral, scale to unit half-length. The regular scalar propagator multiplies $(z^2-1)P_\ell''(z)$ by $u^\ell$ for $\ell\ge2$, with $P_\ell$ a Legendre polynomial. The multiplier uses $u^{\ell+1}P_\ell$ and the homogeneous coordinate uses $u^{\ell-1}P_\ell$. The triangular mixing from multiplier to coordinate carries $(u-u^{-1})u^\ell/[2(2\ell-1)(2\ell+1)(2\ell+3)]$. Pole kernels are obtained by transposition under $[w^{-1}]fg$. The generating function $(1-2zu+u^2)^{-1/2}$, its derivatives and integrals supply these kernels.

Restoring the scale and constants gives the heavy field $A_j$. Complete the regular light field with $\mathcal T P_-A_j(1)$ minus the integral from $t$ to 1 of $[Y_s^j]P_+\mathcal F(B_{<j}+Y_s^jp_{B,j})\,\dd s/s$. At $j=2$ the action through $Y_s^5$ now gives both the 3SF and 4SF rows by the inversion of the separation above and the mass inversion below. Keeping only a scalar value at either end would lose the incident slopes in $\eta_j$.

\subnote{Conversion to masses at fixed background coupling}
Set $y=y_s$ and solve $z=X\exp[-\mathcal W_x(z,y)]$ for $z=x_s$ order by order in $y$, with $z(0)=X$. Here the subscripts on $\mathcal W$ denote partial derivatives. The remaining equation is $y=Y\exp[-\mathcal W_y(z(y),y)]$. Using $Y\partial_Y(GV/r)=y-Y$ and writing $V/m_B=\sum_n q^n V_n(X)$, $q=m_B/m_A$, Lagrange inversion gives
\begin{equation}
 V_{l-1}(X)=\frac{X^{l-1}}{l^2}[y^{l-1}]\exp[-l\mathcal W_y(z(y),y)]-\delta_{l1}.
\end{equation}
Expanding the auxiliary energy as $\mathcal W=\sum_l y^l W_l(X)$ gives $W_1=\operatorname{artanh}X$ and $W_2=2X^2(1-XW_1/3)/(1-X^2)^2$. With $\rho_0=e^{-W_1}$, the first two coefficients are $V_0=\rho_0-1$ and $V_1=-X\rho_0^2[2W_2-X(W_1')^2]/2$. For the equal-mass comparison we hold the total mass fixed, so that $X=U/(1+q)$ and $V/\mu=(1+q)V/m_B$. The coefficient of $\nu$ in $V/\mu$ is then $\Phi_1(U)=V_0(U)-UV_0'(U)+V_1(U)$. At equal mass $p_N(1/4)=2^{1-N}\sum_{a+b=N+1}c_{ab}$.

\subnote{The first terms omitted by the mass-ratio expansion}
Write $u_A=m_A/M$, $u_B=m_B/M$ and $p_N=[U^N]V/\mu$. Each ordered mass pair contributes $c_{ab}u_A^{a-1}u_B^{b-1}$ at $N=a+b-1$. For $a>b$ the pair and its exchange therefore give $c_{ab}\nu^{b-1}T_{a-b}$, where
\[
 T_j=u_A^j+u_B^j,\qquad T_0=2,\quad T_1=1,\quad T_j=T_{j-1}-\nu T_{j-2}.
\]
For $a=b$ count the term $c_{aa}\nu^{a-1}$ once. It follows that $\deg_\nu p_N\le\lfloor(N-1)/2\rfloor$. The first two omitted powers in the respective approximations to $P=-\sum_{N\ge1}U^{N-1}p_N$ follow from
\[
\begin{aligned}
 {}[\nu^2]p_5&=c_{33}-2c_{42}+2c_{51}
 =-\frac{141}4+\frac{62}3-\frac34=-\frac{46}3,\\
 {}[\nu^3]p_7&=c_{44}-2c_{53}+2c_{62}-2c_{71}
 =-\frac{5852}9+\frac{37651}{72}-\frac{380}9+\frac58=-\frac{1520}9 .
\end{aligned}
\]
Since $P=-V/(\mu U)$, both leading corrections are positive. At fixed frequency the second line contributes $+1520/9$ to the circular Lagrangian as shown in Note~\ref{note:orbit}.

\subnote{Diagonal coefficients and exchange symmetry}
At order $G^N$ the ordered pairs have $a+b=N+1$. Through $G^{36}$ there are 666 pairs and 18 diagonal entries, hence 342 independent coefficients under exchange (Supplementary Table~\ref{tab:static}). Before exchange, 324 ordered entries at odd powers of $G$ suffice to generate the other 342 at even powers of $G$.

The first new entry in row $n$ after exchange is $c_{n+1,n+1}$ at $G^{2n+1}$. One cubic field calculation yields
\begin{equation}
 c_{66}=-\frac{10937482}{27}\quad(5{\rm SF}),\qquad
 c_{77}=-\frac{6178169635277}{518400}\quad(6{\rm SF}).
\end{equation}
Exchange then covers all powers through $G^{14}$. The degree of a local nonlinear coupling follows a different count. A sixth-degree response first contributes at $G^{13}$ in these variables.

\subnote{Truncation tests of the field and the local response}
To test the dependence on the cubic metric perturbation, we rescale only that perturbation by $\tau$ at $j=3$, evaluate the action, and convert the sources to masses. The coefficient of $X^6Y^6$ in $GV/r$ is
\begin{equation}
 c_{66}(\tau)=-\frac{10937482}{27}+\frac{151153378}{4725}(1-\tau)^2 .
\end{equation}
Relative to $\tau=1$, the magnitude decreases by a fraction $0.07897$ at $\tau=0$ along this trial family. Independently, let $h$ count the total degree in the force parameter, nonconstant scalar multipoles, and gauge-fixing multiplier in the local action, retaining the full coordinate dependence. Each factor is at least of order $x_sy_s$, and the action at A carries an additional $x_s$. A term with $h=6$ starts at $x_s^7y_s^6$ and cannot contribute to $x_s^6y_s^6$. Even parity in the total source degree excludes degree 13. Repeating the calculation without terms of degree $h\ge6$ leaves $w_{66}=3561548/135$ and $w_{77}=838130732/2025$ unchanged. The sixth-degree term contributes $64/675$ to $w_{86}$ and $-64/675$ to $c_{86}$. These separate contributions depend on the choice of variables.

\subnote{Gauge dependence and analytic continuation at fixed order}
For variable gauge weight $\lambda$ in the local point-source prescription, the cubic source term is $3![y_s^3]\mathcal W=F_0(x_s)+\lambda F_1(x_s)+\lambda^2F_2(x_s)$. In particular, $\bar\Gamma_{3,3}=24+480\lambda^2$. At unit weight the sum of the three functions gives the function $H$ in the formulas for $d_i$ in Methods~\ref{method:accuracy}, with $t=x_s$. The diagrammatic identification here uses the unit-weight tensor inverse.

The endpoint behavior of a fixed physical row requires extra analytic assumptions. Suppose the auxiliary rows continue to the plane cut from $\pm1$ along the real axis away from zero and admit the sectorial endpoint expansion in which $D^{2n}V_n/(X^n\rho_0^{n+1})$ has a nonzero leading polynomial of degree $n$ in $\ln D$ at both ends. Here $D=1-X^2$ and $\rho_0=\sqrt{(1-X)/(1+X)}$. For fixed $n\ge1$, $\rho_0$ scales as $D^{1/2}$ near $+1$ and as $D^{-1/2}$ near $-1$. The singular powers of $V_n$ are then $(3n-1)/2$ and $(5n+1)/2$, respectively, up to logarithms. The corresponding radius of convergence in $X$ is one under these assumptions. This argument keeps $n$ fixed throughout. The bounds in Note~\ref{note:bounds} use separate estimates at finite mass ratio.

\subnote{A finite-order comparison}
In standard harmonic gauge we expand the expression for the second self-force potential in Ref.~\cite{Liu:2026bpp}. The Legendre functions $Q_\ell(1/X)$ start at $X^{\ell+1}$, so only finitely many adjacent pairs contribute at each power. All 34 coefficients $c_{a,3}$, $1\le a\le34$, agree exactly through $G^{36}$.

\begin{figure}[htbp]
\centering\includegraphics[width=\textwidth]{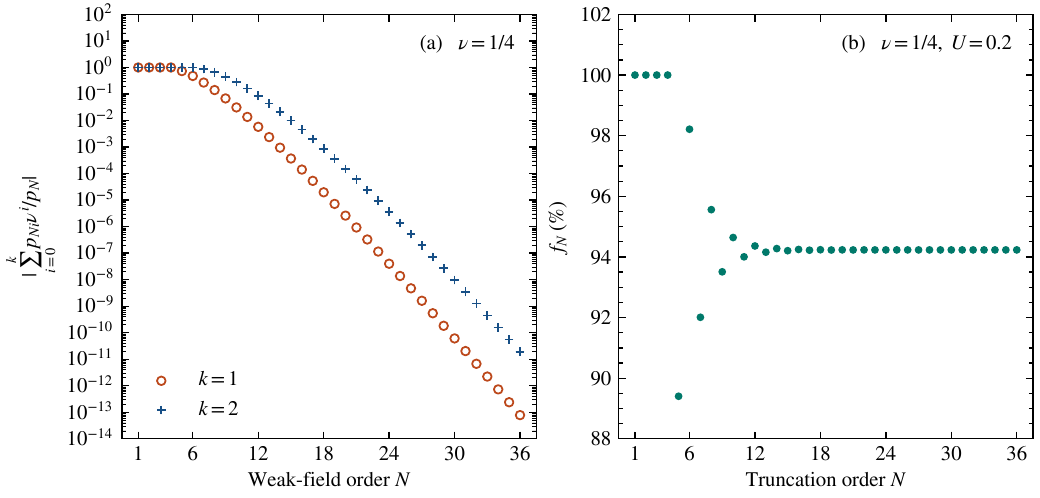}
\caption{\textbf{Individual weak-field orders and their accumulated effect.} \textbf{a}, For $\nu=1/4$ the absolute fraction supplied by powers through $k=1$ (circles) or $k=2$ (crosses) in $p_N=\sum_i p_{Ni}\nu^i$. Coincident points at low order have unit fraction. \textbf{b}, The fraction $f_N$ of the correction to the probe limit at $U=0.2$ from the resummed linear term. Each marker uses an integer $N$, with no interpolation.}
\label{fig:orders}
\end{figure}

Figure~\ref{fig:orders} compares the linear and quadratic approximations at individual orders. The second panel uses a different truncation. With $\Phi_1$ as above, define the linear fraction
\begin{equation}
 f_N=\frac{\nu\Phi_1}{\nu\Phi_1+\sum_{j=1}^N U^j[p_j-p_{j0}-\nu p_{j1}]}.
\end{equation}
Only the terms with mass power at least two are truncated. This yields $f_{36}=94.23\%$ at $U=0.2$. The finite quadratic comparison in Methods~\ref{method:accuracy} instead uses the explicit $\widetilde P_2$ and a denominator $P^{[36]}-P_0$.
In $p_N(\nu)$ the coefficients of $1$ and $\nu$ at $N\ge3$ are $c_{N,1}$ and $c_{N-1,2}-(N-1)c_{N,1}$, respectively. For $N=1,2$ the linear coefficient vanishes. Here $N$ denotes the power of $G$. The second column gives the fraction of a single coefficient due to the constant and linear terms. The last column gives the percentage of the correction to the probe limit due to the resummed linear term at $U=0.2$.
\begin{center}\small
\begin{tabular}{rccc}
\toprule
$N$ & Fraction of $p_N(1/4)$ & $0.2^N p_N(1/4)$ & $100 f_N$\\
\midrule
12 & $5.787\times10^{-3}$ & $1.052\times10^{-5}$ & 94.3619\\
18 & $1.968\times10^{-5}$ & $4.268\times10^{-7}$ & 94.2371\\
24 & $3.989\times10^{-8}$ & $2.291\times10^{-8}$ & 94.2319\\
36 & $7.819\times10^{-14}$ & $9.947\times10^{-11}$ & 94.2316\\
\bottomrule
\end{tabular}
\end{center}
\subsection{Static propagator and the radiation zone}
\label{note:propagator}
\subnote{Recursion for a moving source}
Let $\mathcal E(g;m_B,e)$ denote the functional derivative of the gauge-fixed action with respect to the metric, with $e$ counting time derivatives. In coordinates translated with A the time derivative becomes $e(\partial_t-\mathbf v_A\cdot\nabla)$. Denote the static metric of A by $\bar g$. At order $m_B^i e^s$ the equation for the metric coefficient $h_{i,s}$ gives
\begin{equation}
 h_{i,s}=-\HH_0^{-1}[m_B^i e^s]\mathcal E(g_{<};m_B,e),\qquad
 \HH_0=\mathcal E_g(\bar g;0,0).
\end{equation}
The metric $g_{<}$ contains $\bar g$ and the lower-order perturbations. At first order in $m_B$, write $h_s=h_{1,s}$, expand the operator as $D_0+eD_1+e^2D_2$, and denote the source coefficients by $J_s$. The first three field equations are
\begin{equation}
 D_0 h_0=J_0,\qquad D_0 h_1=J_1-D_1 h_0,\qquad
 D_0 h_2=J_2-D_1 h_1-D_2 h_0 .
\end{equation}
The decomposition under time reversal persists at higher orders in $m_B$. For instance, in areal radius $R$ the scalar radial operator contains $R^{\kappa-1}[\ell(\ell+\kappa)-F(R)D^2-\kappa D]$, with $D=R\partial_R$ and $F=1-2g_dm_A/R^\kappa$. Keeping $F$ unexpanded retains all powers of the background coupling. The full operator has three time-even and two time-odd sectors (Methods). At a moving interface $R_B(t)$ the time derivative of a piecewise field $\Theta(R_B-R)h_-+\Theta(R-R_B)h_+$ contains the distributional term $\dot R_B\delta(R-R_B)(h_--h_+)$. This term contributes when the differentiated field has a jump, as for a discontinuous radial derivative.

\subnote{Complementary truncation in two zones}
Let $b=n+1$ be the mass degree of the action term of interest. Each radiation propagator contributes $e^\kappa$. At mass degree $i$, let $t_i$ and $z_i$ denote the highest retained orders in $e$ of the near-zone and radiation fields, respectively, at $\kappa=1$. The omitted orders start at $t_i+1$ and $z_i+1$. The second variation of the wave action scales as $e^{-1}$ at $\kappa=1$. To keep all quadratic errors beyond $e^{2k}$, it suffices to impose
\begin{equation}
 t_i+t_{b-i}+2>2k,\quad t_i+z_{b-i}+2>2k,\quad
 z_i+z_{b-i}+2>2k+1 .
\end{equation}
The choice $t_i=k-\mathbf 1_{2i>b}$ and $z_i=k$ satisfies these inequalities, including pairs of total mass degree below $b$ by monotonicity. Distributing a total order $w$ between time derivatives and radiation propagators gives $w+1$ near-zone coefficients and $w$ radiation-zone coefficients. We sum these multiplicities over $i$ and $w$. When evaluating the action we retain the Taylor expansion of the incident wave through the required order, including one additional power in the radiation-zone density from the wave kinetic term. We expand $\exp(\ell_w\eps\ln e)$ only after combining the poles to retain the finite logarithms.

For an action term of order $m_B^{n+1}e^{2k}$, the mass-derivative method requires at most $(n+1)(2k+1)^2-1$ coefficients of the two-body fields. Direct evaluation of the stationary action reduces this upper bound to
\begin{equation}
 (n+2)k(k+1)+(k+1)\left\lceil\frac{n+2}{2}\right\rceil-1 .
\end{equation}
The subtraction of one removes the known background. Each coefficient corresponds to a tensor field at fixed mass degree, derivative order, and number of radiation propagators. The count excludes the isolated-body calculation. The number of angular modes and integrations can differ between coefficients.

For example, a discarded term of order $m_B^2$ can multiply a discarded term of order $m_B v_{\rm orb}^2$ at the target $m_B^3v_{\rm orb}^2$. We retain at least one member of each complementary pair. The two counts are 35 and 15 at 3SF, $v_{\rm orb}^2$, and 74 and 29 at 2SF, $v_{\rm orb}^4$.

\subnote{Uniform incident wave and the quadrupole tail}
Let $f(r)$ denote the static Lagrangian including the rest energies, and set $D_r=r\partial_r$. For a spatially uniform incident metric perturbation $H_{\mu\nu}$, define $a=H_{00}$, $b_0=n^iH_{0i}$, and $c=n^i n^jH_{ij}$, with $\mathbf n$ along the separation. An affine coordinate transformation removes the mixed time-space term and rescales the time and separation in the stationary action,
\begin{equation}
 \mathcal F[H]=\sqrt{1+a}\, f\left(r\sqrt{1-c+b_0^2/(1+a)}\right).
\end{equation}
The linear term is $(af-cD_rf)/2$. The quadratic term is $[-fa^2-2acD_rf+4b_0^2D_rf+c^2(D_r^2-2D_r)f]/8$. These variations fix the near-zone vertices for the radiative contribution at derivative order two. The instantaneous interaction also depends on relative mass currents.

For circular motion, the relative 1PN corrections to the radiated power from the mass quadrupole, mass octupole, current quadrupole, and conversion of the orbital radius sum to $-1247/336-35\nu/12$. The 1PN correction to the mass monopole in the tail contributes $-\nu/2$. With $M=m_A+m_B$, $\nu=m_A m_B/M^2$, and $x=(GM\Omega_\phi)^{2/3}$, applying $\Omega_\phi\partial_{\Omega_\phi}-1$ to the circular Lagrangian reproduces the logarithmic binding energy through 5PN~\cite{Blanchet:2019rjs},
\begin{equation}
 E_{\rm circ}^{\log}=-\frac{M\nu x}{2}\nu x^4\ln x
 \left[\frac{448}{15}-\left(\frac{4988}{35}+\frac{656}{5}\nu\right)x\right].
\end{equation}

\subnote{Signs and normalization of the overlap}
Let $v_r$ and $v_t$ denote the radial and transverse components of the relative velocity. Write $g=D_rf$, $h_r=D_r^2f$ for $f=-M-V$. The linear incident vertex has energy $-f$ and spatial stress $g n_i n_j$. The squared time derivative of this stress is $(h_r^2v_r^2+2g^2v_t^2)/r^2$, whereas the energy derivative is $-g v_r/r$. The logarithmic term of the cubic wave vertex comes from the second-order frequency expansion of the three propagators at small radius $s$. Each spatial propagator is proportional to $s^{-\kappa}[1-\omega^2s^2/(2(2-\kappa))+\cdots]$. Angular averaging the two differentiated legs gives $\kappa^2\omega_3^2/[2(2-\kappa)]-\kappa(\omega_1^2+\omega_2^2)/2$, equal to $\omega_1\omega_2$ in three dimensions by frequency conservation. The two radial integrals give opposite simple poles. With the positive sign at the outer endpoint of the near zone, the contraction gives
\begin{equation}
 {\rm Res}_{N,{\rm IR}}L^{[2]}=-{\rm Res}_{F,{\rm UV}}L^{[2]}
 =\frac{G^2}{r^2}\left(-f+\frac{g}{3}\right)
 \big[(h_r-g)^2 v_r^2+4g^2 v_t^2\big].
\end{equation}
Since $g=-rF$ and $h_r-g=-r^2F'$, this yields the force formula in Methods~\ref{method:overlap}. The outer integral carries $R^{-2\eps}/(2\eps)$ at a separation scale $R$. Expanding it produces $-2\ln R$ times its residue. The complementary interior integral has the opposite scale derivative. Worldline ultraviolet poles remain separate. For example, at $G^6m_A^4m_B^3$ the transverse and radial residues for motion of B alone contain $209/2-110=-11/2$ and $1451/6-643/3=55/2$ beyond the overlap.

For $F\propto r^{-2}$, $rF'=-2F$ and both velocity components have the same residue. The ratio is taken before extracting individual mass powers.

\subnote{Self-force checks}
To extract 2SF put $f/m_A=-1+q f_1+q^2 f_2+\cdots$, $f_1=-1-V_0$, $f_2=-V_1$. Define $\Theta=X\partial_X$, $g_i=-\Theta f_i$, $u_i=(1+\Theta)g_i$ and $w_0=-f_1+g_1/3$. The coefficients multiplying $m_B^3/m_A^2$ in the two residues are
\begin{equation}
\begin{aligned}
 R_T&=4X^2(2g_1g_2+w_0g_1^2)=4X^4-\tfrac{64}3X^5+110X^6-332X^7+\cdots,\\
 R_R&=X^2(2u_1u_2+w_0u_1^2)=4X^4-\tfrac{88}3X^5+\tfrac{643}3X^6-856X^7+\cdots .
\end{aligned}
\end{equation}
The force squared starts at $q^2$, so the cubic response needs no $V_2$. Both the series and the closed expressions follow from $V_0$ and $V_1$.

Substitute $f/m_A=-1-q(1+V_0)-q^2 V_1+\cdots$ from Note~\ref{note:self_force}. With $D=1-X^2$ and $Z=\operatorname{artanh} X$ the 2SF residues after removing $m_B^3/m_A^2$ are
\begin{equation}
\begin{aligned}
 R_T&=\frac{4X^4(1-X)^3}{3D^{11/2}}
 \big[11X^4-29X^3+36X^2-7X+3+8X^3(X-2)Z\big],\\
 R_R&=\frac{X^4(X-2)(1-X)^3}{3D^{15/2}}
 \big[41X^5-181X^4+244X^3-169X^2+23X-6+16X^3(2X^2-5X+5)Z\big].
\end{aligned}
\end{equation}
The radial and transverse residues at 1SF and 2SF agree with the expansion of the long-wavelength vertices from $G^4$ through $G^{18}$. At 2SF the convolution of the static mass coefficients extends the comparison through $G^{36}$. At PM order $m$ the mixed velocity coefficients $C_R,C_T$ enter $\Pi=C_R+(m\kappa-1)C_T$. Its finite part includes $m\,{\rm Res}\,C_T$. In particular $\Pi_{52}=1612/(5\eps)+170054/45-23689\pi^2/192+O(\eps)$, where the subscripts denote the powers of $m_A$ and $m_B$ in the bare orbital Lagrangian before angular integration.

\subnote{Independent responses measured by prescribed motions}
At fixed lower orders and boost boundary variation, quotient the new scalar interactions by total time derivatives. Restricting first to each fixed end and then to common motion gives the following counts for a general ordered sector.
\begin{center}
\begin{tabular}{rrrrr}
\toprule
Derivative order & New functions & Both fixed-end tests & Additional common motion & Missing\\
\midrule
2 & 3 & 3 & 0 & 0\\
4 & 13 & 11 & 2 & 0\\
6 & 52 & 33 & 4 & 15\\
8 & 195 & 89 & 8 & 98\\
\bottomrule
\end{tabular}
\end{center}
Exchange reduces the four-derivative count to eight in the $m_A^3m_B^3$ sector. At six derivatives a common quadratic variation alone leaves seventeen directions. The term $r^2v_r^2 a_{AR}a_{BR}$, with $a_{iR}=\mathbf n\cdot\mathbf a_i$, vanishes for either fixed end, rigid translation and circular motion. In the $G^4m_A^3m_B^2$ sector the circular and specified near-circular projections together constrain only two of the remaining fifteen combinations. The two orbital projections can be evaluated without reconstructing the full off-shell action.
\subsection{Common acceleration and the cubic term in the symmetric mass ratio}
\label{note:acceleration}
\subnote{Dependence on the rotation center}
Let $v_{\rm circ}=r\Omega_\phi$ denote the relative speed on a circular orbit. The signed positions of A and B relative to the rotation center are $-\chi r$ and $(1-\chi)r$, respectively. The midpoint displacement in units of $r$ is $\sigma=1/2-\chi$. After factoring out $m_A^3m_B^3(g_d/r^\kappa)^5$, exchange symmetry requires the coefficient of $v_{\rm circ}^4$ to be even in $\sigma$. In the direct 6PN term we set $\chi=m_B/M$. Post-Newtonian corrections to the rotation center enter separately through the stationary orbit. Extracting the coefficient of $\nu^3$ in $\nu^2[c_0+c_2(1/4-\nu)+c_4(1/4-\nu)^2]$ eliminates $c_0$.

In the instantaneous rest frame of the midpoint, $\dd\tau=\dd t/\gamma_c$ with $\gamma_c=(1-\sigma^2v_{\rm circ}^2)^{-1/2}$. The relative transverse speed and the signed acceleration of the midpoint are $v_*=\gamma_c^2v_{\rm circ}$ and $r a_*=-\gamma_c^2\sigma v_{\rm circ}^2$. To isolate the terms in $v_{\rm circ}^4$ proportional to $\sigma^2$ or $\sigma^4$, assign a monomial $v_{\rm circ}^m\sigma^n$ the grade $m-n$. The boost factor has grade zero, while $v_*$ and $ra_*$ each have grade one. Through grade two the possible scalars are the static term, $ra_*$, $v_*^2$, and $r^2a_*^2$. The linear acceleration term is odd under exchange, and the relative velocity is orthogonal to the common acceleration. The radial component of the relative acceleration follows by differentiating the constant squared separation twice. Converting the action back to coordinate time gives
\begin{equation}
 F^{33}(v_{\rm circ},\sigma)=S/\gamma_c+
 \gamma_c^3(K_c v_{\rm circ}^2+\Aacc \sigma^2 v_{\rm circ}^4)
 +\text{terms of grade at least three}.
\end{equation}
Here $S=141/4$ in the Lagrangian convention. The quadratic response at the midpoint is
$K_c=-161/(6\eps)-1673/8+241\pi^2/16+141/32+\ord(\eps)$.
Expanding the boost factors gives $c_4=-S/8$ and $c_2=3K_c/2+\Aacc$. Let $C$ and $H$ denote the fourth-order coefficients for rotation about A ($\sigma=1/2$) and about the midpoint ($\sigma=0$), respectively. Since $C-H=c_2/4+c_4/16$, the displacement of the rotation center gives
\begin{equation}
 \Aacc=4(C-H)+S/32-3K_c/2 .
\end{equation}

Reconstructing $H$ from $C$ and $\Aacc$ imposes this identity. A separate projection follows by differentiating the same quartic diagrams with respect to $\chi$ at $\chi=0$. The derivative is $-c_2-c_4/2=-\Aacc-3K_c/2+S/16$. The two projections agree in the double and simple poles and in the finite part.

\subnote{Static evaluation in the accelerated frame}
For uniform acceleration along the axis $\xi$, the lapse is $N=1+a\xi$. The transformation to inertial coordinates is $t=(a^{-1}+\xi)\sinh(a\tau)$, $x_{\rm lab}=(a^{-1}+\xi)\cosh(a\tau)-a^{-1}$. Even when the field is stationary in the accelerated frame, the boost generator $\mathcal B_g$ acts on its Cartesian tensor indices. The action per unit $\tau$ is
\begin{equation}
 S(a,g)=\frac{1}{16\pi G_d}\int\dd^d x\,N
 \mathcal L_g(g,\partial_i g,\partial_tg=a\mathcal B_g g/N)
 -\sum_i m_i N(\xi_i)\sqrt{g_{00}(\xi_i)} .
\end{equation}
Differentiating the field equation with respect to $a$ gives $H_*\,\partial_a g|_0=-S_1'[g_*]$, where $H_*=S_0''[g_*]$ is the static two-center Hessian. Substitution gives the quadratic response in the main text. With the same gauge and endpoint conditions, $H_*=\HH_0+\Delta H$ with $\Delta H=\ord(m_B)$. Only finitely many terms of $H_*^{-1}=\HH_0^{-1}-\HH_0^{-1}\Delta H\HH_0^{-1}+\cdots$ contribute at any fixed order in $m_B$.

\subnote{From auxiliary sources to physical masses}
Here $W_i$ denotes the coefficient of $a^i$ in the action at fixed auxiliary sources $J_A$ and $J_B$. Eliminating the variation of the sources by stationarity subtracts $b^{\rm T}D^{-1}b/2$, where $D_{ij}=\delta_{ij}/J_i+\partial_i\partial_jW_0$, $b_i=\partial_i W_1-\xi_i\partial_iW_0$, and $\partial_i=\partial_{J_i}$. The second subscript in $W_{i,ab}$ labels the powers of the two sources. In the $m_A^3m_B^3$ sector the conversion also generates terms from lower orders evaluated at the stationary sources. One such term is $-(8t+6s+21)W_{2,21}$, with $s=W_{0,31}$ and $t=W_{0,22}$. Since $s=1/3+\eps/2+\cdots$, $t=2+(11-15\pi^2/32)\eps+\cdots$, and $W_{2,21}=-11/\eps-1/6+\cdots$, the product of the pole with the terms linear in $\eps$ contributes $1001-165\pi^2/4$ to the finite part.

In units of $r^2 m_A^3m_B^3(g_d/r^\kappa)^5$, the fixed-source result, the shift from source conversion, and their sum are
\begin{equation}
\begin{aligned}
 W_{2,33}&=-\frac{242}{9\eps^2}-\frac{4973}{135\eps}-\frac{570358}{675}-\frac{389}{24}\pi^2,\\
 \Aacc-W_{2,33}&=\frac{950}{3\eps}+\frac{1371277}{720}-\frac{379}{4}\pi^2,\\
 \Aacc&=-\frac{242}{9\eps^2}+\frac{37777}{135\eps}+\frac{11443427}{10800}-\frac{2663}{24}\pi^2+\ord(\eps).
\end{aligned}
\end{equation}

\subnote{An auxiliary accelerating pair}
As a separate test of the local dynamics, we set $G=c=1$ and consider an unsupported, uniformly accelerating solution with opposite-sign masses and zero total four-momentum. Normalize the boost time $\eta$ to unit surface gravity. The distances $X_i$ from the acceleration horizon set the local time rates. A common transverse drift $c_{\rm d}=\dd x/\dd\eta$ gives $v_A^{\rm loc}-v_B^{\rm loc}=c_{\rm d}(1/X_A-1/X_B)$. A displacement in the acceleration plane probes the longitudinal response. Let $K_0$ be the unperturbed boost charge and $\mathcal I_i$ the linear momentum response to the corresponding displacement rate. Define $\xi_{\rm a}^2=(m_A+m_B)^2/|m_A m_B|$. With the mean displacement as reference, the fourth-order inverse inertias are
\begin{equation}
 b_i=[\xi_{\rm a}^4]\frac{\xi_{\rm a}^4K_0}{|m_A m_B|\mathcal I_i},\qquad
 b_\perp=\sigma_2=\frac{1195}{48}-\frac{41\pi^2}{32},\qquad
 b_\parallel=\lambda_2=-\frac{757}{48}+\frac{41\pi^2}{32}.
\end{equation}
Here $\sigma_j$ labels the transverse expansion coefficients, distinct from the rotation-center displacement $\sigma$. The solution regular on the future horizon loses momentum. Referencing the longitudinal displacement to the upper or lower source shifts the raw reading by $+8/5$ or $-8/5$. At the mean displacement the numerical horizon calculation gives $-3.124\pm0.003$, consistent with $\lambda_2$. The dissipative shift is removed in the conservative comparison.

Denote by $a_{nk}$ and $\bar d_{nk}$ the coefficients of $\nu^ku^n$ in $A$ and $\bar D$. The 3PN conversion gives
\begin{equation}
 a_{41}=\sigma_2+103/16=94/3-41\pi^2/32,\qquad
 \sigma_2+\lambda_2=73/8=\bar d_{31}/2-135/8.
\end{equation}
The second relation fixes $\bar d_{31}=52$. At this order the $\pi^2$ velocity coupling is proportional to $\partial_i\partial_j(1/r)$. Its trace vanishes away from the sources, removing the constant from the radial combination. In the conservative half-angle $\chi_{\rm cons}/2=\sum_m\chi_m^{\rm cons}/j^m$, the corresponding coefficient is $[\nu p^3]\chi_3^{\rm cons}=-2(\sigma_2+\lambda_2)/3-359/12=-36$, with $p$ and $j$ defined in Note~\ref{note:scattering}.

\subnote{Scope of the inertial comparison}
For two local, boost-covariant conservative actions polynomial in the masses, hold the lower orders and boost charge fixed. At order $\xi_{\rm a}^{2k+2}$ in the normalized inverse inertias, the local variations for $k\ge1$ satisfy
\begin{equation}
 \delta a_{2k+2,k}=(-1)^{k+1}\delta\sigma_{k+1},\qquad
 \delta\bar d_{2k+1,k}=2(-1)^{k+1}(k\delta\sigma_{k+1}+\delta\lambda_{k+1}).
\end{equation}
These relations assume the same local action describes the two backgrounds after removing their exterior contributions. For orbital speed $v_{\rm orb}$, the orbital tail contains $\ln v_{\rm orb}^2$ and $\ln3$ absent in the auxiliary drift. A 5PN test uses the potential plus ordinary tail (P+T) prescription. Removing the auxiliary far zone and subtracting the local orbital tail conversion $N_\parallel$ gives
\begin{equation}
\begin{aligned}
 \lambda_3^{\rm near}&=\frac{515400937}{604800}-\frac{32549\pi^2}{384}-\frac{1421}{240}\ln2,\\
 \lambda_3^{\rm ext}-\lambda_3^{\rm far}&=\frac{1414451}{604800}-\frac{23}{48}\ln2-\frac{32}{5}\gamma_E,\qquad
 N_\parallel=\frac{218188}{1575}-\frac{32}5(\gamma_E+\ln2),\\
 \lambda_3^{\rm P+T}&=\lambda_3^{\rm near}+\lambda_3^{\rm ext}-\lambda_3^{\rm far}-N_\parallel
 =\frac{36085933}{50400}-\frac{32549}{384}\pi^2 .
\end{aligned}
\end{equation}
Some coefficients in the first two lines were inferred from high-precision numerical values. With the known $a_{41},a_{51},a_{62},\bar d_{31},\bar d_{41}$ in this prescription, eliminating $\sigma_3$ via $a_{62}=-2a_{51}-39\sigma_2/4-\sigma_3-198713/20160$ gives
\begin{equation}
 (\bar d_{52})_{\rm P+T}=-11a_{51}-2\bar d_{41}-183\sigma_2/4-3\lambda_2/2-4\sigma_3-2\lambda_3-1895513/11200
 =-\frac{1358509}{225}+\frac{306545}{512}\pi^2 .
\end{equation}
This reproduces the known radial coefficient with finite two-radiation terms excluded. The physical scattering calculation below uses positive masses throughout.
\subsection{Relative motion and four-loop integrals}
\label{note:four_loop}
\subnote{Circular and radial perturbations with A fixed}
The direct symmetric term carries an overall factor $\nu^2$. The shift $\chi=m_B/M$ from A to the Newtonian center of mass is of order $\nu$ near the probe limit, so we can set $\chi=0$ when extracting the $\nu^2$ coefficient. After removing $g_d^5m_A^3m_B^3$, define the radial and transverse velocities $v_r=\dot r$, $v_t=r\dot\phi$, the scaled accelerations $a=r\dot v_r-v_t^2$, $b=r\dot v_t+v_r v_t$, and $k=5\kappa$. Integration by parts at general $d$ gives
\begin{equation}
 r^k L_4=A_v v_r^4+B_v v_r^2v_t^2+C_v v_t^4+D_v a v_t^2+H_Ra^2+H_Tb^2 .
\end{equation}
Total derivatives of $r^{1-k}v_r^3$ and $r^{1-k}v_r v_t^2$ eliminate $a v_r^2$ and $b v_r v_t$. On a circular orbit $v_r=b=0$ and $a=-v_t^2$, giving $C=C_v-D_v+H_R$. For a purely radial oscillation about unit radius, the coefficient of the squared amplitude times the fourth power of the frequency in the averaged Lagrangian is $H_R/2$. A spiral with $v_r=V_s r^{k+1}$ and $v_t=J_s/r$ has $a=(k+1)v_r^2-v_t^2$ and $b=0$. In the action the coefficient multiplying $V_sJ_s^2\int\dd r/r$ is $M_{\rm mix}=B_v+(k+1)D_v-2(k+1)H_R$.

For a small oscillation about a circular orbit of radius $r_c$, set $r=r_c(1+\delta\cos\psi)$, $\dot\phi=\Omega_\phi(1-2\delta\cos\psi)$, and $\dot\psi=\Omega_\phi\sqrt{2-\kappa}$. With $h=\delta\cos\psi$ and $v_{\rm circ}=r_c\Omega_\phi$, the expansions through second order are $v_t/v_{\rm circ}=1-h-2h^2$ and $a/v_{\rm circ}^2=-1+\kappa h+(\kappa+1)h^2$. Averaging over $\psi$ gives the coefficient of $r_c^{-k}\delta^2v_{\rm circ}^4$,
\begin{equation}
 E_{\rm ep}=\left(-1+2k+\frac{k(k+1)}4\right)C+
 \frac{2-\kappa}{2}\left[M_{\rm mix}+(2-\kappa)H_R\right].
\end{equation}
The coefficient of $C$ is $33/2+95\eps/4+25\eps^2/4$. We retain the terms proportional to $\eps$ and $\eps^2$ because they multiply poles in the individual integrals.

\subnote{Integral reduction}
We expand each internal propagator as $\sum_{j\ge0}(-1)^j\mathcal D^{2j}/(\mathbf k^2)^{1+j}$. The time derivative $\mathcal D$ acts both on explicit worldline derivatives and on the source phase, which contributes $-i\sum_i\mathbf k_i\cdot\mathbf v_i$. We project the tensor numerators transverse to the momentum transfer at general $d$ and reduce the scalar propagator integrals by integration by parts~\cite{Ruijl:2017cxj}. With integration measure $\dd^d k/\pi^{d/2}$ and unit momentum transfer $\mathbf e$, two bubble integrations reduce the finite seven-line master to
\begin{equation}
 K_7=\int\frac{\dd^3x\,\dd^3y}
 {|\mathbf x|\,|\mathbf x-\mathbf e|^2|\mathbf y|^2|\mathbf y-\mathbf e|\,|\mathbf x-\mathbf y|^2}
 =64\pi^2\Bfour,\qquad
 \Bfour=\beta(4)+\frac{\pi^2}{24}\beta(2).
\end{equation}
Here $\beta(s)=\sum_{n\ge0}(-1)^n/(2n+1)^s$. After inversion in the unit sphere and reflection exchanging the foci, we expand the two Coulomb factors in Legendre polynomials and the inverse-square kernel in Legendre functions of the second kind. Angular integration gives radial weights $\min(r,1)^\ell/\max(r,1)^{\ell+1}$. Splitting the radial integrals at unity separates the two radial orderings. The remaining integral can be written in two equivalent forms,
\[
 \frac{K_7}{32\pi^2}
 =\int_0^1\frac{\arctan z}{z}\ln^2\!\left(\frac{1+z}{1-z}\right)\dd z
 =2\int_0^1\frac{\ln^2 t}{1-t^2}
   \left(\frac{\pi}{4}-\arctan t\right)\dd t
 =2\Bfour .
\]
Here $t=(1-z)/(1+z)$. The odd powers in the arctangent alternate in sign. Their product with the radial kernel produces the Dirichlet beta values. The constant $\Bfour$ enters through a spatial integral before radiation is included. We quote the coefficients in this integral basis without assuming algebraic independence of the constants.

The crossed master multiplies singular reduction coefficients and is needed through order $\eps$. Converting the result of Ref.~\cite{Blumlein:2019zku} to $\eps=d-3$ gives
\begin{equation}
 \frac{M_{36}}{2\pi^2 e^{2\gamma_{\rm E}\eps}}
 =\frac4{\eps^2}-\frac4\eps-32+2\zeta(2)
 -8\eps\left[9-6\zeta(2)\left(\frac{13}{8}-\ln2\right)-\frac{77}{6}\zeta(3)\right]
 +\ord(\eps^2).
\end{equation}

\subnote{Bare amplitudes}
Double poles cancel in the sum of diagrams for each projection with A fixed. The Laurent expansions through order $\eps^0$ are
\begin{equation}
\begin{aligned}
 C={}&\frac{6881}{180\eps}-\frac{1418657949791}{265420800}
 +\frac{3651809309}{9437184}\pi^2+\frac{100974643}{65536}\Bfour
 -\frac{4745}{48}\pi^2\ln2-\frac{15937}{32}\zeta(3),\\
 E_{\rm ep}={}&-\frac{34321}{90\eps}-\frac{32432840243303}{530841600}
 +\frac{82859624501}{18874368}\pi^2+\frac{1517680027}{131072}\Bfour\\
 &-\frac{81701}{96}\pi^2\ln2-\frac{214525}{64}\zeta(3).
\end{aligned}
\end{equation}
Let $C_0$ and $E_0$ denote the finite parts of $C$ and $E_{\rm ep}$, respectively. The radial frequency depends on $C_0-2E_0$. The $C_0$ term comes from the shift of the circular radius, and the $E_0$ term comes from the radial perturbation at fixed radius.

\subnote{A selection rule at nonzero separation}
We hold A fixed and factor out $g_d^5m_A^3m_B^3$. Write $\mathbf v=\dot{\mathbf r}$, $\mathbf a=\dot{\mathbf v}$ and $D_{\mathbf u}=\mathbf u\cdot\nabla$, with the spatial derivative acting only on the separation. In this subsection $v^2=|\mathbf v|^2$ and $a^2=|\mathbf a|^2$. The vector $\mathbf a$ is the relative acceleration, distinct from the common acceleration in Note~\ref{note:acceleration}. We work up to total time derivatives and retain the single-scale local potential before imposing an orbit.

At four time derivatives a term with $N$ vectors built from derivatives of $\mathbf r$ has a spatial coefficient homogeneous of degree $-(k-4+N)$. Its Fourier transform has degree $N-2+4\eps$ at $d=3+\eps$. Each vector contracts with the momentum transfer $\mathbf Q$ or with another vector. Each pair contracted with one another supplies a factor of $\mathbf Q^2$ by homogeneity. Removing a polynomial of degree $N$ leaves the common factor $(\mathbf Q^2)^{-1+2\eps}$. Absorb its Fourier normalization into the coefficients and set $F_\eps=r^{-(1+5\eps)}$.

To perform the time integrations by parts, put $X=i\mathbf Q\cdot\mathbf v$, $Y=\dot X$, $Z=\dot Y$ and $b_Q=-\mathbf Q^2$. The derivative of the phase times a polynomial $P$ gives $\dot P+XP$ after removing the phase. The five terms with no $b_Q$ are $X^4,X^2Y,Y^2,XZ,\dot Z$. Taking $P=X^3,XY,Z$ eliminates $X^2Y,XZ,\dot Z$. Of the five terms with one $b_Q$, the choices $P=b_Q v^2 X,b_Q\mathbf v\cdot\mathbf a$ eliminate $b_Q(\mathbf v\cdot\mathbf a)X$ and $b_Q\mathbf v\cdot\dot{\mathbf a}$. The last term is $b_Q^2 v^4$. Thus the eleven contractions reduce to
\[
 L_4\simeq\left(\alpha D_{\mathbf v}^4+\beta D_{\mathbf a}^2
 +\gamma v^2D_{\mathbf v}^2\Delta+\delta v^2D_{\mathbf a}\Delta
 +\eta v^4\Delta^2+\theta a^2\Delta\right)F_\eps .
\]
At $r>0$, $\Delta F_\eps=4\eps(1+5\eps)r^{-3-5\eps}$. For regular momentum-space coefficients only the first two operators survive. At $d=3$ they give $9H_4$ and $-H_2$, where
\[
 H_4=\tfrac19D_{\mathbf v}^4(1/r)=(v^4-10v^2v_r^2+35v_r^4/3)/r^5,\qquad
 H_2=-D_{\mathbf a}^2(1/r)=(|\mathbf a|^2-3a_r^2)/r^3.
\]
The regularity condition matters. For example $\delta=1/\eps$ gives $-12a_r v^2/r^4$ in the limit, finite at nonzero separation. The selection rule alone does not determine which constants satisfy it.

\subnote{Test of the six coefficients}
Write $r^k L_4=fv^4+mv^2v_r^2+j_vv_r^4+gr a_rv^2+hr^2|\mathbf a|^2+i_ar^2a_r^2$ after time integration by parts. For each constant $\mathcal C$ in the table we obtain
\[
 [\mathcal C](f,m,j_v,g,h,i_a)=
 (A_4,-10A_4,35A_4/3,0,A_2^{(a)},-3A_2^{(a)}),\qquad
 [\mathcal C]L_4=A_4 H_4+A_2^{(a)}H_2 .
\]
\begin{center}
\begin{tabular}{@{}lrr@{}}
\toprule
$\mathcal C$ & $A_4$ & $A_2^{(a)}$\\
\midrule
$\Bfour$ & $-234587373/65536$ & $-10486313/4096$\\
$\pi^2\ln2$ & $2521/16$ & $3077/24$\\
$\zeta(3)$ & $45363/32$ & $15325/16$\\
\bottomrule
\end{tabular}
\end{center}
The $v^4$ and acceleration-squared terms fix the two amplitudes. The four other entries test the angular dependence before projection. For comparison the pure $\pi^2$ coefficient of $g$ is $-59255/96$.

\subnote{A test for poles in the trace terms}
The six components also allow a converse test. Let $\mathbf u=(f,m,j_v,g,h,i_a)^{\mathsf T}$ for a given constant and keep the basis above at generic $d$. We factor out the zero associated with each operator that contains a Laplacian. The differentiation formulas give
\[
 \mathbf u=N(\eps)(\alpha,\beta,\eps\gamma,\eps\delta,\eps\eta,\eps\theta)^{\mathsf T},\qquad
 N(0)=\begin{pmatrix}
 9&0&-12&0&24&0\\
 -90&0&60&0&0&0\\
 105&0&0&0&0&0\\
 0&0&0&-12&0&0\\
 0&-1&0&0&0&4\\
 0&3&0&0&0&0
 \end{pmatrix}.
\]
In particular $\Delta^2 F_\eps=4\eps(1+5\eps)(3+5\eps)(2+4\eps)r^{-5-5\eps}$. Since $\det N(0)=-21772800$, a column $\mathbf u$ regular at $\eps=0$ permits at most simple poles in the four trace coefficients. Their residues are the last four entries of $N(0)^{-1}\mathbf u(0)$. They vanish precisely when the six entries have the two-amplitude form above. For the terms proportional to $\pi^2$ alone, the four residues in the same order are
\[
 \left(\frac{196183}{10080},\frac{59255}{1152},-\frac{80609}{26880},-\frac{911}{48}\right).
\]
The pole criterion applies to the sum of diagrams in the specified operator basis, since individual poles can cancel. In the unprojected interaction with one end fixed, the $\pi^4$ term in the $m_A^4m_B^2$ sector has $(A_4,A_2^{(a)})=(-45303/524288,-88943/32768)$ in the corresponding mass normalization. The $\pi^4$ difference between full observables in Note~\ref{note:scattering} arises from a lower-order iteration.

\subnote{Projection onto circular and slightly eccentric orbits}
For coefficients that are regular at $\eps=0$ and satisfy the test, substitution in the circular and radial projections above gives
\[
 [\mathcal C]C=A_4-2A_2^{(a)},\qquad
 [\mathcal C]E_{\rm ep}=\frac{25}{2}A_4-22 A_2^{(a)},\qquad
 [\mathcal C](E_{\rm ep}-11C)=\frac32 A_4 .
\]
The circular acceleration is radial, so $r^5H_2=-2v_t^4$. In the radial projection the coefficient of the same amplitude is eleven times as large. The subtraction therefore isolates the velocity term without using a scattering orbit.
\subsection{Orbit variation and the radiation prescription}
\label{note:orbit}
\subnote{The fixed-frequency orbit}
Set $x=(GM\Omega_\phi)^{2/3}$. We define $P_j^{\rm circ}=[x^7\nu^j]L_{\rm circ}/\mu$ for $j=2,3$ and $R_2=[x^6\nu^2]\Omega_r/\Omega_\phi$.
At fixed frequency, expand the averaged action as $\mathcal F(R)+\delta^2\mathcal G(R,P,\alpha)$ through second order in the radial amplitude $\delta$. Here $R$ denotes the scaled radius and rotation center, $P$ the first harmonics of the azimuthal motion and center velocity, and $\alpha=\Omega_r/\Omega_\phi$. Stationarity in $R$, $P$, and $\delta$ gives $\mathcal F_R=0$, $\mathcal G_P=0$, and $\mathcal G=0$, respectively. The second harmonic multiplies the equation for the unperturbed circular orbit and drops out. Writing these equations as $\mathcal E(t,z)=0$ with $t=(R,P,\alpha)$ and formal post-Newtonian parameter $z$, we obtain $t_j=-(\partial_t\mathcal E_0)^{-1}[z^j]\mathcal E(t_{<j},z)$ from the lower orders $t_{<j}$. We retain the inverse Newtonian Jacobian through $\eps^2$ and the 3PN coefficients through $\eps$.

To isolate the direct term in the circular action, multiply $D\nu^3U^7$ in $L/\mu$ by a parameter $\lambda_D$, with $D=1520/9$. At fixed $\Omega_\phi$ let $R_*$ denote the stationary radius and center. Then
\[
 \frac{\dd}{\dd\lambda_D}\frac{L_{\rm circ}}{\mu}
 =D\nu^3 U_*^7+\frac{1}{\mu}\left.\frac{\partial L}{\partial R}\right|_{R_*}
 \frac{\dd R_*}{\dd\lambda_D}=D\nu^3 x^7+O(x^8).
\]
Here $U_*=GM/r_*$ and the second term vanishes by stationarity. In the static part of $2L_{\rm CM}/\mu$, the coefficient of $\nu^3 U^7$ is $3040/9$. Its contribution to $P_3^{\rm circ,near}$ is therefore $D=1520/9$. With $N=P_3^{\rm circ,near}+P_3^{\rm circ,tail}$, the remainder $N-D$ includes the lower-order orbital iterations and the local part of the ordinary tail. The two-radiation term includes the 5PN radiation iteration. Before restoring the nonlocal ordinary tail we obtain
\[
 P_3^{\rm circ}=D+(N-D)+P_3^{\rm circ,2R}
 \simeq168.889-208.385-79.363=-118.859 .
\]

\subnote{Ordinary tail contribution}
After subtracting the common nonlocal tail in harmonic coordinates, the local contribution of a mass or current multipole $\mathcal M_\ell$ is proportional to $w_\ell h[-1/\eps+k_\ell+2\ln(r/L_0)]\|\mathcal M_\ell^{(\ell+1)}\|_d^2$, with $h=H_{\rm real}/M$ and $L_0=GM/x$. The superscript denotes time derivatives and the norm contracts the tensor indices in $d$ spatial dimensions. We continue the source moments as in Ref.~\cite{Brunello:2026mkv}, retaining the multiplicities $d-2$ and $(d-2)(d-3)$ for out-of-plane contractions.
\begin{center}
\begin{tabular}{lccccc}
\toprule
Moment & $I_{ij}$ & $I_{ijk}$ & $I_{ijkl}$ & $J_{ij}$ & $J_{ijk}$\\
\midrule
$w_\ell$ & $1/5$ & $1/189$ & $1/9072$ & $16/45$ & $1/84$\\
$k_\ell$ & $41/30$ & $82/35$ & $1819/630$ & $49/20$ & $22/7$\\
Relative PN order & 2 & 1 & 0 & 1 & 0\\
\bottomrule
\end{tabular}
\end{center}
For the term cubic in $\nu$ in the circular action, the near-zone and tail contributions are
\begin{equation}
 P_3^{\rm circ,near}=\frac{1472}{45\eps}-\frac{489353239}{403200}
 +\frac{9254695}{73728}\pi^2,\qquad
 P_3^{\rm circ,tail}=-\frac{1472}{45\eps}-\frac{61144}{945}.
\end{equation}
The near-zone and ordinary-tail residues cancel for each circular projection and for the radial frequency ratio.

\begin{center}
\begin{tabular}{lrrr}
\toprule
Residue at $\eps=0$ & $P_2^{\rm circ}$ & $P_3^{\rm circ}$ & $R_2$\\
\midrule
Near zone & $41581/315$ & $1472/45$ & $-443782/105$\\
Ordinary tail & $-41581/315$ & $-1472/45$ & $443782/105$\\
\bottomrule
\end{tabular}
\end{center}
\subnote{Analytic two-radiation contribution}
We define the local Poincar\'e--Bertrand (PB) prescription by matching the incoming straight-line sign functional at fixed $(p_\infty,b_{\rm imp})$, through 6PM at 5PN and 7PM at 6PN. Only this finite polynomial is used on bound orbits. Continuing the untruncated scattering functional to a circular orbit would be singular. The choice of quantities held fixed in the PM expansion matters because the scattering functional has higher PM terms. An endpoint variation of the outgoing canonical momentum is included in the local scattering projection and is removed with it in Note~\ref{note:scattering}.

In particular, moving the fixed value of the radiative memory from one boundary of the variation to another changes the local generating function. The compensating change in the wave variation contributes the opposite force. The equality of retarded angles compares the complete variations and cannot select one local prescription.

With $U=GM/r$, $p_\infty^2=\gamma^2-1$, and $\gamma=1+(h^2-1)/(2\nu)$, the finite contribution of the two radiation modes to the local Lagrangian on the orbit is
\begin{equation}
 \frac{L_{\rm 2R}}{\mu\nu^2}=
 \sum_{i=0}^2 b_i U^{4+i}p_\infty^{4-2i}
 +\sum_{i=0}^3 d_i U^{4+i}p_\infty^{6-2i},
 \qquad (b_0,b_1,b_2)=\left(\frac{2973}{350},\frac{32509}{630},\frac{35384}{525}\right).
\end{equation}
\begin{equation}
\begin{aligned}
 d_0&=-\frac{66631}{6048}+\frac{2666497}{302400}\nu,\\
 d_1&=-\frac{381619123}{1764000}+\frac{26589}{320}\nu,\\
 d_2&=-\frac{475756826}{496125}+\frac{1513033}{7560}\nu,\\
 d_3&=-\frac{5912349391}{6350400}-\frac{2511}{140}\pi^2
 +\frac{50209}{640}\zeta(3)+\nu\left(\frac{4501247}{37800}-\frac{9583}{480}\zeta(3)\right).
\end{aligned}
\end{equation}
The $b_i$ terms enter at 5PN, so their 6PN contribution requires the 1PN correction to the orbit. For circular motion, $U=x+(1-\nu/3)x^2$ and $p_\infty^2=-x+(1+\nu/3)x^2$ to this accuracy. Let $I_r$ be the radial action and $\iota=I_r\Omega_\phi/(\mu x)$. At fixed $x$ the term linear in $\iota$ in $p_\infty^2$ is $4x^2\iota$ at this order. Averaging over the orbit and projecting onto the two circular coefficients and $\Omega_r/\Omega_\phi$ gives
\begin{equation}
\begin{aligned}
 P_2^{\rm circ,2R}&=\frac{79540739}{2116800}-\frac{2511}{140}\pi^2+\frac{50209}{640}\zeta(3),\\
 P_3^{\rm circ,2R}&=-\frac{4185577}{75600}-\frac{9583}{480}\zeta(3),\\
 R_2^{\rm 2R}&=\frac{666331991}{302400}+\frac{7533}{20}\pi^2-\frac{1054389}{640}\zeta(3).
\end{aligned}
\end{equation}
\subsection{Inverting the three local projections}
\label{note:inversion}
\subnote{Circular and radial equations}
The reduced effective energy obeys $\gamma^2=A[1+j^2u^2+A\bar D p_r^2+Q_{\rm EOB}]$, with $h^2=1+2\nu(\gamma-1)$. Here $j=J/(GM\mu)$, $u=GM/r_{\rm EOB}$, and $p_r$ is the reduced radial momentum. On a circular orbit $p_r=0$ and $\partial_u\gamma|_j=0$, giving $j^2=-A'/[u(2A+uA')]$. Hamilton's equations for the azimuthal motion and the linearized radial perturbation give
\begin{equation}
 \gamma_c=\frac{A}{\sqrt{A+uA'/2}},\qquad
 u=x\left(\frac{h_c^2}{-A'/2}\right)^{1/3},\qquad
 \alpha^2=\bar D\left(A+2uA'-\frac{uAA''}{A'}\right).
\end{equation}
Here the subscript $c$ denotes evaluation on the circular orbit, and primes denote $u$ derivatives. In the Schwarzschild limit $A=1-2u$ and $\bar D=1$, so $\alpha^2=1-6u$. A new $u^7$ term in $A$ enters the stationary circular action with a factor $-1/2$. In $\alpha^2$ its second derivative contributes $7\times6/2=21$ at order $u^6$. Expanding $\alpha$ gives an additional factor $1/2$.

\subnote{Linear system for the local coefficients}
We denote by hats the residuals after subtracting known terms from the local projections, including the lower-order EOB coefficients from Refs.~\cite{Bini:2020nsb}, \cite{Bini:2020wpo}, and~\cite{Porto:2026fsd}. They satisfy
\begin{equation}
 \begin{pmatrix}\widehat P_2^{\rm circ}\\\widehat P_3^{\rm circ}\\\widehat R_2\end{pmatrix}
 =\frac12\begin{pmatrix}-1&0&0\\0&-1&0\\21&0&1\end{pmatrix}
 \begin{pmatrix}a_{72}\\a_{73}\\\bar d_{62}\end{pmatrix}.
\end{equation}
Writing $\mathcal A_0=[\eps^0]\Aacc$ and using the finite parts of Supplementary Note~\ref{note:four_loop} gives
\begin{equation}
\begin{aligned}
 a_{73}&=2\mathcal A_0-\frac{26247019}{37800}+\frac{163321}{1536}\pi^2+\frac{9583}{240}\zeta(3),\\
 a_{72}&=-2C_0-\frac{12933077383}{793800}-\frac{50209}{320}\zeta(3)
 +\frac{2531913}{131072}\pi^4+\frac{2316843253}{1935360}\pi^2,\\
 \bar d_{62}&=44C_0-4E_0-\frac{16476535039}{151200}
 +\frac{13396409}{1536}\pi^2+\frac{348219}{131072}\pi^4 .
\end{aligned}
\end{equation}
The factor 44 includes both the change in the circular radius and the subtraction of the $21a_{72}$ contribution. Substitution yields
\begin{equation}
\begin{aligned}
 a_{73}={}&\frac{5385697}{3780}-\frac{59181}{512}\pi^2+\frac{9583}{240}\zeta(3),\\
 a_{72}={}&-\frac{12144510127259}{2167603200}+\frac{209671895323}{495452160}\pi^2
 +\frac{2531913}{131072}\pi^4\\
 &+\frac{268531}{320}\zeta(3)+\frac{4745}{24}\pi^2\ln2-\frac{100974643}{32768}\Bfour,\\
 \bar d_{62}={}&-\frac{30891757948103}{309657600}+\frac{12877982915}{1572864}\pi^2
 +\frac{348219}{131072}\pi^4\\
 &-\frac{136089}{16}\zeta(3)-\frac{7563}{8}\pi^2\ln2+\frac{703762119}{32768}\Bfour .
\end{aligned}
\end{equation}
Numerically we obtain $a_{73}=331.977942541507$, $a_{72}=-1391.244825293220$, and $\bar d_{62}=-6055.828980076644$.

\subnote{Dependence on the radiation prescription}
At fixed 5PN input, consider a change $d_i\mapsto d_i+\delta_i(\nu)$ with each shift affine in $\nu$. Evaluating the new 6PN terms at the Newtonian values $U=x$ and $p_\infty^2=-x$ and varying the radial action yields
\begin{equation}
\begin{aligned}
 \Delta a_{72}+\nu\Delta a_{73}&=2(\delta_0-\delta_1+\delta_2-\delta_3),\\
 \Delta\bar d_{62}&=(-30\delta_0+22\delta_1-12\delta_2)_{\nu=0}.
\end{aligned}
\end{equation}
A shift confined to the $U^7$ potential cancels from $\bar d_{62}$. A change in the 5PN prescription would also modify its 1PN iteration. The complementary nonlocal contribution must be evaluated in the same convention when computing an orbital observable.

\subnote{Eliminating the acceleration squared}
In the pole-free $\Bfour$ column, the unit coefficients of $H_4,H_2$ give $(C,E_{\rm ep})=(1,25/2),(-2,-22)$, respectively. These numbers follow by inserting the perturbed velocities and accelerations of Note~\ref{note:four_loop}. The second pair drops out of
\begin{equation}
 [\Bfour](E_{\rm ep}-11C)=\frac{1517680027}{131072}-11\frac{100974643}{65536}
 =-\frac{703762119}{131072}=\frac32 A_4 .
\end{equation}
For a pole term the dimension dependence of this elimination must be retained before taking its finite part. From the inversion above, the $\Bfour$, $\pi^2\ln2$ and $\pi^4$ coefficients of $\bar d_{62}$ are $703762119/32768$, $-7563/8$ and $348219/131072$. In particular the $\pi^4$ term comes from outside $44C_0-4E_0$. Note~\ref{note:scattering} compares these coefficients with those of the scattering angle.

\subnote{Isolating the radial response in bound motion}
Restore the ordinary bound tail in the PB prescription. Define the 2SF coefficients of the binding energy and the pericenter advance at 6PN,
$E_7=[\nu^2 x^7](E_{\rm bind}/\mu)$ and $K_6=[\nu^2 x^6]K$,
keeping the logarithms of $x$. Equivalently,
$E_7=[\nu^2 x^6](E_{\rm bind}/(\mu x))$. For $K$ we first
invert the full series for $\Omega_r/\Omega_\phi$ and only then
extract the coefficient. This order retains products of lower-order terms.

A superscript $(0)$ sets only $a_{72}$ and $\bar d_{62}$ to zero,
keeping all iterations, the 5PM quartic radial term and the radiation
terms fixed. It denotes an algebraic subtraction at fixed kinematics.
The new log-free circular term in $L_{\rm circ}/\mu$ has coefficient
$-a_{72}/2$. The energy operator $(2/3)x\partial_x-1$ multiplies
it by $11/3$. Inverting the frequency ratio reverses the sign of
its new 6PN term. Including the open-orbit weight derived in Note~\ref{note:scattering} gives
\[
 E_7-E_7^{(0)}=-\frac{11}{6}a_{72},\qquad
 K_6-K_6^{(0)}=-\frac{21a_{72}+\bar d_{62}}{2},\qquad
 S_6-S_6^{(0)}=-\frac5{64}\bar d_{62}.
\]
Here $S_6$ is the coefficient of $\nu^2p^6$ in the rescaled retarded
half-angle $h^5\chi_6^{\rm ret}/\pi$. The ratio of the circular
weights is $63/11$. The bound-orbit combination $\mathcal{K}_6=K_6-63E_7/11$ satisfies
$\mathcal{K}_6-\mathcal{K}_6^{(0)}=-\bar d_{62}/2$, so that
\[
 S_6-S_6^{(0)}=\frac5{32}(\mathcal{K}_6-\mathcal{K}_6^{(0)}).
\]
The factor $5/32$ compares radial weights in observables. The factor
$11$ in $E_{\rm ep}-11C$ instead removes the acceleration squared
in the action with one end fixed. Neither $\mathcal{K}_6^{(0)}$ nor $S_6^{(0)}$
contains $\Bfour$ in our basis. The four-loop coefficients are
\[
 [\Bfour]E_7=\frac{1110721073}{196608},\qquad
 [\Bfour]K_6=\frac{177088173}{8192},\qquad
 [\Bfour]S_6=\frac5{32}[\Bfour]\mathcal{K}_6
 =-\frac5{64}[\Bfour]\bar d_{62}=-\frac{3518810595}{2097152}.
\]
\subsection{Error bounds for the static potential}
\label{note:bounds}
We bound $P=-V/(\mu U)$ on the branch of Note~\ref{note:virtual_work}. With $\widetilde P_i=\sum_{k=0}^i\nu^kP_k(U)$, the recovered fraction is $C_i=(\widetilde P_i-P_0)/(P-P_0)$ and the relative error is $\epsilon_i=|P-\widetilde P_i|/|P|$. We use $C_i$ only off the zero set of its denominator. The bound on $\epsilon_2$ uses interval enclosures of the field residuals obtained from the signed field equations. We propagate these enclosures through the conversion to physical masses and harmonic separation.

\subnote{From the physical sources to an axial flow}
Write $h=(\phi,\chi,Z)$ in inward coordinates, using $\chi$ for the multiplier. Let $J=P_+-P_-$ with zero included in $P_+$ and $D_w=w\partial_w$. For polar cosine $\lambda$, $\Delta=1-\lambda^2$, substitute $w=s[\lambda+\sqrt{\Delta}(z-z^{-1})/2]$ in the following spectral trace. Multiplication by $f$ is denoted by the same symbol. On the $z$ circle set $H(f)=(f-J_z fJ_z)/2$, with $J_z$ the corresponding Laurent sign operator. The local functional is
\begin{equation}
 L=2\tr[H(\phi)\phi]+\sum_{j\ge1}\frac{(-1)^{j+1}}{j}\tr[(H(Z)\chi)^j],\qquad
 I=[s^{-1}]\int_{-1}^1\frac{\exp\{L(\lambda)-L(\operatorname{sgn}\lambda)\}-1}{1-\lambda^2}\,\dd\lambda .
\end{equation}
We first evaluate the ordered traces for $\lambda>0$ and continue their polynomial coefficients. In varying $I$ we vary both $L(\lambda)$ and $L(\operatorname{sgn}\lambda)$. Define $g_f$ by $\delta I=[w^{-1}]\sum_f g_f\delta f$ for unrestricted Laurent tests. With $T=g_\phi/8$, $A=g_Z/2$, $B=g_\chi/2$, the axial inverse gives
\begin{equation}
\begin{aligned}
 X_\phi&=JT,\qquad X_\chi=JA-\chi[J,Z]A+\chi J(\chi B),\\
 X_Z&=JB+[J,Z](\chi B)-\tfrac12[[J,Z],Z]A,\qquad
 \mathcal F=X-D_wh,\quad N=\mathcal F-P_-h .
\end{aligned}
\end{equation}
Here $X$ with a field subscript is the axial variation. In particular the last commutator follows by expanding the matrix variation before projecting. The multiplier constant must be retained.

Use the Weyl separation $D_W$ as unit and let $u_i=h_i-(0,0,w-1/2)$. At each center use independent scalar and multiplier seeds $(p_i,s_i)$ and a source scale $\tau$ from zero to one. With the translation $\mathcal T$ of Note~\ref{note:self_force},
\begin{equation}
 u_i(\tau,w)=\frac{\tau}{w}(-p_i,s_i,0)+\mathcal T P_-u_j(1,w)
 -\int_\tau^1P_+N(h_i(t))\frac{\dd t}{t}
 +\tau\int_0^\tau P_-N(h_i(t))\frac{\dd t}{t^2},\qquad j\ne i .
\end{equation}
Here $t$ is a source scale, not orbital time. The regular integral needs one negative input and the pole integral two, so the denominators are regular after extracting the seed. At $\tau=0$ we extract the scalar constant and slope $(\Phi_i,m'_i)$ and the coordinate correction $(z_i^*,g_i^*)$. Put $c_i=[w^{-1}]\chi_i(1)$, $L_*=1-z_A^*-z_B^*$ and $A_*=1+(c_A+c_B)/2$. With $h_i^{m}=m_i/M$ the physical conditions are
\begin{equation}
 \frac r{D_W}=\frac{L_*}{A_*},\quad p_i=Uh_i^{m}e^{\Phi_i}\frac{L_*}{A_*},\quad
 s_i=\frac{4p_i m'_i}{1+g_i^*},\quad
 \frac{GV}{r}=\sum_i Uh_i^{m}(e^{\Phi_i}-1)-\frac{A_*-1}{4}.
\end{equation}
This restores the harmonic separation before mass inversion. The last term is the force contribution in Note~\ref{note:virtual_work}. Equating the two multiplier seeds in advance would restrict the comparison problem.

\subnote{Selection rules before absolute values}
The variation with respect to $\chi$ can remove the sole multiplier. Even at zero multiplier input, the nonlinear coordinate output can contain one $Z$ and an even number of scalar factors, at least two. For example $[\phi_{-1}^2Z_{-1}]N_{Z,-3}=2/3$. For the prescribed slope the coefficient of $\phi_{-1}^2\phi_1^2Z_1\chi_{-2}$ in $I$ is
\begin{equation}
 \int_{-1}^1\!\big[(1-\lambda^2)^2+8(\operatorname{sgn}\lambda-\lambda)^2\big]\dd\lambda=32/5 .
\end{equation}
The corresponding coordinate coefficient is $16/5$. Its regular primitive $8(\tau^2-1)/5$ requires two distinct time powers even though the endpoint value is zero.

The scalar constant at center $i$ vanishes when the other scalar seed and both multiplier seeds vanish. The coordinate constant vanishes on either single-source axis. With one scalar seed at the occupied end, scalar modes have index $-d_*$ and the coordinate has index $1-d_*$ at weighted seed degree $d_*$. Scalar parity makes the coordinate degree even. For two powers of like sign, the angular pair vanishes at both endpoints and has the parity of the sum of their indices. The marked pair from the fixed slope vanishes at degree two. At even degree $d_*>2$ its indices are $(1,d_*-2)$, so it is odd while the product of scalar pairs is even. The angular integral vanishes. No coordinate pole reaches the empty end. This implies that $z_i^*$ contains either $p_Ap_B$ or a multiplier. On the physical branch the scalar constant carries the other mass fraction and the coordinate constant carries their product. Division by $\nu$ uses these zeros of the signed solution before taking a positive bound. For the omitted coordinate terms we mark either one multiplier or a scalar seed at each end before summing absolute values. The positive majorant need not vanish on the single-source axes.

\subnote{Controlling the omitted modes}
We assign the scalar and multiplier seeds weights 1 and 2, respectively. For field $f$ and Laurent index $k$, we retain the forcing with $d_*+\delta_f<12$ and $d_*+k\le12$, with $\delta=(0,-1,1)$. The two grades add at a vertex, and translation cannot reduce the second. The minimum seed degrees of the scalar, multiplier and coordinate correction are $(1,2,2)$. Restoring a removed test at $-1-k$ bounds the action cost and the total negative and positive orders by $(14,13,12)$. The truncation acts on local forcing. The full reflection of the retained poles is included.

Let $\Pi$ be this truncation, $u_0$ the resulting field including the background, and $\mathcal J$ the integration and reflection of an extra forcing. For the residual $D_*$ and a positive coefficientwise bound $Y$ one uses
\begin{equation}
 D_*=N(u_0+\mathcal J D_*)-\Pi N(u_0),\qquad
 \mathcal M(Y)=\mathcal B_+(G_0+\mathcal J^+Y)-\Pi\mathcal B_+(G_0)<Y .
\end{equation}
Here $G_0$ bounds $u_0$ and $\mathcal B_+$ majorizes the collected nonlinear terms with input weights $\max(2,1+|k|)$. Only terms with no unknown insertion are subtracted. The bound on ordered products follows by integrating one localized logarithm and bounding the others in supremum norm. A mark on a trace cancels its cyclic divisor. For example, with short-log integral bound $I_*$, higher-log bound $J_*$ and total supremum $2t$, the sum with extra factors is bounded by $(J_*+I_*t)/(1-t)$. Retaining the first three factorials gives the sharper $J_*+(I_*+J_*)t+2(I_*+J_*)t^2/[3(1-t/2)]$ used for equal masses. Iteration by increasing grade bounds the infinite remainder including substitutions of the solved fields.

At fixed radius, the positive map and its directional derivative are tested on enclosing intervals. For the complex domain the 18 boxes of ordered mass fractions give a maximum ratio below $0.998$ and a bound below $1.208$ on $|P|$. Symmetry removes the choice of root at equal masses. On the positive axis, 200 mass intervals of width $1/400$ have a strictly positive inward margin at $U=0.1515$, with the Jacobian bound including its correction below one. For equal masses the sharper calculation uses 120 intervals in $\tau$ and interpolates $\ln R(\tau)$ at the nodes of $R=0.35\exp[-0.5(1-\tau)-0.4(1-\tau^3)]$. Modes above $|k|=255$ use weights $W_k=(1+|k|/450)^{-2}$. In products involving several high modes the known part enters through $\sum_k X_k/W_k$, where $X_k$ bounds its individual modes. The continued solution is enclosed along the real path from the origin.

\subnote{From field residuals to parts per million}
For $i=1,2,3$, the coefficients $[t^a]d_i(t)$ of Methods~\ref{method:accuracy} agree with $c_{a,i}$ through $G^{36}$, giving 36, 35 and 34 coefficients, respectively. Equivalently, $V_{i-1}(X)=X^{i-1}d_i(X)$ through these orders. On $|t|=1/2$ the absolute series for the logarithm and the two primitives, with $|y|\le1/3$, bound each $|d_i|$ by 512. Cauchy's estimate, the two derivatives in the change of variables, and a geometric bound on consecutive terms give
\begin{equation}
 e(t)=\frac{8192\cdot39^2(2t)^{36}}{1-2t(40/39)^2},\qquad 0\le t\le0.12 ,
\end{equation}
for the tail of $\widetilde P_2$ after degree 35.

We divide the range $[1/2,1]$ of the heavier mass fraction into 50 intervals $[l,l+0.01]$. For $0\le U\le t=0.12$, let $b_l$ bound $|P-P^{[11]}|$ on each interval. For $b_l$ we take the larger of the direct remainder bound and $\delta_l/(11t)$, where $\delta_l$ bounds the field residual on that interval. We elevate both $P^{[11]}$ and the degree-35 truncation of $\widetilde P_2$ to Bernstein degrees $(35,17)$ on $[0,t]\times[0,l(1-l)]$. A monomial $U^n\nu^j$ has control coefficient $t^n[l(1-l)]^j\binom{i}{n}\binom{k}{j}/[\binom{35}{n}\binom{17}{j}]$ at $(i,k)$. Denote the resulting Bernstein coefficients by $g_{ik}$ and $\tilde g_{ik}$. Since the basis is nonnegative and $g_{ik}>b_l$ throughout, the bound is
\begin{equation}
 10^6\epsilon_2\le10^6\max_{l,i,k}
 \frac{|g_{ik}-\tilde g_{ik}|+b_l+e(t)}{g_{ik}-b_l}\le7.1237984281 .
\end{equation}
The maximum occurs at $l=0.57$ and $(i,k)=(35,17)$.

The steps in Figure~\ref{fig:fig2}b use the maximum over $i,k$ within each of the 50 intervals. Equal widths in $l$ give unequal widths in $\nu=l(1-l)$. The bound for the interval containing $\nu=0$ also covers positive mass ratios. At the probe endpoint itself the error vanishes. For comparison, write $\widetilde P_2^{[36]}$ for the terms through $\nu^2$ in $P^{[36]}$. The blue curve shows $\epsilon_2^{[36]}=|P^{[36]}-\widetilde P_2^{[36]}|/|P^{[36]}|$ at $U=0.12$. It reaches $4.376$ ppm at equal masses to the digits shown and omits the infinite remainder.

For equal masses let $x=U/0.051$. We factor out the factors $1,x^2,x^6$ from $P$, $P-P_0$, $P-\widetilde P_2$, respectively. The residual on the first mass interval scales at least as $(U/0.12)^9$. Bernstein bounds after division give positive lower denominators, $1-C_2<0.000041047$ and $\epsilon_2<0.049$ ppm for $0<U\le0.051$. For the next 149 closed intervals of width $0.001$, we propagate the energy residual to the right endpoint and use the largest $1/U^2$ on the interval before division. The resulting lower bound on $100 C_2$ is above $99.2133$ and the upper bound on $10^6\epsilon_2$ below $114.31$. At $U=0.2$, $0.9312058408\le P\le0.9312873456$. The pointwise bounds in Fig.~\ref{fig:fig2}a start at $U=0.05$. The interval estimates cover the full range $0<U\le0.2$.
\subsection{The retarded relative scattering half-angle}
\label{note:scattering}
For positive point masses we fix the incoming energy $E_{\rm cm}=Mh$ and angular momentum $J=GM\mu j$, impose no independent incoming radiation, and define the asymptotic relative momentum parameter by $p^2=\gamma_{\rm rel}^2-1$. Then $h^2=1+2\nu(\gamma_{\rm rel}-1)$ and $b_{\rm imp}=GMjh/p$. Write $\chi_{\rm ret}/2=\sum_m j^{-m}\chi_m^{\rm ret}$ and $S_6=[\nu^2p^6]h^5\chi_6^{\rm ret}/\pi$, retaining the speed logarithm. We use this half-angle normalization throughout this Note unless stated otherwise.

\subnote{The integral along the whole trajectory}
With $D_{\mathbf u}=\mathbf u\cdot\nabla$ acting only on position, the product rule gives
\[
 \frac{\dd}{\dd t}D_{\mathbf v}^3(1/r)
 =D_{\mathbf v}^4(1/r)+3D_{\mathbf a}D_{\mathbf v}^2(1/r).
\]
For finite asymptotic speeds the boundary term decays as $r^{-4}$. The second term vanishes for constant velocity. With $\mathbf a=-GM\mathbf n/r^2$ it yields $H_4\simeq GM(v_t^2-2v_r^2)/r^6$, where $\simeq$ denotes equality after integration over the complete encounter.

To evaluate the first deflection, set $\tau=v_\infty t/b_{\rm imp}$, with $v_\infty$ the incoming speed and $b_{\rm imp}$ the impact parameter. Evaluate the original velocity term on the straight path, $r=b_{\rm imp}\sqrt{1+\tau^2}$, and evaluate the term linear in $GM$ on that path after integration by parts. Removing $v_\infty^3/b_{\rm imp}^4$ and $GMv_\infty/b_{\rm imp}^5$, respectively, from the time integrals gives
\begin{equation}
 \begin{aligned}
 I_0(T)&=\int_{-T}^T\frac{1-8\tau^2+8\tau^4/3}{(1+\tau^2)^{9/2}}\,\dd\tau,& I_0(\infty)&=0,\\
 I_1(T)&=\int_{-T}^T\frac{1-2\tau^2}{(1+\tau^2)^4}\,\dd\tau,& I_1(\infty)&=3\pi/16 .
 \end{aligned}
\end{equation}
\begin{figure}[!ht]
 \centering\includegraphics[width=\textwidth]{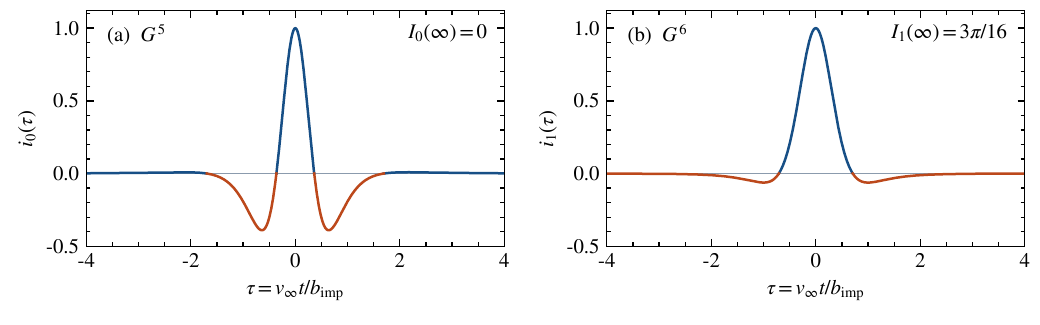}
 \caption{\textbf{A single deflection gives a nonzero four-loop contribution to the action.}
 \textbf{a}, On a straight path the positive (blue) and negative (orange) parts of $i_0(\tau)$ cancel over the full encounter.
 \textbf{b}, After integration by parts, one insertion of the Newtonian acceleration gives $i_1(\tau)$. The positive contribution near closest approach dominates.
 The units of the two action integrals are $v_\infty^3/b_{\rm imp}^4$ and $GMv_\infty/b_{\rm imp}^5$, respectively, after removing the common prefactor. The curves show $|\tau|\leq4$, whereas the integrals extend over the entire orbit.}
 \label{fig:turn}
\end{figure}
Figure~\ref{fig:turn} shows the integrands $i_0$ and $i_1$ of $I_0$ and $I_1$, respectively. The symmetric half-width $T$ is dimensionless. Boundary terms differ at finite $T$. Only the full integrals enter the variation $-\partial_J\delta S/2$ at fixed energy.

For $n>j+1/2$, integration of $\tau^{2j}(1+\tau^2)^{-n}$ over the real line gives $\mathrm B(j+1/2,n-j-1/2)$. For $I_0$ the three moments are $32/35,16/105,4/35$. Their weighted sum vanishes. For $I_1$ the two moments are $5\pi/16,\pi/16$, giving $3\pi/16$. The factor $b_{\rm imp}^{-5}$ supplies the factor of five upon differentiation at fixed energy.

\subnote{Projection of one deflection}
Put $U_d=g_d M/r^\kappa$, $v_r=\dot r$, $v_t=r\dot\phi$, and denote the asymptotic speed by $v_\infty$. The Newtonian orbit has $v_t=b_{\rm imp}v_\infty/r$, $v_r^2=v_0^2+2U_d$, $v_0^2=v_\infty^2-v_t^2$, and $r\dot v_r=v_t^2-\kappa U_d$. Write $2\delta L/\mu=\nu^2 U_d^5 P_4$. Integrating both branches of the unperturbed orbit gives $\delta S/\mu=\nu^2\int_{r_{\min}}^\infty U_d^5P_4\,\dd r/v_r$. The coefficient of one additional $U_d$ in $v_r^{a-1}v_t^b$ is $(a-1)v_0^{a-3}v_t^b$. Continue the radial integral from convergent exponents to include the displacement of the turning point. Dividing by $\int_{b_{\rm imp}}^\infty r^{-6\kappa}v_0\,\dd r$ gives
\begin{equation}
\begin{aligned}
 &(v_r^4,\ v_r^2v_t^2,\ v_t^4,\ U_d v_r^2,\ U_d v_t^2,\ U_d^2)
 \longmapsto (3,\ 6\kappa-1,\ (6\kappa-1)(6\kappa+1),\ 1,\ 6\kappa-1,\ 0),\\
 &\mathcal A(\eps)=\frac{6\kappa-1}{4\pi}
 {\rm B}\left(\frac{6\kappa-1}{2},\frac32\right),\qquad \mathcal A(0)=\frac5{64}.
\end{aligned}
\end{equation}
The second line follows from $-\partial_J\delta S/2$ at fixed energy, with $\mathrm B$ the Euler beta function. For any of the three constants $\mathcal C$ tabulated in Note~\ref{note:four_loop} the projection gives $3(8/3)-8(5)+35=3$ at $\kappa=1$. Converting $L$ to $2L$ gives $2(3)(5/64)A_4=5[\mathcal C](E_{\rm ep}-11C)/16$. Two acceleration insertions cost two powers of $G$ and vanish at this projection.

\subnote{A lower-order test of the relative angle}
For comparison with the fifth-order total angle~\cite{Bern:2026ygf}, put $v=p/\sqrt{1+p^2}$ and use $1/j=(GM/b_{\rm imp})h/p$. In our convention the coefficient of $\nu^2$ in the 5PM full angle divided by $h$, after factoring out $(GM/b_{\rm imp})^5$, is $2[\nu^2](h^4\chi^{\rm ret}_5/p^5)$. Converting the lower powers with the same kinematics, the terms at $v^0$ and $v^2$ are
\[
 \frac{34014301}{10800}-\frac{221597}{720}\pi^2+\frac{2816}{45}\ln(2v),\qquad
 \frac{56803741063}{10584000}-\frac{6230951}{10080}\pi^2-\frac{13888}{225}\ln(2v).
\]
In converting the result of Ref.~\cite{Bern:2026ygf} to $p$, each lower power $v^{-2n}=(1+p^{-2})^n$ adds its constant term. The net addition at $p^0$ is $2/5+53/5+45341/360-41\pi^2/12$. At $p^2$, $\ln(2v)=\ln(2p)-p^2/2+O(p^4)$ adds $-1408/45$. Using $\ln(2p)=\ln(p/2)+2\ln2$, we recover the $p^0$ and $p^2$ coefficients of $2[\nu^2](h^4\chi^{\rm ret}_5/p^5)$. This agreement fixes the relative normalization of the full angle and the half-angle at 5PM. It places no constraint on the finite 6PM coefficient.

\subnote{Seven-line master and the five-loop check}
In the momentum normalization of Note~\ref{note:four_loop} the Fourier factor is $Z_5=\Gamma(5\kappa/2)/[\Gamma(\kappa/2)^5\Gamma(1-2\kappa)]$. The seven-line master in the reduced basis obeys $Z_5K_7=96\eps\Bfour+O(\eps^2)$. For each diagram, we obtain the finite part of the product of a reduction coefficient and a master integral by pairing powers $\eps^k$ and $\eps^{-k}$ in their Laurent expansions. For $Z_5K_7$, the simple pole in the reduction coefficient multiplies the term linear in $\eps$. The four nonzero graph contributions to the $\Bfour$ coefficient in $2L$ are $207023769/32768$, $-8359821/512$, $-13458321/2048$ and $-10026513/2048$. Their sum divided by 96 gives the residue of the reduction coefficient. The angular factor $5/64$ then gives
\begin{equation}
 \left(-\frac{234587373}{1048576\eps}\right)(96\eps\Bfour)\frac5{64}
 =-\frac{3518810595}{2097152}\Bfour .
\end{equation}
Taking three dimensions before multiplying would remove this finite term. The direct $G^6v_{\rm orb}^2$ contribution provides a separate test. In the harmonic decomposition, the mass-projected Cartesian combination before angular integration is
\begin{equation}
 D_{\rm cart}=\frac{8422}{15}\left(\frac1\eps-6\ln\frac r{L_0}\right)
 -\frac{119411}{60}+\frac{86875}{192}\pi^2 .
\end{equation}
Here $L_0$ is the reference length in this radial convention. The projections on $\beta(4)$, $\pi^2\beta(2)$ and $\pi^2\ln2$ vanish, whereas the residue after angular integration is $4211/96$. In the $m_A^4m_B^3$ sector we combine the bulk integrals with the local fields and endpoint terms. Including the near-source shifts $\Delta T=98/15$ and $\Delta R=-118/5$ in the transverse and radial coefficients changes $\bar d_{62}$ by $-(\Delta R+5\Delta T)=-136/15$. The near-zone contribution includes the direct term with these shifts.

\subnote{Bare near-zone contribution to the scattering angle}
We measure lengths in units of $GM$ and use $G_d=G\mu_{\rm DR}^{-\eps}$, $\bar\mu^2=\pi e^{-\gamma_E}\mu_{\rm DR}^2$, $r_0=e^{-\gamma_E}/(2\bar\mu)$ and $\Lambda=\ln[2j/(pr_0)]$. Before order reduction, a vertex of PM order $m$ and derivative weight $w$ has PN order $m+w/2-1$. The 6PM, 6PN coefficient receives contributions from products of total PM degree six and PN order at most six, with the remaining powers of velocity supplied by the incoming kinematics. Each Newtonian deflection carries one power of $G$. We iterate the lower-order interactions on the perturbed trajectory at fixed incoming energy and angular momentum.

We write the bare near-zone contribution as $P_L+P_H$ in the half-angle normalization of equation~(\ref{eq:angle}). Terms containing at least one vertex of order $G^5$ or higher before order reduction contribute to $P_H$. The remaining iterations contribute to $P_L$. Before angular integration, we expand each term contributing to $P_H$ as $w_{-2}/\eps^2+w_{-1}/\eps+w_0+O(\eps)$ in the normalization of $2L$. Its finite contribution to $P_H$ is
\begin{equation}
 \frac5{64}\left[w_0+c_1 w_{-1}+\tfrac12(c_1^2+c_2)w_{-2}\right],\qquad
 c_1=\frac{67}{10}-6\Lambda,\qquad c_2=\frac{15\pi^2}{4}-\frac{3369}{100}.
\end{equation}
Here $5/64=\mathcal A(0)$. The coefficients $c_1$ and $c_2$ are the first and second derivatives with respect to $\eps$ of the logarithm of the combined angular, coupling and length factors at $\eps=0$. The angular factor alone has logarithmic slope $37/10-6\ln2$. Converting from fixed impact parameter to fixed $j$ contributes $-36369/112$ to the finite part. The resulting Laurent coefficients of the near-zone and exterior contributions are shown below, with $\ln p$ and $\ln2$ kept separate.
\begin{center}
\small
\begin{tabular}{@{}lrrr@{}}
\toprule
Basis & $P_L$ & $P_H$ & $\Delta_{\rm ext}$\\
\midrule
$1/\eps^2$ & $-735/64$ & $735/64$ & $0$\\
$1/\eps$ & $-83551/2688$ & $29453/384$ & $-30655/672$\\
$\Lambda/\eps$ & $2205/32$ & $-2205/32$ & $0$\\
$\pi^2/\eps$ & $-6765/2048$ & $6765/2048$ & $0$\\
$1$ & $26003323151/1693440$ & $66514853331/20971520$ & $-933087271/1411200$\\
$\Lambda$ & $83551/448$ & $-29453/64$ & $30655/112$\\
$\Lambda^2$ & $-6615/32$ & $6615/32$ & $0$\\
$\Lambda\pi^2$ & $20295/1024$ & $-20295/1024$ & $0$\\
$\beta(4)$ & $0$ & $-3518810595/2097152$ & $0$\\
$\ln2$ & $0$ & $0$ & $133055/336$\\
$\pi^2\ln2$ & $6765/1024$ & $68865/1024$ & $0$\\
$\ln p$ & $0$ & $0$ & $-30655/336$\\
$\pi^2\ln p$ & $0$ & $0$ & $0$\\
$\pi^2$ & $-290360153/196608$ & $-9436275013/33554432$ & $142857/8960$\\
$\pi^2\beta(2)$ & $0$ & $-1172936865/16777216$ & $0$\\
$\pi^4$ & $-75645/262144$ & $679545/8388608$ & $0$\\
$\zeta(3)$ & $0$ & $680445/1024$ & $-119685/256$\\
\bottomrule
\end{tabular}
\end{center}
The double poles cancel between $P_L$ and $P_H$. The overlap left by $P_L+P_H$ is $-W_{\rm ov}$ with $W_{\rm ov}=30655(-2/\eps+12\Lambda)/1344$. The wave contribution contains $+W_{\rm ov}$. The sum is independent of $r_0$. All products of $\Lambda$ with poles or $\pi^2$ cancel.

\subnote{The exterior at fixed incoming charges}
The five evanescent multipole contributions of Note~\ref{note:orbit} and the history integral on the hyperbola~\cite{Bini:2020rzn} give
\begin{equation}
 C_{\rm tail}=\frac{30899441}{211680}+\frac{885}{64}\pi^2,\qquad
 \mathcal H=\frac{699451}{8064}+\frac{6400}{21}\ln2-\frac{30655}{336}\ln(p/2)-\frac{119685}{256}\zeta(3).
\end{equation}
The retarded two-radiation terms use Ref.~\cite{Brunello:2026mkv}. Grouping the 13 channels including the 1PN corrections to lower orders gives
\begin{center}
\begin{tabular}{@{}lrr@{}}
\toprule
Channel & Local PB & Retarded\\
\midrule
Failed tail & $26825/896$ & $5365/128$\\
Memory & $-8910851/17280$ & $-21008929/24192$\\
Iterated radiation reaction & $-113321/840$ & $1387993/3600$\\
Quadratic curvature coupling & $-23423/420$ & $-288941/2100$\\
\midrule
Sum & $-8181863/12096$ & $-43738223/75600$\\
\bottomrule
\end{tabular}
\end{center}
For the bare interactions we use the retarded contribution, which includes the second-order correction from converting the velocity change to an angle. For the full angle this correction is $-\delta v_\parallel\delta v_\perp/v_\infty^2$. With $E_{\rm rad}/\mu=\sum_g a_g j^{-g}$ and $J_{\rm rad}/J=\sum_g b_g j^{-g}$ positive for losses, the linear tail response is $-(E_{\rm rad}\partial_E+J_{\rm rad}\partial_J)/2$ acting on the conservative half-angle. Put $c_1^{\rm orb}=1/p+2p$ and $c_2^{\rm orb}=3\pi(4+5p^2)/(8h)$. Since $\dd E_{\rm cm}/\dd p=\mu p/(h\gamma_{\rm rel})$, the projection reads
\begin{equation}
 D_g=[\nu^2p^6]\frac{h^5}{2\pi}\left[m c_m^{\rm orb}b_g^{\rm tail}
 -\frac{h\gamma_{\rm rel}}p\frac{\dd c_m^{\rm orb}}{\dd p}a_g^{\rm tail}\right],\qquad m=6-g .
\end{equation}
For $g=4,5$ we write the propagation-tail parts of the angular-momentum and energy losses as $b_g^{\rm tail}=\nu p^{8-g}\pi^{g-4}\widehat b_g(p^2,\nu)$ and $a_g^{\rm tail}=\nu p^{10-g}\pi^{g-4}\widehat a_g(p^2,\nu)$, respectively. We retain the terms of orders $p^0,p^2,p^4$ in the reduced spectra $\widehat b_g$ and $\widehat a_g$ at fixed $\nu$. Only $c_m^{\rm orb}$ is differentiated with respect to $p$, including the dependence of $c_2^{\rm orb}$ on $h(p)$. The propagation-tail spectra of Refs.~\cite{Brunello:2026mkv} and~\cite{Brunello:2026gii} give $D_4=-10288/105$ and $D_5=-159776/735+18957\pi^2/8960$. The two histories entering $\mathcal H$ and the loss response have different kernels. Replacing the fifth-order propagation tail by the total losses would add $6105553/151200$ to both calculations of $S_6$.

\subnote{Check from the local energy shell}
We set $y=j^2u^2$, $z=p_r^2$ and solve $z=p^2-y+(1-A)(1+y)+(1-A^2\bar D)z-AQ_{\rm EOB}$ iteratively to six insertions. We expand $h^5$ through $p^{12}$ because lower PM orders bring inverse powers of $p$. With $q_{45}^{(2)}=413903\pi^2/128-1671323279/50400$ from the 5PM projection, $a_{62}=-1718599/1575+25911\pi^2/256$ and $\bar d_{52}=-403259/63+306545\pi^2/512$ in PB, the minimal local result is
\begin{equation}
 S_f=-\frac{11437991}{8960}+\frac{2363865}{65536}\pi^2
 -\frac{35}{64}(a_{62}+\bar d_{52})-\frac5{64}(\bar d_{62}+3q_{45}^{(2)}).
\end{equation}
The conversion to the harmonic time finite part at $2r$ gives $L_{\rm PB}=S_f-786449/2016$. We subtract $R_{\rm PB}=-8181863/12096$, which includes the free-endpoint contribution $-12301/70$ from iterated radiation reaction. With $F_{62}^j=[\eps^0](P_L+P_H+W_{\rm ov})$, both calculations give
\begin{equation}
 L_{\rm PB}-R_{\rm PB}=F_{62}^j+C_{\rm tail},\qquad
 S_6=F_{62}^j+C_{\rm tail}+\mathcal H+R_{\rm ret}+D_4+D_5 .
\end{equation}
The two calculations share the reduced gravitational integrals and the physical loss spectra. In the calculation based on the local energy shell, we infer some tail-loss constants from integer relations among high-precision numerical integrals. A change of the local radiation prescription must be compensated in the radiation reaction. Omitting the fourth-order angular-momentum response or the retarded quadratic curvature term shifts $S_6$ by $+15776/105$ or $+288941/2100$, respectively, without affecting the cancellation of poles.

We combine the terms in $\beta(4)$ and $\pi^2\beta(2)$ into $\Bfour=\beta(4)+\pi^2\beta(2)/24$ and use $\ln p=\ln(p/2)+\ln2$. For $\mathcal C\in\{\Bfour,\pi^2\ln2,\pi^4\}$ we find $[\mathcal C]S_6=-5[\mathcal C]\bar d_{62}/64$ in the local prescription of Note~\ref{note:inversion}. This comparison uses $\bar d_{62}$ alone. The combination of complete bound observables below also includes lower-order iterations and the ordinary tail. The summed retarded result is
\begin{equation}
\begin{aligned}
 S_6={}&-\frac{3518810595}{2097152}\Bfour+\frac{37815}{512}\pi^2\ln2
 +\frac{2478461776226101}{138726604800}-\frac{6137889160013}{3523215360}\pi^2\\
 &-\frac{1741095}{8388608}\pi^4+\frac{201705}{1024}\zeta(3)
 +\frac{6400}{21}\ln2-\frac{30655}{336}\ln(p/2).
\end{aligned}
\end{equation}

\subnote{The difference between the full observables}
With $\mathcal{K}_6$ from Note~\ref{note:inversion} define $\Delta=S_6-5\mathcal{K}_6/32$. The bound and unbound
variables $x,p$ are independent, with their respective logarithms retained.
For each constant $\mathcal C$ we evaluate $[\mathcal C]\Delta$ using the full bound observables, including the lower-order iterations and the ordinary tail.
\begin{center}
\begin{tabular}{@{}lrrrr@{}}
\toprule
$\mathcal C$ & $[\mathcal C]E_7$ & $[\mathcal C]K_6$ & $[\mathcal C]S_6$ & $[\mathcal C]\Delta$\\
\midrule
$\Bfour$ & $1110721073/196608$ & $177088173/8192$ & $-3518810595/2097152$ & $0$\\
$\pi^2\ln2$ & $-52195/144$ & $-6413/4$ & $37815/512$ & $0$\\
$\zeta(3)$ & $-2953841/1920$ & $-2917371/640$ & $201705/1024$ & $-119685/256$\\
$\pi^4$ & $-93020521/2359296$ & $-6609111/32768$ & $-1741095/8388608$ & $-260555/65536$\\
\bottomrule
\end{tabular}
\end{center}
In our integral basis $[\Bfour]\Delta=[\pi^2\ln2]\Delta=0$.
The hyperbolic tail in $\mathcal H$ contributes to $[\zeta(3)]\Delta$,
and the square of the 3PN interaction gives $[\pi^4]\Delta$.
With the weights in $\mathcal{K}_6$ we find
\[
\begin{aligned}
 {}[\zeta(3)]\Delta
 &=-\frac{660675}{256}+\frac52\frac{49941}{64}
 -\frac58\left(-\frac{2079}{8}\right)=-\frac{119685}{256},\\
 {}[\pi^4]\Delta
 &=-\frac5{32}\left(\frac32+\frac{63}{11}\frac{22}{9}\right)
 \left(\frac{41}{32}\right)^2=-\frac{260555}{65536}.
\end{aligned}
\]
The first line combines the $p^6,p^4,p^2$ history terms on the
hyperbola. The weights follow from $h^5=1+\nu(5p^2/2-5p^4/8+\cdots)+O(\nu^2)$. In the second line $[\pi^2]a_{41}=-41/32$, and the fixed-frequency
expansion gives $[\pi^4](E_7^{(0)},K_6^{(0)})=(-22/9,3/2)(41/32)^2$.
This iteration is absent from the local comparison $S_6+5\bar d_{62}/64$,
whose $\pi^4$ coefficient vanishes.

For completeness, the residual including rational terms, logarithms and the remaining constants is
\[
\begin{aligned}
 \Delta={}&-\frac{39973051927747}{7947878400}+\frac{249071293}{9175040}\pi^2
 -\frac{260555}{65536}\pi^4-\frac{119685}{256}\zeta(3)\\
 &-\frac{248021}{672}(2\gamma_{\rm E}+\ln x)
 +\frac{22887167}{3024}\ln 2-\frac{1377567}{448}\ln 3
 -\frac{48828125}{24192}\ln 5-\frac{30655}{336}\ln(p/2).
\end{aligned}
\]
Here $\gamma_{\rm E}$ is Euler's constant. At $x=0.05$ and $p=0.30$ the full
coefficients are $E_7\simeq1166.4754$, $K_6\simeq43320.8667$ and
$S_6\simeq-513.5252$, giving $\Delta\simeq-6238.55$.

\clearpage
\begingroup
\setcounter{table}{0}
\renewcommand{\thetable}{S\arabic{table}}
\renewcommand{\theHtable}{S.\arabic{table}}
\newcommand{\ratval}[2]{\vcenter{\offinterlineskip\halign{\hfil##\hfil\cr
#1\cr\noalign{\kern.56pt\hrule height .32pt\kern.56pt}#2\cr}}}
\newcommand{\entryline}[1]{\rule[-.5\dimexpr#1-4pt\relax]{0pt}{#1}}
\setlength{\parindent}{0pt}
\refstepcounter{table}\label{tab:static}
\pdfbookmark[2]{Supplementary Table \thetable. Static potential through G36}{static-table}
\pdfbookmark[3]{Orders 1 to 36 for b=1,2 and orders 5 to 16 for b>=3}{static-part1}
{\bfseries\large Supplementary Table~\thetable\quad Static potential through $G^{36}$\hfill{\small 1 / 7}}\par\vspace{4pt}
In harmonic coordinates, equation~(\ref{eq:table}) defines the coefficients by
\(
  GV/r=\sum_{a,b\geq1}c_{ab}(Gm_A/r)^a(Gm_B/r)^b
\).
At order $G^N$, $a=N+1-b$. We list all 342 entries with $a\geq b$ through $N=36$. Exchange symmetry gives $c_{ba}=c_{ab}$. The corresponding coefficient in $GF$ is $-Nc_{ab}$.\par\vspace{6pt}
{\bfseries\small $b=1,2$ at all orders}\par\vspace{3pt}
{\fontsize{8}{9}\selectfont\setlength{\tabcolsep}{2pt}\renewcommand{\arraystretch}{0.88}
\begin{tabular}{@{}rrr@{}}\toprule
\makebox[12pt][r]{$N$} & \makebox[93pt][r]{$c_{N,1}$} & \makebox[129pt][r]{$c_{N-1,2}$}\\\midrule
\rowcolor{uclblue!5}\entryline{13.2pt}1 & $-1$ & \textemdash\\
\entryline{13.2pt}2 & $1/2$ & \textemdash\\
\rowcolor{uclblue!5}\entryline{13.2pt}3 & $-1/2$ & $-3$\\
\entryline{13.2pt}4 & $3/8$ & $6$\\
\rowcolor{uclblue!5}\entryline{13.2pt}5 & $-3/8$ & $-31/3$\\
\entryline{13.2pt}6 & $5/16$ & $91/6$\\
\rowcolor{uclblue!5}\entryline{13.2pt}7 & $-5/16$ & $-190/9$\\
\entryline{13.2pt}8 & $35/128$ & $248/9$\\
\rowcolor{uclblue!5}\entryline{13.2pt}9 & $-35/128$ & $-1574/45$\\
\entryline{13.2pt}10 & $63/256$ & $429/10$\\
\rowcolor{uclblue!5}\entryline{13.2pt}11 & $-63/256$ & $-5429/105$\\
\entryline{13.2pt}12 & $231/1024$ & $6406/105$\\
\rowcolor{uclblue!5}\entryline{13.2pt}13 & $-231/1024$ & $-67211/945$\\
\entryline{13.2pt}14 & $429/2048$ & $154481/1890$\\
\rowcolor{uclblue!5}\entryline{13.2pt}15 & $-429/2048$ & $-967744/10395$\\
\entryline{13.2pt}16 & $6435/32768$ & $72736/693$\\
\rowcolor{uclblue!5}\entryline{13.2pt}17 & $-6435/32768$ & $-352900/3003$\\
\entryline{13.2pt}18 & $12155/65536$ & $2352673/18018$\\
\bottomrule\end{tabular}}%
\hfill%
{\fontsize{8}{9}\selectfont\setlength{\tabcolsep}{2pt}\renewcommand{\arraystretch}{0.88}
\begin{tabular}{@{}rrr@{}}\toprule
\makebox[12pt][r]{$N$} & \makebox[93pt][r]{$c_{N,1}$} & \makebox[129pt][r]{$c_{N-1,2}$}\\\midrule
\rowcolor{uclblue!5}\entryline{13.2pt}19 & $-12155/65536$ & $-19497721/135135$\\
\entryline{13.2pt}20 & $46189/262144$ & $21417962/135135$\\
\rowcolor{uclblue!5}\entryline{13.2pt}21 & $-46189/262144$ & $-398157503/2297295$\\
\entryline{13.2pt}22 & $88179/524288$ & $41272219/218790$\\
\rowcolor{uclblue!5}\entryline{13.2pt}23 & $-88179/524288$ & $-141711814/692835$\\
\entryline{13.2pt}24 & $676039/4194304$ & $459224056/2078505$\\
\rowcolor{uclblue!5}\entryline{13.2pt}25 & $-676039/4194304$ & $-10383401858/43648605$\\
\entryline{13.2pt}26 & $1300075/8388608$ & $4457969137/17459442$\\
\rowcolor{uclblue!5}\entryline{13.2pt}27 & $-1300075/8388608$ & $-54873466415/200783583$\\
\entryline{13.2pt}28 & $5014575/33554432$ & $2169654798/7436429$\\
\rowcolor{uclblue!5}\entryline{13.2pt}29 & $-5014575/33554432$ & $-173295453497/557732175$\\
\entryline{13.2pt}30 & $9694845/67108864$ & $368291326463/1115464350$\\
\rowcolor{uclblue!5}\entryline{13.2pt}31 & $-9694845/67108864$ & $-5271902042276/15058768725$\\
\entryline{13.2pt}32 & $300540195/2147483648$ & $5579400561664/15058768725$\\
\rowcolor{uclblue!5}\entryline{13.2pt}33 & $-300540195/2147483648$ & $-170913424864984/436704293025$\\
\entryline{13.2pt}34 & $583401555/4294967296$ & $10923793065953/26466926850$\\
\rowcolor{uclblue!5}\entryline{13.2pt}35 & $-583401555/4294967296$ & $-59418453499079/136745788725$\\
\entryline{13.2pt}36 & $2268783825/17179869184$ & $5354201347294/11721067605$\\
\bottomrule\end{tabular}}%
\par
\vspace{5pt}{\bfseries\small $b\geq 3$ at orders $N=5$--$16$}\par\vspace{3pt}
{\fontsize{8}{9}\selectfont\setlength{\tabcolsep}{2pt}\renewcommand{\arraystretch}{0.88}
\begin{tabular}{@{}rrrc@{}}\toprule
\makebox[10pt][r]{$N$} & \makebox[10pt][r]{$a$} & \makebox[10pt][r]{$b$} & \makebox[200pt][c]{$c_{ab}$}\\\midrule
\rowcolor{uclblue!5}\entryline{13.2pt}5 & 3 & 3 & $-141/4$\\
\entryline{13.2pt}6 & 4 & 3 & $653/6$\\
\rowcolor{uclblue!5}\entryline{13.2pt}7 & 5 & 3 & $-37651/144$\\
\entryline{13.2pt}7 & 4 & 4 & $-5852/9$\\
\rowcolor{uclblue!5}\entryline{13.2pt}8 & 6 & 3 & $1059/2$\\
\entryline{13.2pt}8 & 5 & 4 & $89383/36$\\
\rowcolor{uclblue!5}\entryline{13.2pt}9 & 7 & 3 & $-1387541/1440$\\
\entryline{13.2pt}9 & 6 & 4 & $-110528/15$\\
\rowcolor{uclblue!5}\entryline{13.2pt}9 & 5 & 5 & $-8713729/576$\\
\entryline{13.2pt}10 & 8 & 3 & $129269/80$\\
\rowcolor{uclblue!5}\entryline{13.2pt}10 & 7 & 4 & $1655129/90$\\
\entryline{13.2pt}10 & 6 & 5 & $15680393/240$\\
\rowcolor{uclblue!5}\entryline{13.2pt}11 & 9 & 3 & $-9263679437/3628800$\\
\entryline{13.2pt}11 & 8 & 4 & $-16446596/405$\\
\rowcolor{uclblue!5}\entryline{13.2pt}11 & 7 & 5 & $-3868176257/17280$\\
\entryline{13.2pt}11 & 6 & 6 & $-10937482/27$\\
\rowcolor{uclblue!5}\entryline{13.2pt}12 & 10 & 3 & $129106847/33600$\\
\entryline{13.2pt}12 & 9 & 4 & $9262613639/113400$\\
\rowcolor{uclblue!5}\entryline{13.2pt}12 & 8 & 5 & $8404720391/12960$\\
\entryline{13.2pt}12 & 7 & 6 & $511671503/270$\\
\rowcolor{uclblue!5}\entryline{13.2pt}13 & 11 & 3 & $-40402390397/7257600$\\
\bottomrule\end{tabular}}%
\hfill%
{\fontsize{8}{9}\selectfont\setlength{\tabcolsep}{2pt}\renewcommand{\arraystretch}{0.88}
\begin{tabular}{@{}rrrc@{}}\toprule
\makebox[10pt][r]{$N$} & \makebox[10pt][r]{$a$} & \makebox[10pt][r]{$b$} & \makebox[200pt][c]{$c_{ab}$}\\\midrule
\rowcolor{uclblue!5}\entryline{13.2pt}13 & 10 & 4 & $-75792550117/496125$\\
\entryline{13.2pt}13 & 9 & 5 & $-841605065277989/508032000$\\
\rowcolor{uclblue!5}\entryline{13.2pt}13 & 8 & 6 & $-20403037342/2835$\\
\entryline{13.2pt}13 & 7 & 7 & $-6178169635277/518400$\\
\rowcolor{uclblue!5}\entryline{13.2pt}14 & 12 & 3 & $28340692507/3628800$\\
\entryline{13.2pt}14 & 11 & 4 & $133649438218/496125$\\
\rowcolor{uclblue!5}\entryline{13.2pt}14 & 10 & 5 & $1988000520539/518400$\\
\entryline{13.2pt}14 & 9 & 6 & $30848587901989/1323000$\\
\rowcolor{uclblue!5}\entryline{13.2pt}14 & 8 & 7 & $1486210834307/25200$\\
\entryline{13.2pt}15 & 13 & 3 & $-2504168177676101/234710784000$\\
\rowcolor{uclblue!5}\entryline{13.2pt}15 & 12 & 4 & $-259335745445768/573024375$\\
\entryline{13.2pt}15 & 11 & 5 & $-875104488484327609/106686720000$\\
\rowcolor{uclblue!5}\entryline{13.2pt}15 & 10 & 6 & $-33105033152944/496125$\\
\entryline{13.2pt}15 & 9 & 7 & $-27307350444569323/112896000$\\
\rowcolor{uclblue!5}\entryline{13.2pt}15 & 8 & 8 & $-8861741140624/23625$\\
\entryline{13.2pt}16 & 14 & 3 & $34825330150693/2444904000$\\
\rowcolor{uclblue!5}\entryline{13.2pt}16 & 13 & 4 & $836591968547129/1146048750$\\
\entryline{13.2pt}16 & 12 & 5 & $535905571161707983/32598720000$\\
\rowcolor{uclblue!5}\entryline{13.2pt}16 & 11 & 6 & $3001152430065271/17364375$\\
\entryline{13.2pt}16 & 10 & 7 & $2908017558861017/3402000$\\
\rowcolor{uclblue!5}\entryline{13.2pt}16 & 9 & 8 & $184368911211013961/95256000$\\
\bottomrule\end{tabular}}%
\par
\clearpage
{\bfseries\large Supplementary Table~\thetable\quad Static potential through $G^{36}$\hfill{\small 2 / 7}}\par\vspace{4pt}
{\bfseries\small $b\geq 3$ at orders $N=17$--$22$}\par\vspace{3pt}
{\fontsize{8}{9}\selectfont\setlength{\tabcolsep}{2pt}\renewcommand{\arraystretch}{0.88}
\begin{tabular}{@{}rrrc@{}}\toprule
\makebox[10pt][r]{$N$} & \makebox[10pt][r]{$a$} & \makebox[10pt][r]{$b$} & \makebox[200pt][c]{$c_{ab}$}\\\midrule
\rowcolor{uclblue!5}\entryline{15.2pt}17 & 15 & 3 & $-\ratval{2253164513309681417}{120829111603200}$\\
\entryline{15.2pt}17 & 14 & 4 & $-\ratval{29356226154754663048}{25811882971875}$\\
\rowcolor{uclblue!5}\entryline{15.2pt}17 & 13 & 5 & $-\ratval{169161822767481172720633}{5421819110400000}$\\
\entryline{15.2pt}17 & 12 & 6 & $-\ratval{3545506147119863896}{8595365625}$\\
\rowcolor{uclblue!5}\entryline{15.2pt}17 & 11 & 7 & $-\ratval{8574513695943532077773}{3200601600000}$\\
\entryline{15.2pt}17 & 10 & 8 & $-\ratval{835952305950016}{99225}$\\
\rowcolor{uclblue!5}\entryline{15.2pt}17 & 9 & 9 & $-\ratval{129817950711443123147}{10450944000}$\\
\entryline{15.2pt}18 & 16 & 3 & $\ratval{2416036977152751803}{100690926336000}$\\
\rowcolor{uclblue!5}\entryline{15.2pt}18 & 15 & 4 & $\ratval{44388163452681399517}{25811882971875}$\\
\entryline{15.2pt}18 & 14 & 5 & $\ratval{2988350918212542374826601}{52862736326400000}$\\
\rowcolor{uclblue!5}\entryline{15.2pt}18 & 13 & 6 & $\ratval{4867607522231930502637}{5294745225000}$\\
\entryline{15.2pt}18 & 12 & 7 & $\ratval{16739178751959220725163}{2200413600000}$\\
\rowcolor{uclblue!5}\entryline{15.2pt}18 & 11 & 8 & $\ratval{398938312368905543863}{12502350000}$\\
\entryline{15.2pt}18 & 10 & 9 & $\ratval{75678684560157250877}{1143072000}$\\
\rowcolor{uclblue!5}\entryline{15.2pt}19 & 17 & 3 & $-\ratval{4671095573926781841217}{153587226304512000}$\\
\entryline{15.2pt}19 & 16 & 4 & $-\ratval{6872739902751818813462344}{2712957959758921875}$\\
\rowcolor{uclblue!5}\entryline{15.2pt}19 & 15 & 5 & $-\ratval{4374324219948178680483062959133}{44449103212690176000000}$\\
\entryline{15.2pt}19 & 14 & 6 & $-\ratval{249497826633657071561852}{129059414859375}$\\
\rowcolor{uclblue!5}\entryline{15.2pt}19 & 13 & 7 & $-\ratval{9705906518594082178958984603}{487963719936000000}$\\
\entryline{15.2pt}19 & 12 & 8 & $-\ratval{925916032102759336136}{8595365625}$\\
\rowcolor{uclblue!5}\entryline{15.2pt}19 & 11 & 9 & $-\ratval{859621378938803769038519}{2844979200000}$\\
\entryline{15.2pt}19 & 10 & 10 & $-\ratval{9555673513447387546}{22325625}$\\
\rowcolor{uclblue!5}\entryline{15.2pt}20 & 18 & 3 & $\ratval{268234054578593977847}{7052474677248000}$\\
\entryline{15.2pt}20 & 17 & 4 & $\ratval{79155749978805854485111133}{21703663678071375000}$\\
\bottomrule\end{tabular}}%
\hfill%
{\fontsize{8}{9}\selectfont\setlength{\tabcolsep}{2pt}\renewcommand{\arraystretch}{0.88}
\begin{tabular}{@{}rrrc@{}}\toprule
\makebox[10pt][r]{$N$} & \makebox[10pt][r]{$a$} & \makebox[10pt][r]{$b$} & \makebox[200pt][c]{$c_{ab}$}\\\midrule
\rowcolor{uclblue!5}\entryline{15.2pt}20 & 16 & 5 & $\ratval{141431475059133025671264999773}{854790446397888000000}$\\
\entryline{15.2pt}20 & 15 & 6 & $\ratval{1165607287331146929334452073}{301439773306546875}$\\
\rowcolor{uclblue!5}\entryline{15.2pt}20 & 14 & 7 & $\ratval{436934249580225269475862951}{9010693692000000}$\\
\entryline{15.2pt}20 & 13 & 8 & $\ratval{314729707490932949981992927}{953054140500000}$\\
\rowcolor{uclblue!5}\entryline{15.2pt}20 & 12 & 9 & $\ratval{1522560566590866266427581}{1257379200000}$\\
\entryline{15.2pt}20 & 11 & 10 & $\ratval{16725161741824756121549}{7144200000}$\\
\rowcolor{uclblue!5}\entryline{15.2pt}21 & 19 & 3 & $-\ratval{563048653831993395983827}{11979803651751936000}$\\
\entryline{15.2pt}21 & 18 & 4 & $-\ratval{101792726463665825133374702483}{19785602400521817234375}$\\
\rowcolor{uclblue!5}\entryline{15.2pt}21 & 17 & 5 & $-\ratval{246934856108951366036953088177131213}{915295933355716104192000000}$\\
\entryline{15.2pt}21 & 16 & 6 & $-\ratval{13907723814847992325820957804}{1878201664448484375}$\\
\rowcolor{uclblue!5}\entryline{15.2pt}21 & 15 & 7 & $-\ratval{29685216977633172696043909319744309}{266694619276141056000000}$\\
\entryline{15.2pt}21 & 14 & 8 & $-\ratval{1083419340477730635451103432}{1161534733734375}$\\
\rowcolor{uclblue!5}\entryline{15.2pt}21 & 13 & 9 & $-\ratval{209573952484362689482772891237}{48193947648000000}$\\
\entryline{15.2pt}21 & 12 & 10 & $-\ratval{1431669092492471815143796}{128930484375}$\\
\rowcolor{uclblue!5}\entryline{15.2pt}21 & 11 & 11 & $-\ratval{18713288899403994982532561}{1229031014400}$\\
\entryline{15.2pt}22 & 20 & 3 & $\ratval{106375787566623402726719}{1851424200725299200}$\\
\rowcolor{uclblue!5}\entryline{15.2pt}22 & 19 & 4 & $\ratval{282006639579857307385665731299}{39571204801043634468750}$\\
\entryline{15.2pt}22 & 18 & 5 & $\ratval{333071274069948436539107714744034107}{778001543352358688563200000}$\\
\rowcolor{uclblue!5}\entryline{15.2pt}22 & 17 & 6 & $\ratval{762427938744006046049293702819991}{55865230307355719250000}$\\
\entryline{15.2pt}22 & 16 & 7 & $\ratval{346430765873119757897548518651893}{1428721174693612800000}$\\
\rowcolor{uclblue!5}\entryline{15.2pt}22 & 15 & 8 & $\ratval{63951225114305831479561805339899}{26044396413685650000}$\\
\entryline{15.2pt}22 & 14 & 9 & $\ratval{8458133905124962979333084127563}{594705783672000000}$\\
\rowcolor{uclblue!5}\entryline{15.2pt}22 & 13 & 10 & $\ratval{355573428811535843103734157917}{7624433124000000}$\\
\entryline{15.2pt}22 & 12 & 11 & $\ratval{4211349678086013858064762073}{49509306000000}$\\
\bottomrule\end{tabular}}%
\par
\clearpage
{\bfseries\large Supplementary Table~\thetable\quad Static potential through $G^{36}$\hfill{\small 3 / 7}}\par\vspace{4pt}
{\bfseries\small $b\geq 3$ at orders $N=23$--$26$}\par\vspace{3pt}
{\fontsize{8}{9}\selectfont\setlength{\tabcolsep}{2pt}\renewcommand{\arraystretch}{0.88}
\begin{tabular}{@{}rrrc@{}}\toprule
\makebox[10pt][r]{$N$} & \makebox[10pt][r]{$a$} & \makebox[10pt][r]{$b$} & \makebox[200pt][c]{$c_{ab}$}\\\midrule
\rowcolor{uclblue!5}\entryline{15.2pt}23 & 21 & 3 & $-\ratval{6101064991676901916361690849}{87708135802359840768000}$\\
\entryline{15.2pt}23 & 20 & 4 & $-\ratval{50830598105802852719830647037531228}{5234023902226839965729859375}$\\
\rowcolor{uclblue!5}\entryline{15.2pt}23 & 19 & 5 & $-\ratval{159608584549716074465459461002346919368331}{240713677513219778241454080000000}$\\
\entryline{15.2pt}23 & 18 & 6 & $-\ratval{3367617199205687247692248234012538}{138499216803652720640625}$\\
\rowcolor{uclblue!5}\entryline{15.2pt}23 & 17 & 7 & $-\ratval{19394342475056647447073566656956219155687}{38442429200940076376064000000}$\\
\entryline{15.2pt}23 & 16 & 8 & $-\ratval{2226985014941102837505357510786512}{366249324567454453125}$\\
\rowcolor{uclblue!5}\entryline{15.2pt}23 & 15 & 9 & $-\ratval{1373506819578599840858751289528731103601}{32003354313136926720000000}$\\
\entryline{15.2pt}23 & 14 & 10 & $-\ratval{204947156775242707544294215004}{1161534733734375}$\\
\rowcolor{uclblue!5}\entryline{15.2pt}23 & 13 & 11 & $-\ratval{72275747776912239405757836081109}{173498211532800000}$\\
\entryline{15.2pt}23 & 12 & 12 & $-\ratval{501813757855362231262933784}{902513390625}$\\
\rowcolor{uclblue!5}\entryline{15.2pt}24 & 22 & 3 & $\ratval{2745529629711764898274235213}{32890550925884940288000}$\\
\entryline{15.2pt}24 & 21 & 4 & $\ratval{16059149612150896622423640824746067}{1231535035818079991936437500}$\\
\rowcolor{uclblue!5}\entryline{15.2pt}24 & 20 & 5 & $\ratval{689331933651347641365962490715556045687707}{686033980912676367988144128000000}$\\
\entryline{15.2pt}24 & 19 & 6 & $\ratval{1837771403058570686811495732022666651}{43726181305153216087968750}$\\
\rowcolor{uclblue!5}\entryline{15.2pt}24 & 18 & 7 & $\ratval{5145769439681456648346269249089973743273}{5105635128249853893696000000}$\\
\entryline{15.2pt}24 & 17 & 8 & $\ratval{669677843608425077064302550902028391253}{46926793458178804170000000}$\\
\rowcolor{uclblue!5}\entryline{15.2pt}24 & 16 & 9 & $\ratval{72459819212357130227347757734165543979}{600062893371317376000000}$\\
\entryline{15.2pt}24 & 15 & 10 & $\ratval{26476356328712585521296614763421711}{43407327356142750000}$\\
\rowcolor{uclblue!5}\entryline{15.2pt}24 & 14 & 11 & $\ratval{4295229729766405883012549298427}{2359943586000000}$\\
\entryline{15.2pt}24 & 13 & 12 & $\ratval{16397637682151203537901915287}{5186689200000}$\\
\rowcolor{uclblue!5}\entryline{15.2pt}25 & 23 & 3 & $-\ratval{16890723117766077606004310440811}{169978367184973371408384000}$\\
\bottomrule\end{tabular}}%
\hfill%
{\fontsize{8}{9}\selectfont\setlength{\tabcolsep}{2pt}\renewcommand{\arraystretch}{0.88}
\begin{tabular}{@{}rrrc@{}}\toprule
\makebox[10pt][r]{$N$} & \makebox[10pt][r]{$a$} & \makebox[10pt][r]{$b$} & \makebox[200pt][c]{$c_{ab}$}\\\midrule
\rowcolor{uclblue!5}\entryline{15.2pt}25 & 22 & 4 & $-\ratval{963786645359799180671070359669333420264}{55789460773835887194714571078125}$\\
\entryline{15.2pt}25 & 21 & 5 & $-\ratval{2620127378081723072281593216005471541297999926053}{1754984688611572177532550782484480000000}$\\
\rowcolor{uclblue!5}\entryline{15.2pt}25 & 20 & 6 & $-\ratval{6410995597378537885853055960257424820042376}{90679464106080002406269813671875}$\\
\entryline{15.2pt}25 & 19 & 7 & $-\ratval{1079692448963754077175462767947396333697130664523}{556048595055537687737758924800000000}$\\
\rowcolor{uclblue!5}\entryline{15.2pt}25 & 18 & 8 & $-\ratval{2985993395184593893293528986910328685378}{93486971342465586432421875}$\\
\entryline{15.2pt}25 & 17 & 9 & $-\ratval{7369930956284203741540365641621723729362847131}{23065457520564045825638400000000}$\\
\rowcolor{uclblue!5}\entryline{15.2pt}25 & 16 & 10 & $-\ratval{79315163154236373589641249614924756}{40694369396383828125}$\\
\entryline{15.2pt}25 & 15 & 11 & $-\ratval{41894857978261360753328688884105819637643}{5818791693297623040000000}$\\
\rowcolor{uclblue!5}\entryline{15.2pt}25 & 14 & 12 & $-\ratval{646647026553988410712573604688352}{40653715680703125}$\\
\entryline{15.2pt}25 & 13 & 13 & $-\ratval{68053858648626146833081622825743415881}{3279116197969920000000}$\\
\rowcolor{uclblue!5}\entryline{15.2pt}26 & 24 & 3 & $\ratval{9979568464377419738444219780459}{84989183592486685704192000}$\\
\entryline{15.2pt}26 & 23 & 4 & $\ratval{2522545920235237012498709432010840188983}{111578921547671774389429142156250}$\\
\rowcolor{uclblue!5}\entryline{15.2pt}26 & 22 & 5 & $\ratval{191196870527732188922157579882169860584836911823}{87749234430578608876627539124224000000}$\\
\entryline{15.2pt}26 & 21 & 6 & $\ratval{6042305226492103039365445560103302135537003137}{52070163388913494715066933006250000}$\\
\rowcolor{uclblue!5}\entryline{15.2pt}26 & 20 & 7 & $\ratval{21519067426766841754162361945646479870682784666861}{5942769359656059037697298508800000000}$\\
\entryline{15.2pt}26 & 19 & 8 & $\ratval{436068819329953492985471098334388002836510261}{6363471165338947537282092187500}$\\
\rowcolor{uclblue!5}\entryline{15.2pt}26 & 18 & 9 & $\ratval{1635431487914446068091804689922330357703190407}{2042254051299941557478400000000}$\\
\entryline{15.2pt}26 & 17 & 10 & $\ratval{4091316761368111370866275181828008281620879}{703901901872682062550000000}$\\
\rowcolor{uclblue!5}\entryline{15.2pt}26 & 16 & 11 & $\ratval{2797869463645624380340067885161470269069}{107154088102020960000000}$\\
\entryline{15.2pt}26 & 15 & 12 & $\ratval{62401050800976620621854864044958876507}{868146547122855000000}$\\
\rowcolor{uclblue!5}\entryline{15.2pt}26 & 14 & 13 & $\ratval{7479403319178740347740600973021116307}{62444107285560000000}$\\
\bottomrule\end{tabular}}%
\par
\clearpage
{\bfseries\large Supplementary Table~\thetable\quad Static potential through $G^{36}$\hfill{\small 4 / 7}}\par\vspace{4pt}
{\bfseries\small $b\geq 3$ at orders $N=27$--$29$}\par\vspace{3pt}
{\fontsize{8}{9}\selectfont\setlength{\tabcolsep}{2pt}\renewcommand{\arraystretch}{0.88}
\begin{tabular}{@{}rrrc@{}}\toprule
\makebox[20pt][r]{$N$} & \makebox[20pt][r]{$a$} & \makebox[20pt][r]{$b$} & \makebox[428pt][c]{$c_{ab}$}\\\midrule
\rowcolor{uclblue!5}\entryline{14.8pt}27 & 25 & 3 & $-\ratval{1489035716253639938980990336632233}{10804443121430307389885644800}$\\
\entryline{14.8pt}27 & 24 & 4 & $-\ratval{5201719247648499581931614709049358877035840764}{177803298854106699760930321323398578125}$\\
\rowcolor{uclblue!5}\entryline{14.8pt}27 & 23 & 5 & $-\ratval{10650955543180778815164473173311565795525663119255792451}{3404561486855756106938141499871377162240000000}$\\
\entryline{14.8pt}27 & 22 & 6 & $-\ratval{4468027702422267215769216901945775473243176463942}{23988073396230085596547397699316796875}$\\
\rowcolor{uclblue!5}\entryline{14.8pt}27 & 21 & 7 & $-\ratval{381950834812187922044833372562281110400125184601659803659}{58249789167321882227229078945167769600000000}$\\
\entryline{14.8pt}27 & 20 & 8 & $-\ratval{115519559820170486504450635736992582313235615188}{816115176954720021656428323046875}$\\
\rowcolor{uclblue!5}\entryline{14.8pt}27 & 19 & 9 & $-\ratval{137802453406635580878328928094408529700870777756986853}{72063897919197684330813556654080000000}$\\
\entryline{14.8pt}27 & 18 & 10 & $-\ratval{117259469635751084763419541089433622807553}{7191305487881968187109375}$\\
\rowcolor{uclblue!5}\entryline{14.8pt}27 & 17 & 11 & $-\ratval{2964348221417698950549048297391403515787224603}{33795542154672594616320000000}$\\
\entryline{14.8pt}27 & 16 & 12 & $-\ratval{2272782495448991329299234561600072698168}{7691235815916543515625}$\\
\rowcolor{uclblue!5}\entryline{14.8pt}27 & 15 & 13 & $-\ratval{473659863151260790693476040900163015637423199}{768080503515286241280000000}$\\
\entryline{14.8pt}27 & 14 & 14 & $-\ratval{160412260312452115331709354746328028}{203268578403515625}$\\
\rowcolor{uclblue!5}\entryline{14.8pt}28 & 26 & 3 & $\ratval{7960187997287542140467080518215161}{49520364306555575536975872000}$\\
\entryline{14.8pt}28 & 25 & 4 & $\ratval{53296601250161476013652333822094702454415125537}{1422426390832853598087442570587188625000}$\\
\rowcolor{uclblue!5}\entryline{14.8pt}28 & 24 & 5 & $\ratval{6663424677224339509343318441985327563369576443848171493}{1505863734570815201145716432635416821760000000}$\\
\entryline{14.8pt}28 & 23 & 6 & $\ratval{5548339014105514835347627710415259330216063596818133}{18939916617067887583229534227927239843750}$\\
\rowcolor{uclblue!5}\entryline{14.8pt}28 & 22 & 7 & $\ratval{11760319584666733940475647157729233555714187632125730543}{1017229774061687281541684283049804800000000}$\\
\entryline{14.8pt}28 & 21 & 8 & $\ratval{170405746079114684376132684540412677874857374042277031}{603128702533785009284620285011393750000}$\\
\rowcolor{uclblue!5}\entryline{14.8pt}28 & 20 & 9 & $\ratval{187086745422236698595745010207434285962143755239914757}{42787939389523625071420549263360000000}$\\
\entryline{14.8pt}28 & 19 & 10 & $\ratval{59543468096056686376480131207584088988324667371273}{1374509771713212668052931912500000}$\\
\rowcolor{uclblue!5}\entryline{14.8pt}28 & 18 & 11 & $\ratval{421734256789003501234886736699732507442166124091}{1531690538474956168108800000000}$\\
\entryline{14.8pt}28 & 17 & 12 & $\ratval{7134209758097669307921093954644782471311779}{6384597749412082200000000}$\\
\rowcolor{uclblue!5}\entryline{14.8pt}28 & 16 & 13 & $\ratval{8216762404184553774945855564252387041730151}{2863936536544923840000000}$\\
\entryline{14.8pt}28 & 15 & 14 & $\ratval{1081325704294913313293510826703789484044769}{234399567723170850000000}$\\
\rowcolor{uclblue!5}\entryline{14.8pt}29 & 27 & 3 & $-\ratval{1698512386002308066698728944151907643}{9111747032406225898803560448000}$\\
\entryline{14.8pt}29 & 26 & 4 & $-\ratval{24375675703142563293704510212209064897510571226901}{512820274555014543450475232760946179028125}$\\
\rowcolor{uclblue!5}\entryline{14.8pt}29 & 25 & 5 & $-\ratval{1691633689772538801054924462713167648598262736951284401389361909}{274027734015132734683728763803379352556255313920000000}$\\
\entryline{14.8pt}29 & 24 & 6 & $-\ratval{48804750622564750251813281079360085313190134625059567784874}{107923290818001609017601657716068288623357421875}$\\
\rowcolor{uclblue!5}\entryline{14.8pt}29 & 23 & 7 & $-\ratval{640680111331955392382514232462500806104814804914715859133271117413}{32205279156837682105776002610958298697351168000000000}$\\
\entryline{14.8pt}29 & 22 & 8 & $-\ratval{381858000672084557031721952039894008419122200259940386}{698476254772581904134762462421283203125}$\\
\rowcolor{uclblue!5}\entryline{14.8pt}29 & 21 & 9 & $-\ratval{201610343087630606537949660423033547986938586380604653404988593}{20969924100235877601802468420260397056000000000}$\\
\entryline{14.8pt}29 & 20 & 10 & $-\ratval{63893917583916063423256654139275058239714234190821}{582939412110514301183163087890625}$\\
\rowcolor{uclblue!5}\entryline{14.8pt}29 & 19 & 11 & $-\ratval{351783038013135148908244990583706704779005686885921214623}{432383387515186105984881339924480000000}$\\
\entryline{14.8pt}29 & 18 & 12 & $-\ratval{44007851440723148007519364357417890123842251}{11218436561095870371890625}$\\
\rowcolor{uclblue!5}\entryline{14.8pt}29 & 17 & 13 & $-\ratval{6752356764092048802613384222743107175889844517114301}{553570980493537099815321600000000}$\\
\entryline{14.8pt}29 & 16 & 14 & $-\ratval{3834375057188576505358508927940316268572}{158255880985937109375}$\\
\rowcolor{uclblue!5}\entryline{14.8pt}29 & 15 & 15 & $-\ratval{702578672607045537098953559245956606503425669063}{23042415105458587238400000000}$\\
\bottomrule\end{tabular}}%
\par
\clearpage
{\bfseries\large Supplementary Table~\thetable\quad Static potential through $G^{36}$\hfill{\small 5 / 7}}\par\vspace{4pt}
{\bfseries\small $b\geq 3$ at orders $N=30$--$32$}\par\vspace{3pt}
{\fontsize{8}{9}\selectfont\setlength{\tabcolsep}{2pt}\renewcommand{\arraystretch}{0.88}
\begin{tabular}{@{}rrrc@{}}\toprule
\makebox[20pt][r]{$N$} & \makebox[20pt][r]{$a$} & \makebox[20pt][r]{$b$} & \makebox[428pt][c]{$c_{ab}$}\\\midrule
\rowcolor{uclblue!5}\entryline{14.8pt}30 & 28 & 3 & $\ratval{979563792142016383997335689516110261}{4555873516203112949401780224000}$\\
\entryline{14.8pt}30 & 27 & 4 & $\ratval{153254780910213482029551496731466121853455479210913}{2564101372775072717252376163804730895140625}$\\
\rowcolor{uclblue!5}\entryline{14.8pt}30 & 26 & 5 & $\ratval{582534924875532384274893925655750293244828592024298046098183447}{68506933503783183670932190950844838139063828480000000}$\\
\entryline{14.8pt}30 & 25 & 6 & $\ratval{129453118074815290324841911740074814659449869217186966676286487}{188649912349866812562767697687687368513628773437500}$\\
\rowcolor{uclblue!5}\entryline{14.8pt}30 & 24 & 7 & $\ratval{3409579914065197931960303981666936195942926519055167867698955212413}{101849195333499169659516608257155619630373068800000000}$\\
\entryline{14.8pt}30 & 23 & 8 & $\ratval{1169735257245053013824499233870899416207873571238870124296579}{1137531392021097328248765825729310025015625000}$\\
\rowcolor{uclblue!5}\entryline{14.8pt}30 & 22 & 9 & $\ratval{9072932039084594664394643795517238943523970556661360552579061}{444674729804109011645364843733200384000000000}$\\
\entryline{14.8pt}30 & 21 & 10 & $\ratval{19207210229627127805850413226621167407165973488334431503833}{72375444304054201114154434201367250000000}$\\
\rowcolor{uclblue!5}\entryline{14.8pt}30 & 20 & 11 & $\ratval{45672569703988517999362371300750278059483913825799348523}{20056846588839199252228382467200000000}$\\
\entryline{14.8pt}30 & 19 & 12 & $\ratval{30366587473234605302467467710457282732148118414683109}{2356302465794078859519311850000000}$\\
\rowcolor{uclblue!5}\entryline{14.8pt}30 & 18 & 13 & $\ratval{879560811339437865871035520169734940872700686519087}{18380286461699474017305600000000}$\\
\entryline{14.8pt}30 & 17 & 14 & $\ratval{279039205730109418012645900007676340735333110083}{2413377949277767071600000000}$\\
\rowcolor{uclblue!5}\entryline{14.8pt}30 & 16 & 15 & $\ratval{175236252609455833469022370542770799223747961}{972324132777597600000000}$\\
\entryline{14.8pt}31 & 29 & 3 & $-\ratval{54436917389873754502701755824828203667}{220600191310887574392086200320000}$\\
\rowcolor{uclblue!5}\entryline{14.8pt}31 & 28 & 4 & $-\ratval{323847395580385614944924223631965421488844237863542656}{4344442425938564873931276013539815713333265625}$\\
\entryline{14.8pt}31 & 27 & 5 & $-\ratval{135302931066739405347530782172665183152594600727032545441260963051}{11688528436354570828509594179685962929035908481024000000}$\\
\rowcolor{uclblue!5}\entryline{14.8pt}31 & 26 & 6 & $-\ratval{104503020230389922939808141184114728449840473142634353327405921788}{101963227082577470159604606168698417384132508251953125}$\\
\entryline{14.8pt}31 & 25 & 7 & $-\ratval{1202670006502792637509087511817969151750397241079991858941153924974277373233}{21791164957417881544335807822981382029140396009717760000000000}$\\
\rowcolor{uclblue!5}\entryline{14.8pt}31 & 24 & 8 & $-\ratval{137294445975948600669107380105399224070961323702895604833199157024}{72848221302151086086881118958346094820766259765625}$\\
\entryline{14.8pt}31 & 23 & 9 & $-\ratval{1782207998512162582464881158115785585146282019933877148952827974664524507}{42510968487025740379624323446464954280503541760000000000}$\\
\rowcolor{uclblue!5}\entryline{14.8pt}31 & 22 & 10 & $-\ratval{517914954983548351217018523128900352704660675627772093268}{838829411147606211402030272766533203125}$\\
\entryline{14.8pt}31 & 21 & 11 & $-\ratval{362729951204411188102317836209897082267717626092990333235170290498077}{59764283685672251165137034997742131609600000000000}$\\
\rowcolor{uclblue!5}\entryline{14.8pt}31 & 20 & 12 & $-\ratval{292989631295962380627486035644767904600876376755582912}{7345036592592480194907854907421875}$\\
\entryline{14.8pt}31 & 19 & 13 & $-\ratval{7553389765241092448518660599365046816842332513781604452639107}{43238338751518610598488133992448000000000}$\\
\rowcolor{uclblue!5}\entryline{14.8pt}31 & 18 & 14 & $-\ratval{223646755479177194198085814624562919575697881075492}{441725939593149895893193359375}$\\
\entryline{14.8pt}31 & 17 & 15 & $-\ratval{559837782919502573884511007829415273707795011760589915443}{581249529518213954806087680000000000}$\\
\rowcolor{uclblue!5}\entryline{14.8pt}31 & 16 & 16 & $-\ratval{37896882312074485293467689499676822119395786816}{31726347740655742001953125}$\\
\entryline{14.8pt}32 & 30 & 3 & $\ratval{73846193730888945904220546106292413929}{261962727181678994590602362880000}$\\
\rowcolor{uclblue!5}\entryline{14.8pt}32 & 29 & 4 & $\ratval{1202470323345074697167560910959729729085345494821154181}{13033327277815694621793828040619447139999796875}$\\
\entryline{14.8pt}32 & 28 & 5 & $\ratval{2505062329349886240904471107310322569071811832598183644712613498601}{160717265999875348892006919970681990274243741614080000000}$\\
\rowcolor{uclblue!5}\entryline{14.8pt}32 & 27 & 6 & $\ratval{2465636910714345202059811462864367986314029126778403952053955381314}{1634501428081317627710025353431559478672912026220703125}$\\
\entryline{14.8pt}32 & 26 & 7 & $\ratval{5846103397789378901656276202902018854392324237543075806345673851263158827}{65478260088395076755816730237323864270253593779200000000000}$\\
\rowcolor{uclblue!5}\entryline{14.8pt}32 & 25 & 8 & $\ratval{15930049919688962561841916097728655891683233682857730221917638662633323}{4723107805559392743616929449380827389877578564062500000}$\\
\entryline{14.8pt}32 & 24 & 9 & $\ratval{608404431742919414532080468218932618161824493960481949959417387792544597}{7274942523821369261394043446939687116455219200000000000}$\\
\rowcolor{uclblue!5}\entryline{14.8pt}32 & 23 & 10 & $\ratval{21059527647064270140103624412320706547886566043733632258275629287741}{15203107054361965792044755260872228484333828125000}$\\
\entryline{14.8pt}32 & 22 & 11 & $\ratval{1354796195466677122420204768606306431974605231366507359302381286997}{87545337430183961667681203609973825600000000000}$\\
\rowcolor{uclblue!5}\entryline{14.8pt}32 & 21 & 12 & $\ratval{141138219266372398283110791690368794377237877043002701133566287}{1206257405067570018569240570022787500000000}$\\
\entryline{14.8pt}32 & 20 & 13 & $\ratval{205516578869141190736370904540537398922111410758284132032239}{343831655808671987181057985152000000000}$\\
\rowcolor{uclblue!5}\entryline{14.8pt}32 & 19 & 14 & $\ratval{9298982382590492188207481455388171273429264754522152587}{4531350895757843960614061250000000}$\\
\entryline{14.8pt}32 & 18 & 15 & $\ratval{1417315402712401413659701806696121633567630015412379331}{301551574762256995596420000000000}$\\
\rowcolor{uclblue!5}\entryline{14.8pt}32 & 17 & 16 & $\ratval{1011683937902332922781551755735796778759876299066883323}{141906623417532703810080000000000}$\\
\bottomrule\end{tabular}}%
\par
\clearpage
{\bfseries\large Supplementary Table~\thetable\quad Static potential through $G^{36}$\hfill{\small 6 / 7}}\par\vspace{4pt}
{\bfseries\small $b\geq 3$ at orders $N=33$--$34$}\par\vspace{3pt}
{\fontsize{8}{9}\selectfont\setlength{\tabcolsep}{2pt}\renewcommand{\arraystretch}{0.88}
\begin{tabular}{@{}rrrc@{}}\toprule
\makebox[20pt][r]{$N$} & \makebox[20pt][r]{$a$} & \makebox[20pt][r]{$b$} & \makebox[428pt][c]{$c_{ab}$}\\\midrule
\rowcolor{uclblue!5}\entryline{14.8pt}33 & 31 & 3 & $-\ratval{318864226691969604813562256536969178858789}{994505771555174074009414061260800000}$\\
\entryline{14.8pt}33 & 30 & 4 & $-\ratval{243453628181499734457969112805077737621308471403738647848688}{2147227635692857873245911375864013296867826535359375}$\\
\rowcolor{uclblue!5}\entryline{14.8pt}33 & 29 & 5 & $-\ratval{3478148228439808082047658105880290340596183583908789842411074589267647346553}{167420319564296568339571838973555129229904217001141752299520000000}$\\
\entryline{14.8pt}33 & 28 & 6 & $-\ratval{195878380551692582280737484658000578795000311598467719069341030938391952}{89433707039182991581307289243431894746962789009097236328125}$\\
\rowcolor{uclblue!5}\entryline{14.8pt}33 & 27 & 7 & $-\ratval{332206528795627033712285464205995290827898351254540303182940627314906777621695151733}{2340699848256265880725807368257992227956133686062158466252800000000000}$\\
\entryline{14.8pt}33 & 26 & 8 & $-\ratval{456958786990227996833567736467492956687019538494539301032616482687210544}{77390089355676299851139896082042098794556573763232421875}$\\
\rowcolor{uclblue!5}\entryline{14.8pt}33 & 25 & 9 & $-\ratval{6745575522642466354375181139485402462751198678397231163528556297649769858591712271}{41548487852143427477866940249151168402227688391861862400000000000}$\\
\entryline{14.8pt}33 & 24 & 10 & $-\ratval{43798624599413380161418892417844502534792140608183931212123684681296}{14569644260430217217376223791669218964153251953125}$\\
\rowcolor{uclblue!5}\entryline{14.8pt}33 & 23 & 11 & $-\ratval{3717830989709521334163006730276910989005752983160796356934726908363333162369}{98102234970059400876056131030303740647315865600000000000}$\\
\entryline{14.8pt}33 & 22 & 12 & $-\ratval{17822573665415547594025558791076480157698660028908772289808208}{54523911724594403741131967729824658203125}$\\
\rowcolor{uclblue!5}\entryline{14.8pt}33 & 21 & 13 & $-\ratval{461120505866502642945467697911760160666004925030477147064678438638305117}{239057134742689004660548139990968526438400000000000}$\\
\entryline{14.8pt}33 & 20 & 14 & $-\ratval{4532418795361834702299857286245968386282485228936048890288}{584264274410765470049488458544921875}$\\
\rowcolor{uclblue!5}\entryline{14.8pt}33 & 19 & 15 & $-\ratval{319725059369976951395256357333227483863574537373912278459441428291}{15133418563031513709470846897356800000000000}$\\
\entryline{14.8pt}33 & 18 & 16 & $-\ratval{939927019460334122922828391755861790234175786974431296}{24294926677623244274125634765625}$\\
\rowcolor{uclblue!5}\entryline{14.8pt}33 & 17 & 17 & $-\ratval{169596687317344964993583434623163699614657789350127353429259933}{3580497101832197961605500108800000000000}$\\
\entryline{14.8pt}34 & 32 & 3 & $\ratval{60199027308938986328071045555903871063467}{165750961925862345668235676876800000}$\\
\rowcolor{uclblue!5}\entryline{14.8pt}34 & 31 & 4 & $\ratval{81534843588705891741980497140141340220057041052988414274}{589088514593376645609303532472980328358800146875}$\\
\entryline{14.8pt}34 & 30 & 5 & $\ratval{46608703802966455220723110948053522787642258441577496200297101516789004702641}{1699316243577610168646654165581584561683527802561588785840128000000}$\\
\rowcolor{uclblue!5}\entryline{14.8pt}34 & 29 & 6 & $\ratval{1007557055514458491088491609358816032684253218227081466542072303886485085433}{320888140856588573793730553805433638352102486964640883945312500}$\\
\entryline{14.8pt}34 & 28 & 7 & $\ratval{77458587400804777140688718681624358981378219296052211143050034438339781289937989}{348964660653100863479529987979093726007242300135161446400000000000}$\\
\rowcolor{uclblue!5}\entryline{14.8pt}34 & 27 & 8 & $\ratval{282623009150703124703878945683808592456854202181684633523167926820792841062881}{27903316596225093373367874243950751161052390170838337734375000}$\\
\entryline{14.8pt}34 & 26 & 9 & $\ratval{199550906234382251239603796282645288480798501783857435700962167757219254789683171}{649195122689741054341670941392987006284807631122841600000000000}$\\
\rowcolor{uclblue!5}\entryline{14.8pt}34 & 25 & 10 & $\ratval{188045842660952544658155506512835392615706271731833866231227766573186915171943}{29717794312579699142837720095504165937109724325081250000000}$\\
\entryline{14.8pt}34 & 24 & 11 & $\ratval{10248461088228022918037638664608482530994947096969256249665634184681427800421}{114580344750186565866956184289300072084169702400000000000}$\\
\rowcolor{uclblue!5}\entryline{14.8pt}34 & 23 & 12 & $\ratval{1062445926182822301192768486160369187359135935355600798595333393912799151}{1216248564348957263363580420869778278746706250000000}$\\
\entryline{14.8pt}34 & 22 & 13 & $\ratval{4134137710813847415563324246285203289212837515651764446915108438225777}{700362699441471693341449628879790604800000000000}$\\
\rowcolor{uclblue!5}\entryline{14.8pt}34 & 21 & 14 & $\ratval{25106027828307569583840568251460202865552306358213891381379647496029}{911930598231082934038345870937227350000000000}$\\
\entryline{14.8pt}34 & 20 & 15 & $\ratval{176823842837270130455547637212236931356383294823564164599796991}{2005684658883919925222838246720000000000}$\\
\rowcolor{uclblue!5}\entryline{14.8pt}34 & 19 & 16 & $\ratval{373673167139588979335879022801433102468353646549440746868443}{1940484383595123766662962700000000000}$\\
\entryline{14.8pt}34 & 18 & 17 & $\ratval{211862121902061932784287450526740771999401467002031416551013}{743023080214201237149578880000000000}$\\
\bottomrule\end{tabular}}%
\par
\clearpage
{\bfseries\large Supplementary Table~\thetable\quad Static potential through $G^{36}$\hfill{\small 7 / 7}}\par\vspace{4pt}
{\bfseries\small $b\geq 3$ at orders $N=35$--$36$}\par\vspace{3pt}
{\fontsize{8}{9}\selectfont\setlength{\tabcolsep}{2pt}\renewcommand{\arraystretch}{0.88}
\begin{tabular}{@{}rrrc@{}}\toprule
\makebox[20pt][r]{$N$} & \makebox[20pt][r]{$a$} & \makebox[20pt][r]{$b$} & \makebox[428pt][c]{$c_{ab}$}\\\midrule
\rowcolor{uclblue!5}\entryline{14.8pt}35 & 33 & 3 & $-\ratval{226129162965968200255932436920469220131824237149}{551763167839056921106983028776763392000000}$\\
\entryline{14.8pt}35 & 32 & 4 & $-\ratval{28038416293142273357209262686503980390783205943545431508119984}{166985955405525884779245183988040480439807617239453125}$\\
\rowcolor{uclblue!5}\entryline{14.8pt}35 & 31 & 5 & $-\ratval{517002174879923445341686638594509126212057892577253928320156768190513517593804191}{14404973080173280044989329926699278361348058757099006476890931200000000}$\\
\entryline{14.8pt}35 & 30 & 6 & $-\ratval{50140289133592289126038860543403189282312139873624991667030297696626003877920712}{11271597057763744390222027865608113339165539982741716849684033203125}$\\
\rowcolor{uclblue!5}\entryline{14.8pt}35 & 29 & 7 & $-\ratval{174565703329676276794039504127044446480383970993395189758179041546070863866779333100154197}{510536203639616930892160386689088205871691150197770178228256768000000000000}$\\
\entryline{14.8pt}35 & 28 & 8 & $-\ratval{24107763679832948632525387776768863614874284737330245338616895993172042070507162992}{1414018008086579247378775382233606784305805529651089538650537109375}$\\
\rowcolor{uclblue!5}\entryline{14.8pt}35 & 27 & 9 & $-\ratval{78484155274575253153197218725954250348657982346621588625233504972604798860776900571995185933}{138026388651975486454639408891437285698117291199713360437995110400000000000}$\\
\entryline{14.8pt}35 & 26 & 10 & $-\ratval{947057357459110385293471761823415994758026140104478661410378184021224657659036}{73133634441114103359327201797529783360855962206254638671875}$\\
\rowcolor{uclblue!5}\entryline{14.8pt}35 & 25 & 11 & $-\ratval{16024428141080292199779559742860195194154399855301817504217060718477409317827357238368187}{78526642040551077933168517070895708280210331060618919936000000000000}$\\
\entryline{14.8pt}35 & 24 & 12 & $-\ratval{1049757649942018774927106296026933893300755125833351470187858080171896592}{468309994085256981987092907589367752419211669921875}$\\
\rowcolor{uclblue!5}\entryline{14.8pt}35 & 23 & 13 & $-\ratval{77467968848418068645793864824226629737369322430980030432569981268722597301295959}{4501161369214490157842575423743348100288610304000000000000}$\\
\entryline{14.8pt}35 & 22 & 14 & $-\ratval{1725359774405005337429085609994307950752012073022672712374134736072}{18701701721535880483208264931329857763671875}$\\
\rowcolor{uclblue!5}\entryline{14.8pt}35 & 21 & 15 & $-\ratval{293066971280083404761986487054036338606505821492073995652259944285040551}{852253599795682726062560213871545548800000000000}$\\
\entryline{14.8pt}35 & 20 & 16 & $-\ratval{1315434474035019901575216982839016708310557997211716609698430512}{1484615521277755059395750173162646484375}$\\
\rowcolor{uclblue!5}\entryline{14.8pt}35 & 19 & 17 & $-\ratval{9747966527783704413120853969343408576894349118291251870085296708546343}{6214790556551608296689361125847859200000000000}$\\
\entryline{14.8pt}35 & 18 & 18 & $-\ratval{17629181519854392986507343675621906370164177687603620526182}{9285520976187603961570817607421875}$\\
\rowcolor{uclblue!5}\entryline{14.8pt}36 & 34 & 3 & $\ratval{21187395892243173127038222877499181267417049541}{45980263986588076758915252398063616000000}$\\
\entryline{14.8pt}36 & 33 & 4 & $\ratval{11168744296897201296000043004790008934061618467457067780773903201}{55153075556796549372802123625764227253833601579659375000}$\\
\rowcolor{uclblue!5}\entryline{14.8pt}36 & 32 & 5 & $\ratval{67592573984346484503564426743901107769953484618927732799767221499768565381104566249}{1451301037827457964532674990114952294905816919777724902546761318400000000}$\\
\entryline{14.8pt}36 & 31 & 6 & $\ratval{27163987208809147847213621898402543060788082463760623804086560264372830453412314}{4358350862335314497552517441368470491144008793326797181877826171875}$\\
\rowcolor{uclblue!5}\entryline{14.8pt}36 & 30 & 7 & $\ratval{105325773377874854436452454601700911843891479687133409839208967631566943646756545879484037149}{202816204844539160807300135045127444784826984540508374843342727168000000000000}$\\
\entryline{14.8pt}36 & 29 & 8 & $\ratval{73363719705343129194332456467464094891503855251923414919320099233701758035153570929849}{2601793134879305815176946703309836483122682174558004751116988281250000}$\\
\rowcolor{uclblue!5}\entryline{14.8pt}36 & 28 & 9 & $\ratval{9768917080954147063004042830022520230241796365519667413433839034622918355994444338237450133}{9489314219823314693756459361286313391745563769980293530112163840000000000}$\\
\entryline{14.8pt}36 & 27 & 10 & $\ratval{9655703076327518390083941022875276968452332264258277087801921076704091120912053940689}{373955175692318478645626547367565430560213032634998886254687500000}$\\
\rowcolor{uclblue!5}\entryline{14.8pt}36 & 26 & 11 & $\ratval{69209098411014253467814410590171189406753909957174828313039408909958872113665120464783}{153372347735451324088219759904093180234785802852771328000000000000}$\\
\entryline{14.8pt}36 & 25 & 12 & $\ratval{207504797139531479276253094004506690843762717698843596239442416370754378070247184547}{37444420833850420919975527320335249080758252649602375000000000}$\\
\rowcolor{uclblue!5}\entryline{14.8pt}36 & 24 & 13 & $\ratval{165022205342784039661234076222902383615915451357117773406531723616210529144984017}{3437410342505596976008685528679002162525091072000000000000}$\\
\entryline{14.8pt}36 & 23 & 14 & $\ratval{334543822314543689572346429793776373352585889156350514279539203096107513731}{1140233029077147434403356644565417136325037109375000}$\\
\rowcolor{uclblue!5}\entryline{14.8pt}36 & 22 & 15 & $\ratval{772954504012953751176377814505380435912535461512153716599664214224384447}{612817362011287731673768425269816779200000000000}$\\
\entryline{14.8pt}36 & 21 & 16 & $\ratval{32302635014451794836122608051091297878611384406021811108361420893909803}{8511352250156774051024561462080788600000000000}$\\
\rowcolor{uclblue!5}\entryline{14.8pt}36 & 20 & 17 & $\ratval{10700884944351753911574060336054996199486565209052252277002574358297}{1346654156435418070208441292019200000000000}$\\
\entryline{14.8pt}36 & 19 & 18 & $\ratval{182013701921322358550890390508795831985525119179967545928093284559}{15805029695006328065717979751200000000000}$\\
\bottomrule\end{tabular}}%
\par
\endgroup
\clearpage
\pdfbookmark[1]{References}{references}
\bibliography{references}

\begin{thebibliography}{50}%
\makeatletter
\providecommand \@ifxundefined [1]{%
 \@ifx{#1\undefined}
}%
\providecommand \@ifnum [1]{%
 \ifnum #1\expandafter \@firstoftwo
 \else \expandafter \@secondoftwo
 \fi
}%
\providecommand \@ifx [1]{%
 \ifx #1\expandafter \@firstoftwo
 \else \expandafter \@secondoftwo
 \fi
}%
\providecommand \natexlab [1]{#1}%
\providecommand \enquote  [1]{``#1''}%
\providecommand \bibnamefont  [1]{#1}%
\providecommand \bibfnamefont [1]{#1}%
\providecommand \citenamefont [1]{#1}%
\providecommand \href@noop [0]{\@secondoftwo}%
\providecommand \href [0]{\begingroup \@sanitize@url \@href}%
\providecommand \@href[1]{\@@startlink{#1}\@@href}%
\providecommand \@@href[1]{\endgroup#1\@@endlink}%
\providecommand \@sanitize@url [0]{\catcode `\\12\catcode `\$12\catcode
  `\&12\catcode `\#12\catcode `\^12\catcode `\_12\catcode `\%12\relax}%
\providecommand \@@startlink[1]{}%
\providecommand \@@endlink[0]{}%
\providecommand \url  [0]{\begingroup\@sanitize@url \@url }%
\providecommand \@url [1]{\endgroup\@href {#1}{\urlprefix }}%
\providecommand \urlprefix  [0]{URL }%
\providecommand \Eprint [0]{\href }%
\providecommand \doibase [0]{https://doi.org/}%
\providecommand \selectlanguage [0]{\@gobble}%
\providecommand \bibinfo  [0]{\@secondoftwo}%
\providecommand \bibfield  [0]{\@secondoftwo}%
\providecommand \translation [1]{[#1]}%
\providecommand \BibitemOpen [0]{}%
\providecommand \bibitemStop [0]{}%
\providecommand \bibitemNoStop [0]{.\EOS\space}%
\providecommand \EOS [0]{\spacefactor3000\relax}%
\providecommand \BibitemShut  [1]{\csname bibitem#1\endcsname}%
\let\auto@bib@innerbib\@empty
\bibitem [{\citenamefont {Goldberger}\ and\ \citenamefont
  {Rothstein}(2006)}]{Goldberger:2004jt}%
  \BibitemOpen
  \bibfield  {author} {\bibinfo {author} {\bibfnamefont {W.~D.}\ \bibnamefont
  {Goldberger}}\ and\ \bibinfo {author} {\bibfnamefont {I.~Z.}\ \bibnamefont
  {Rothstein}},\ }\bibfield  {title} {\bibinfo {title} {{An Effective field
  theory of gravity for extended objects}},\ }\href
  {https://doi.org/10.1103/PhysRevD.73.104029} {\bibfield  {journal} {\bibinfo
  {journal} {Phys. Rev. D}\ }\textbf {\bibinfo {volume} {73}},\ \bibinfo
  {pages} {104029} (\bibinfo {year} {2006})},\ \Eprint
  {https://arxiv.org/abs/hep-th/0409156} {arXiv:hep-th/0409156} \BibitemShut
  {NoStop}%
\bibitem [{\citenamefont {Damour}\ and\ \citenamefont
  {Jaranowski}(2017)}]{Damour:2017ced}%
  \BibitemOpen
  \bibfield  {author} {\bibinfo {author} {\bibfnamefont {T.}~\bibnamefont
  {Damour}}\ and\ \bibinfo {author} {\bibfnamefont {P.}~\bibnamefont
  {Jaranowski}},\ }\bibfield  {title} {\bibinfo {title} {{Four-loop static
  contribution to the gravitational interaction potential of two point
  masses}},\ }\href {https://doi.org/10.1103/PhysRevD.95.084005} {\bibfield
  {journal} {\bibinfo  {journal} {Phys. Rev. D}\ }\textbf {\bibinfo {volume}
  {95}},\ \bibinfo {pages} {084005} (\bibinfo {year} {2017})},\ \Eprint
  {https://arxiv.org/abs/1701.02645} {arXiv:1701.02645 [gr-qc]} \BibitemShut
  {NoStop}%
\bibitem [{\citenamefont {Bl{\"u}mlein}\ \emph {et~al.}(2020)\citenamefont
  {Bl{\"u}mlein}, \citenamefont {Maier},\ and\ \citenamefont
  {Marquard}}]{Blumlein:2019zku}%
  \BibitemOpen
  \bibfield  {author} {\bibinfo {author} {\bibfnamefont {J.}~\bibnamefont
  {Bl{\"u}mlein}}, \bibinfo {author} {\bibfnamefont {A.}~\bibnamefont
  {Maier}},\ and\ \bibinfo {author} {\bibfnamefont {P.}~\bibnamefont
  {Marquard}},\ }\bibfield  {title} {\bibinfo {title} {{Five-Loop Static
  Contribution to the Gravitational Interaction Potential of Two Point
  Masses}},\ }\href {https://doi.org/10.1016/j.physletb.2019.135100} {\bibfield
   {journal} {\bibinfo  {journal} {Phys. Lett. B}\ }\textbf {\bibinfo {volume}
  {800}},\ \bibinfo {pages} {135100} (\bibinfo {year} {2020})},\ \Eprint
  {https://arxiv.org/abs/1902.11180} {arXiv:1902.11180 [gr-qc]} \BibitemShut
  {NoStop}%
\bibitem [{\citenamefont {Brunello}\ \emph
  {et~al.}(2026{\natexlab{a}})\citenamefont {Brunello}, \citenamefont {Mandal},
  \citenamefont {Mastrolia}, \citenamefont {Patil}, \citenamefont {Pegorin},
  \citenamefont {Ronca}, \citenamefont {Smith}, \citenamefont {Steinhoff},\
  and\ \citenamefont {Torres~Bobadilla}}]{Brunello:2025gpf}%
  \BibitemOpen
  \bibfield  {author} {\bibinfo {author} {\bibfnamefont {G.}~\bibnamefont
  {Brunello}}, \bibinfo {author} {\bibfnamefont {M.~K.}\ \bibnamefont
  {Mandal}}, \bibinfo {author} {\bibfnamefont {P.}~\bibnamefont {Mastrolia}},
  \bibinfo {author} {\bibfnamefont {R.}~\bibnamefont {Patil}}, \bibinfo
  {author} {\bibfnamefont {M.}~\bibnamefont {Pegorin}}, \bibinfo {author}
  {\bibfnamefont {J.}~\bibnamefont {Ronca}}, \bibinfo {author} {\bibfnamefont
  {S.}~\bibnamefont {Smith}}, \bibinfo {author} {\bibfnamefont
  {J.}~\bibnamefont {Steinhoff}},\ and\ \bibinfo {author} {\bibfnamefont
  {W.~J.}\ \bibnamefont {Torres~Bobadilla}},\ }\bibfield  {title} {\bibinfo
  {title} {{Six-Loop Gravitational Interactions at the Sixth Post-Newtonian
  Order}},\ }\href {https://doi.org/10.1103/c2r3-cqtf} {\bibfield  {journal}
  {\bibinfo  {journal} {Phys. Rev. Lett.}\ }\textbf {\bibinfo {volume} {137}},\
  \bibinfo {pages} {111401} (\bibinfo {year} {2026}{\natexlab{a}})},\ \Eprint
  {https://arxiv.org/abs/2512.19498} {arXiv:2512.19498 [hep-th]} \BibitemShut
  {NoStop}%
\bibitem [{\citenamefont {Kol}\ and\ \citenamefont
  {Smolkin}(2009)}]{Kol:2009mj}%
  \BibitemOpen
  \bibfield  {author} {\bibinfo {author} {\bibfnamefont {B.}~\bibnamefont
  {Kol}}\ and\ \bibinfo {author} {\bibfnamefont {M.}~\bibnamefont {Smolkin}},\
  }\bibfield  {title} {\bibinfo {title} {{Dressing the Post-Newtonian two-body
  problem and Classical Effective Field Theory}},\ }\href
  {https://doi.org/10.1103/PhysRevD.80.124044} {\bibfield  {journal} {\bibinfo
  {journal} {Phys. Rev. D}\ }\textbf {\bibinfo {volume} {80}},\ \bibinfo
  {pages} {124044} (\bibinfo {year} {2009})},\ \Eprint
  {https://arxiv.org/abs/0910.5222} {arXiv:0910.5222 [hep-th]} \BibitemShut
  {NoStop}%
\bibitem [{\citenamefont {Monteiro}(2026{\natexlab{a}})}]{Monteiro:2026xos}%
  \BibitemOpen
  \bibfield  {author} {\bibinfo {author} {\bibfnamefont {R.}~\bibnamefont
  {Monteiro}},\ }\href@noop {} {\bibinfo {title} {{Exact static two-body
  gravitational potential at first self-force order}}} (\bibinfo {year}
  {2026}{\natexlab{a}}),\ \Eprint {https://arxiv.org/abs/2611.03511}
  {arXiv:2611.03511 [gr-qc]} \BibitemShut {NoStop}%
\bibitem [{\citenamefont {Liu}\ and\ \citenamefont {Yuan}(2026)}]{Liu:2026sib}%
  \BibitemOpen
  \bibfield  {author} {\bibinfo {author} {\bibfnamefont {Z.}~\bibnamefont
  {Liu}}\ and\ \bibinfo {author} {\bibfnamefont {X.-B.}\ \bibnamefont {Yuan}},\
  }\href@noop {} {\bibinfo {title} {{Gravity between two masses beyond Newton's
  law}}} (\bibinfo {year} {2026}),\ \Eprint {https://arxiv.org/abs/2610.40462}
  {arXiv:2610.40462 [hep-th]} \BibitemShut {NoStop}%
\bibitem [{\citenamefont {Liu}\ and\ \citenamefont
  {Zhang}(2026)}]{Liu:2026bpp}%
  \BibitemOpen
  \bibfield  {author} {\bibinfo {author} {\bibfnamefont {Z.}~\bibnamefont
  {Liu}}\ and\ \bibinfo {author} {\bibfnamefont {Y.}~\bibnamefont {Zhang}},\
  }\href@noop {} {\bibinfo {title} {{Exact Static Potential at Second
  Self-Force Order in General Relativity: Elliptic Structure and Gauge
  Collapse}}} (\bibinfo {year} {2026}),\ \Eprint
  {https://arxiv.org/abs/2612.37374} {arXiv:2612.37374 [hep-th]} \BibitemShut
  {NoStop}%
\bibitem [{\citenamefont {Detweiler}(2008)}]{Detweiler:2008ft}%
  \BibitemOpen
  \bibfield  {author} {\bibinfo {author} {\bibfnamefont {S.~L.}\ \bibnamefont
  {Detweiler}},\ }\bibfield  {title} {\bibinfo {title} {{A Consequence of the
  gravitational self-force for circular orbits of the Schwarzschild
  geometry}},\ }\href {https://doi.org/10.1103/PhysRevD.77.124026} {\bibfield
  {journal} {\bibinfo  {journal} {Phys. Rev. D}\ }\textbf {\bibinfo {volume}
  {77}},\ \bibinfo {pages} {124026} (\bibinfo {year} {2008})},\ \Eprint
  {https://arxiv.org/abs/0804.3529} {arXiv:0804.3529 [gr-qc]} \BibitemShut
  {NoStop}%
\bibitem [{\citenamefont {Le~Tiec}\ \emph {et~al.}(2012)\citenamefont
  {Le~Tiec}, \citenamefont {Blanchet},\ and\ \citenamefont
  {Whiting}}]{LeTiec:2011ab}%
  \BibitemOpen
  \bibfield  {author} {\bibinfo {author} {\bibfnamefont {A.}~\bibnamefont
  {Le~Tiec}}, \bibinfo {author} {\bibfnamefont {L.}~\bibnamefont {Blanchet}},\
  and\ \bibinfo {author} {\bibfnamefont {B.~F.}\ \bibnamefont {Whiting}},\
  }\bibfield  {title} {\bibinfo {title} {{The First Law of Binary Black Hole
  Mechanics in General Relativity and Post-Newtonian Theory}},\ }\href
  {https://doi.org/10.1103/PhysRevD.85.064039} {\bibfield  {journal} {\bibinfo
  {journal} {Phys. Rev. D}\ }\textbf {\bibinfo {volume} {85}},\ \bibinfo
  {pages} {064039} (\bibinfo {year} {2012})},\ \Eprint
  {https://arxiv.org/abs/1111.5378} {arXiv:1111.5378 [gr-qc]} \BibitemShut
  {NoStop}%
\bibitem [{\citenamefont {Gilmore}\ and\ \citenamefont
  {Ross}(2008)}]{Gilmore:2008gq}%
  \BibitemOpen
  \bibfield  {author} {\bibinfo {author} {\bibfnamefont {J.~B.}\ \bibnamefont
  {Gilmore}}\ and\ \bibinfo {author} {\bibfnamefont {A.}~\bibnamefont {Ross}},\
  }\bibfield  {title} {\bibinfo {title} {{Effective field theory calculation of
  second post-Newtonian binary dynamics}},\ }\href
  {https://doi.org/10.1103/PhysRevD.78.124021} {\bibfield  {journal} {\bibinfo
  {journal} {Phys. Rev. D}\ }\textbf {\bibinfo {volume} {78}},\ \bibinfo
  {pages} {124021} (\bibinfo {year} {2008})},\ \Eprint
  {https://arxiv.org/abs/0810.1328} {arXiv:0810.1328 [gr-qc]} \BibitemShut
  {NoStop}%
\bibitem [{\citenamefont {Gonze}(1995)}]{Gonze:1995pra}%
  \BibitemOpen
  \bibfield  {author} {\bibinfo {author} {\bibfnamefont {X.}~\bibnamefont
  {Gonze}},\ }\bibfield  {title} {\bibinfo {title} {{Perturbation expansion of
  variational principles at arbitrary order}},\ }\href
  {https://doi.org/10.1103/PhysRevA.52.1086} {\bibfield  {journal} {\bibinfo
  {journal} {Phys. Rev. A}\ }\textbf {\bibinfo {volume} {52}},\ \bibinfo
  {pages} {1086} (\bibinfo {year} {1995})}\BibitemShut {NoStop}%
\bibitem [{\citenamefont {Bernard}\ \emph {et~al.}(2016)\citenamefont
  {Bernard}, \citenamefont {Blanchet}, \citenamefont {Boh{\'e}}, \citenamefont
  {Faye},\ and\ \citenamefont {Marsat}}]{Bernard:2015njp}%
  \BibitemOpen
  \bibfield  {author} {\bibinfo {author} {\bibfnamefont {L.}~\bibnamefont
  {Bernard}}, \bibinfo {author} {\bibfnamefont {L.}~\bibnamefont {Blanchet}},
  \bibinfo {author} {\bibfnamefont {A.}~\bibnamefont {Boh{\'e}}}, \bibinfo
  {author} {\bibfnamefont {G.}~\bibnamefont {Faye}},\ and\ \bibinfo {author}
  {\bibfnamefont {S.}~\bibnamefont {Marsat}},\ }\bibfield  {title} {\bibinfo
  {title} {{Fokker action of nonspinning compact binaries at the fourth
  post-Newtonian approximation}},\ }\href
  {https://doi.org/10.1103/PhysRevD.93.084037} {\bibfield  {journal} {\bibinfo
  {journal} {Phys. Rev. D}\ }\textbf {\bibinfo {volume} {93}},\ \bibinfo
  {pages} {084037} (\bibinfo {year} {2016})},\ \Eprint
  {https://arxiv.org/abs/1512.02876} {arXiv:1512.02876 [gr-qc]} \BibitemShut
  {NoStop}%
\bibitem [{\citenamefont {Porto}\ and\ \citenamefont
  {Rothstein}(2017)}]{Porto:2017dgs}%
  \BibitemOpen
  \bibfield  {author} {\bibinfo {author} {\bibfnamefont {R.~A.}\ \bibnamefont
  {Porto}}\ and\ \bibinfo {author} {\bibfnamefont {I.~Z.}\ \bibnamefont
  {Rothstein}},\ }\bibfield  {title} {\bibinfo {title} {{Apparent ambiguities
  in the post-Newtonian expansion for binary systems}},\ }\href
  {https://doi.org/10.1103/PhysRevD.96.024062} {\bibfield  {journal} {\bibinfo
  {journal} {Phys. Rev. D}\ }\textbf {\bibinfo {volume} {96}},\ \bibinfo
  {pages} {024062} (\bibinfo {year} {2017})},\ \Eprint
  {https://arxiv.org/abs/1703.06433} {arXiv:1703.06433 [gr-qc]} \BibitemShut
  {NoStop}%
\bibitem [{\citenamefont {Foffa}\ \emph
  {et~al.}(2019{\natexlab{a}})\citenamefont {Foffa}, \citenamefont {Porto},
  \citenamefont {Rothstein},\ and\ \citenamefont {Sturani}}]{Foffa:2019yfl}%
  \BibitemOpen
  \bibfield  {author} {\bibinfo {author} {\bibfnamefont {S.}~\bibnamefont
  {Foffa}}, \bibinfo {author} {\bibfnamefont {R.~A.}\ \bibnamefont {Porto}},
  \bibinfo {author} {\bibfnamefont {I.}~\bibnamefont {Rothstein}},\ and\
  \bibinfo {author} {\bibfnamefont {R.}~\bibnamefont {Sturani}},\ }\bibfield
  {title} {\bibinfo {title} {{Conservative dynamics of binary systems to fourth
  Post-Newtonian order in the EFT approach II: Renormalized Lagrangian}},\
  }\href {https://doi.org/10.1103/PhysRevD.100.024048} {\bibfield  {journal}
  {\bibinfo  {journal} {Phys. Rev. D}\ }\textbf {\bibinfo {volume} {100}},\
  \bibinfo {pages} {024048} (\bibinfo {year} {2019}{\natexlab{a}})},\ \Eprint
  {https://arxiv.org/abs/1903.05118} {arXiv:1903.05118 [gr-qc]} \BibitemShut
  {NoStop}%
\bibitem [{\citenamefont {Pound}\ and\ \citenamefont
  {Wardell}(2021)}]{Pound:2021qin}%
  \BibitemOpen
  \bibfield  {author} {\bibinfo {author} {\bibfnamefont {A.}~\bibnamefont
  {Pound}}\ and\ \bibinfo {author} {\bibfnamefont {B.}~\bibnamefont
  {Wardell}},\ }\href {https://doi.org/10.1007/978-981-15-4702-7_38-1}
  {\bibinfo {title} {{Black hole perturbation theory and gravitational
  self-force}}} (\bibinfo {year} {2021}),\ \Eprint
  {https://arxiv.org/abs/2101.04592} {arXiv:2101.04592 [gr-qc]} \BibitemShut
  {NoStop}%
\bibitem [{\citenamefont {Cheung}\ \emph {et~al.}(2024)\citenamefont {Cheung},
  \citenamefont {Parra-Martinez}, \citenamefont {Rothstein}, \citenamefont
  {Shah},\ and\ \citenamefont {Wilson-Gerow}}]{Cheung:2023lnj}%
  \BibitemOpen
  \bibfield  {author} {\bibinfo {author} {\bibfnamefont {C.}~\bibnamefont
  {Cheung}}, \bibinfo {author} {\bibfnamefont {J.}~\bibnamefont
  {Parra-Martinez}}, \bibinfo {author} {\bibfnamefont {I.~Z.}\ \bibnamefont
  {Rothstein}}, \bibinfo {author} {\bibfnamefont {N.}~\bibnamefont {Shah}},\
  and\ \bibinfo {author} {\bibfnamefont {J.}~\bibnamefont {Wilson-Gerow}},\
  }\bibfield  {title} {\bibinfo {title} {{Effective Field Theory for Extreme
  Mass Ratio Binaries}},\ }\href
  {https://doi.org/10.1103/PhysRevLett.132.091402} {\bibfield  {journal}
  {\bibinfo  {journal} {Phys. Rev. Lett.}\ }\textbf {\bibinfo {volume} {132}},\
  \bibinfo {pages} {091402} (\bibinfo {year} {2024})},\ \Eprint
  {https://arxiv.org/abs/2308.14832} {arXiv:2308.14832 [hep-th]} \BibitemShut
  {NoStop}%
\bibitem [{\citenamefont {Kosmopoulos}\ and\ \citenamefont
  {Solon}(2024)}]{Kosmopoulos:2023bwc}%
  \BibitemOpen
  \bibfield  {author} {\bibinfo {author} {\bibfnamefont {D.}~\bibnamefont
  {Kosmopoulos}}\ and\ \bibinfo {author} {\bibfnamefont {M.~P.}\ \bibnamefont
  {Solon}},\ }\bibfield  {title} {\bibinfo {title} {{Gravitational self force
  from scattering amplitudes in curved space}},\ }\href
  {https://doi.org/10.1007/JHEP03(2024)125} {\bibfield  {journal} {\bibinfo
  {journal} {JHEP}\ }\textbf {\bibinfo {volume} {03}},\ \bibinfo {pages}
  {125}},\ \Eprint {https://arxiv.org/abs/2308.15304} {arXiv:2308.15304
  [hep-th]} \BibitemShut {NoStop}%
\bibitem [{\citenamefont {Damour}\ \emph {et~al.}(2014)\citenamefont {Damour},
  \citenamefont {Jaranowski},\ and\ \citenamefont
  {Sch{\"a}fer}}]{Damour:2014jta}%
  \BibitemOpen
  \bibfield  {author} {\bibinfo {author} {\bibfnamefont {T.}~\bibnamefont
  {Damour}}, \bibinfo {author} {\bibfnamefont {P.}~\bibnamefont {Jaranowski}},\
  and\ \bibinfo {author} {\bibfnamefont {G.}~\bibnamefont {Sch{\"a}fer}},\
  }\bibfield  {title} {\bibinfo {title} {{Nonlocal-in-time action for the
  fourth post-Newtonian conservative dynamics of two-body systems}},\ }\href
  {https://doi.org/10.1103/PhysRevD.89.064058} {\bibfield  {journal} {\bibinfo
  {journal} {Phys. Rev. D}\ }\textbf {\bibinfo {volume} {89}},\ \bibinfo
  {pages} {064058} (\bibinfo {year} {2014})},\ \Eprint
  {https://arxiv.org/abs/1401.4548} {arXiv:1401.4548 [gr-qc]} \BibitemShut
  {NoStop}%
\bibitem [{\citenamefont {Bini}\ \emph
  {et~al.}(2020{\natexlab{a}})\citenamefont {Bini}, \citenamefont {Damour},\
  and\ \citenamefont {Geralico}}]{Bini:2020hmy}%
  \BibitemOpen
  \bibfield  {author} {\bibinfo {author} {\bibfnamefont {D.}~\bibnamefont
  {Bini}}, \bibinfo {author} {\bibfnamefont {T.}~\bibnamefont {Damour}},\ and\
  \bibinfo {author} {\bibfnamefont {A.}~\bibnamefont {Geralico}},\ }\bibfield
  {title} {\bibinfo {title} {{Sixth post-Newtonian nonlocal-in-time dynamics of
  binary systems}},\ }\href {https://doi.org/10.1103/PhysRevD.102.084047}
  {\bibfield  {journal} {\bibinfo  {journal} {Phys. Rev. D}\ }\textbf {\bibinfo
  {volume} {102}},\ \bibinfo {pages} {084047} (\bibinfo {year}
  {2020}{\natexlab{a}})},\ \Eprint {https://arxiv.org/abs/2007.11239}
  {arXiv:2007.11239 [gr-qc]} \BibitemShut {NoStop}%
\bibitem [{\citenamefont {Brunello}(2026)}]{Brunello:2026mkv}%
  \BibitemOpen
  \bibfield  {author} {\bibinfo {author} {\bibfnamefont {G.}~\bibnamefont
  {Brunello}},\ }\href@noop {} {\bibinfo {title} {{Far-Zone Gravitational
  Interactions at the Sixth Post-Newtonian Order}}} (\bibinfo {year} {2026}),\
  \Eprint {https://arxiv.org/abs/2610.42057} {arXiv:2610.42057 [hep-th]}
  \BibitemShut {NoStop}%
\bibitem [{\citenamefont {Bini}\ \emph
  {et~al.}(2020{\natexlab{b}})\citenamefont {Bini}, \citenamefont {Damour},\
  and\ \citenamefont {Geralico}}]{Bini:2020nsb}%
  \BibitemOpen
  \bibfield  {author} {\bibinfo {author} {\bibfnamefont {D.}~\bibnamefont
  {Bini}}, \bibinfo {author} {\bibfnamefont {T.}~\bibnamefont {Damour}},\ and\
  \bibinfo {author} {\bibfnamefont {A.}~\bibnamefont {Geralico}},\ }\bibfield
  {title} {\bibinfo {title} {{Sixth post-Newtonian local-in-time dynamics of
  binary systems}},\ }\href {https://doi.org/10.1103/PhysRevD.102.024061}
  {\bibfield  {journal} {\bibinfo  {journal} {Phys. Rev. D}\ }\textbf {\bibinfo
  {volume} {102}},\ \bibinfo {pages} {024061} (\bibinfo {year}
  {2020}{\natexlab{b}})},\ \Eprint {https://arxiv.org/abs/2004.05407}
  {arXiv:2004.05407 [gr-qc]} \BibitemShut {NoStop}%
\bibitem [{\citenamefont {Buonanno}\ and\ \citenamefont
  {Damour}(1999)}]{Buonanno:1998gg}%
  \BibitemOpen
  \bibfield  {author} {\bibinfo {author} {\bibfnamefont {A.}~\bibnamefont
  {Buonanno}}\ and\ \bibinfo {author} {\bibfnamefont {T.}~\bibnamefont
  {Damour}},\ }\bibfield  {title} {\bibinfo {title} {{Effective one-body
  approach to general relativistic two-body dynamics}},\ }\href
  {https://doi.org/10.1103/PhysRevD.59.084006} {\bibfield  {journal} {\bibinfo
  {journal} {Phys. Rev. D}\ }\textbf {\bibinfo {volume} {59}},\ \bibinfo
  {pages} {084006} (\bibinfo {year} {1999})},\ \Eprint
  {https://arxiv.org/abs/gr-qc/9811091} {arXiv:gr-qc/9811091} \BibitemShut
  {NoStop}%
\bibitem [{\citenamefont {Barack}\ \emph {et~al.}(2010)\citenamefont {Barack},
  \citenamefont {Damour},\ and\ \citenamefont {Sago}}]{Barack:2010ny}%
  \BibitemOpen
  \bibfield  {author} {\bibinfo {author} {\bibfnamefont {L.}~\bibnamefont
  {Barack}}, \bibinfo {author} {\bibfnamefont {T.}~\bibnamefont {Damour}},\
  and\ \bibinfo {author} {\bibfnamefont {N.}~\bibnamefont {Sago}},\ }\bibfield
  {title} {\bibinfo {title} {{Precession effect of the gravitational self-force
  in a Schwarzschild spacetime and the effective one-body formalism}},\ }\href
  {https://doi.org/10.1103/PhysRevD.82.084036} {\bibfield  {journal} {\bibinfo
  {journal} {Phys. Rev. D}\ }\textbf {\bibinfo {volume} {82}},\ \bibinfo
  {pages} {084036} (\bibinfo {year} {2010})},\ \Eprint
  {https://arxiv.org/abs/1008.0935} {arXiv:1008.0935 [gr-qc]} \BibitemShut
  {NoStop}%
\bibitem [{\citenamefont {Le~Tiec}\ \emph {et~al.}(2011)\citenamefont
  {Le~Tiec}, \citenamefont {Mroue}, \citenamefont {Barack}, \citenamefont
  {Buonanno}, \citenamefont {Pfeiffer}, \citenamefont {Sago},\ and\
  \citenamefont {Taracchini}}]{LeTiec:2011bk}%
  \BibitemOpen
  \bibfield  {author} {\bibinfo {author} {\bibfnamefont {A.}~\bibnamefont
  {Le~Tiec}}, \bibinfo {author} {\bibfnamefont {A.~H.}\ \bibnamefont {Mroue}},
  \bibinfo {author} {\bibfnamefont {L.}~\bibnamefont {Barack}}, \bibinfo
  {author} {\bibfnamefont {A.}~\bibnamefont {Buonanno}}, \bibinfo {author}
  {\bibfnamefont {H.~P.}\ \bibnamefont {Pfeiffer}}, \bibinfo {author}
  {\bibfnamefont {N.}~\bibnamefont {Sago}},\ and\ \bibinfo {author}
  {\bibfnamefont {A.}~\bibnamefont {Taracchini}},\ }\bibfield  {title}
  {\bibinfo {title} {{Periastron Advance in Black Hole Binaries}},\ }\href
  {https://doi.org/10.1103/PhysRevLett.107.141101} {\bibfield  {journal}
  {\bibinfo  {journal} {Phys. Rev. Lett.}\ }\textbf {\bibinfo {volume} {107}},\
  \bibinfo {pages} {141101} (\bibinfo {year} {2011})},\ \Eprint
  {https://arxiv.org/abs/1106.3278} {arXiv:1106.3278 [gr-qc]} \BibitemShut
  {NoStop}%
\bibitem [{\citenamefont {K{\"a}lin}\ and\ \citenamefont
  {Porto}(2020{\natexlab{a}})}]{Kalin:2019rwq}%
  \BibitemOpen
  \bibfield  {author} {\bibinfo {author} {\bibfnamefont {G.}~\bibnamefont
  {K{\"a}lin}}\ and\ \bibinfo {author} {\bibfnamefont {R.~A.}\ \bibnamefont
  {Porto}},\ }\bibfield  {title} {\bibinfo {title} {{From Boundary Data to
  Bound States}},\ }\href {https://doi.org/10.1007/JHEP01(2020)072} {\bibfield
  {journal} {\bibinfo  {journal} {JHEP}\ }\textbf {\bibinfo {volume} {01}},\
  \bibinfo {pages} {072}},\ \Eprint {https://arxiv.org/abs/1910.03008}
  {arXiv:1910.03008 [hep-th]} \BibitemShut {NoStop}%
\bibitem [{\citenamefont {K{\"a}lin}\ and\ \citenamefont
  {Porto}(2020{\natexlab{b}})}]{Kalin:2019inp}%
  \BibitemOpen
  \bibfield  {author} {\bibinfo {author} {\bibfnamefont {G.}~\bibnamefont
  {K{\"a}lin}}\ and\ \bibinfo {author} {\bibfnamefont {R.~A.}\ \bibnamefont
  {Porto}},\ }\bibfield  {title} {\bibinfo {title} {{From boundary data to
  bound states. Part II. Scattering angle to dynamical invariants (with
  twist)}},\ }\href {https://doi.org/10.1007/JHEP02(2020)120} {\bibfield
  {journal} {\bibinfo  {journal} {JHEP}\ }\textbf {\bibinfo {volume} {02}},\
  \bibinfo {pages} {120}},\ \Eprint {https://arxiv.org/abs/1911.09130}
  {arXiv:1911.09130 [hep-th]} \BibitemShut {NoStop}%
\bibitem [{\citenamefont {Cho}\ \emph {et~al.}(2022)\citenamefont {Cho},
  \citenamefont {K{\"a}lin},\ and\ \citenamefont {Porto}}]{Cho:2021arx}%
  \BibitemOpen
  \bibfield  {author} {\bibinfo {author} {\bibfnamefont {G.}~\bibnamefont
  {Cho}}, \bibinfo {author} {\bibfnamefont {G.}~\bibnamefont {K{\"a}lin}},\
  and\ \bibinfo {author} {\bibfnamefont {R.~A.}\ \bibnamefont {Porto}},\
  }\bibfield  {title} {\bibinfo {title} {{From boundary data to bound states.
  Part III. Radiative effects}},\ }\href
  {https://doi.org/10.1007/JHEP04(2022)154} {\bibfield  {journal} {\bibinfo
  {journal} {JHEP}\ }\textbf {\bibinfo {volume} {04}},\ \bibinfo {pages}
  {154}},\ \bibinfo {note} {[Erratum: JHEP 07, 002 (2022)]},\ \Eprint
  {https://arxiv.org/abs/2112.03976} {arXiv:2112.03976 [hep-th]} \BibitemShut
  {NoStop}%
\bibitem [{\citenamefont {Blanchet}\ \emph {et~al.}(2004)\citenamefont
  {Blanchet}, \citenamefont {Damour},\ and\ \citenamefont
  {Esposito-Farese}}]{Blanchet:2003gy}%
  \BibitemOpen
  \bibfield  {author} {\bibinfo {author} {\bibfnamefont {L.}~\bibnamefont
  {Blanchet}}, \bibinfo {author} {\bibfnamefont {T.}~\bibnamefont {Damour}},\
  and\ \bibinfo {author} {\bibfnamefont {G.}~\bibnamefont {Esposito-Farese}},\
  }\bibfield  {title} {\bibinfo {title} {{Dimensional regularization of the
  third postNewtonian dynamics of point particles in harmonic coordinates}},\
  }\href {https://doi.org/10.1103/PhysRevD.69.124007} {\bibfield  {journal}
  {\bibinfo  {journal} {Phys. Rev. D}\ }\textbf {\bibinfo {volume} {69}},\
  \bibinfo {pages} {124007} (\bibinfo {year} {2004})},\ \Eprint
  {https://arxiv.org/abs/gr-qc/0311052} {arXiv:gr-qc/0311052} \BibitemShut
  {NoStop}%
\bibitem [{\citenamefont {Weyl}(1917)}]{Weyl:1917rtf}%
  \BibitemOpen
  \bibfield  {author} {\bibinfo {author} {\bibfnamefont {H.}~\bibnamefont
  {Weyl}},\ }\bibfield  {title} {\bibinfo {title} {{Zur Gravitationstheorie}},\
  }\href {https://doi.org/10.1002/andp.19173591804} {\bibfield  {journal}
  {\bibinfo  {journal} {Annalen Phys.}\ }\textbf {\bibinfo {volume} {359}},\
  \bibinfo {pages} {117} (\bibinfo {year} {1917})}\BibitemShut {NoStop}%
\bibitem [{\citenamefont {Cardoso}\ and\ \citenamefont
  {Serra}(2018)}]{Cardoso:2017cgi}%
  \BibitemOpen
  \bibfield  {author} {\bibinfo {author} {\bibfnamefont {G.~L.}\ \bibnamefont
  {Cardoso}}\ and\ \bibinfo {author} {\bibfnamefont {J.~C.}\ \bibnamefont
  {Serra}},\ }\bibfield  {title} {\bibinfo {title} {{New gravitational
  solutions via a Riemann-Hilbert approach}},\ }\href
  {https://doi.org/10.1007/JHEP03(2018)080} {\bibfield  {journal} {\bibinfo
  {journal} {JHEP}\ }\textbf {\bibinfo {volume} {03}},\ \bibinfo {pages}
  {080}},\ \Eprint {https://arxiv.org/abs/1711.01113} {arXiv:1711.01113
  [hep-th]} \BibitemShut {NoStop}%
\bibitem [{\citenamefont {Foffa}\ \emph
  {et~al.}(2019{\natexlab{b}})\citenamefont {Foffa}, \citenamefont {Mastrolia},
  \citenamefont {Sturani}, \citenamefont {Sturm},\ and\ \citenamefont
  {Torres~Bobadilla}}]{Foffa:2019hrb}%
  \BibitemOpen
  \bibfield  {author} {\bibinfo {author} {\bibfnamefont {S.}~\bibnamefont
  {Foffa}}, \bibinfo {author} {\bibfnamefont {P.}~\bibnamefont {Mastrolia}},
  \bibinfo {author} {\bibfnamefont {R.}~\bibnamefont {Sturani}}, \bibinfo
  {author} {\bibfnamefont {C.}~\bibnamefont {Sturm}},\ and\ \bibinfo {author}
  {\bibfnamefont {W.~J.}\ \bibnamefont {Torres~Bobadilla}},\ }\bibfield
  {title} {\bibinfo {title} {{Static two-body potential at fifth post-Newtonian
  order}},\ }\href {https://doi.org/10.1103/PhysRevLett.122.241605} {\bibfield
  {journal} {\bibinfo  {journal} {Phys. Rev. Lett.}\ }\textbf {\bibinfo
  {volume} {122}},\ \bibinfo {pages} {241605} (\bibinfo {year}
  {2019}{\natexlab{b}})},\ \Eprint {https://arxiv.org/abs/1902.10571}
  {arXiv:1902.10571 [gr-qc]} \BibitemShut {NoStop}%
\bibitem [{\citenamefont {Brunello}\ \emph
  {et~al.}(2026{\natexlab{b}})\citenamefont {Brunello}, \citenamefont {Mandal},
  \citenamefont {Mastrolia}, \citenamefont {Patil}, \citenamefont {Pegorin},
  \citenamefont {Smith},\ and\ \citenamefont {Steinhoff}}]{Brunello:2026anu}%
  \BibitemOpen
  \bibfield  {author} {\bibinfo {author} {\bibfnamefont {G.}~\bibnamefont
  {Brunello}}, \bibinfo {author} {\bibfnamefont {M.~K.}\ \bibnamefont
  {Mandal}}, \bibinfo {author} {\bibfnamefont {P.}~\bibnamefont {Mastrolia}},
  \bibinfo {author} {\bibfnamefont {R.}~\bibnamefont {Patil}}, \bibinfo
  {author} {\bibfnamefont {M.}~\bibnamefont {Pegorin}}, \bibinfo {author}
  {\bibfnamefont {S.}~\bibnamefont {Smith}},\ and\ \bibinfo {author}
  {\bibfnamefont {J.}~\bibnamefont {Steinhoff}},\ }\bibfield  {title} {\bibinfo
  {title} {{All-Order Structure of Static Gravitational Interactions and the
  Seventh Post-Newtonian Potential}},\ }\href
  {https://doi.org/10.1103/kcxq-7zsk} {\bibfield  {journal} {\bibinfo
  {journal} {Phys. Rev. Lett.}\ }\textbf {\bibinfo {volume} {137}},\ \bibinfo
  {pages} {201401} (\bibinfo {year} {2026}{\natexlab{b}})},\ \Eprint
  {https://arxiv.org/abs/2604.14134} {arXiv:2604.14134 [hep-th]} \BibitemShut
  {NoStop}%
\bibitem [{\citenamefont {Martel}\ and\ \citenamefont
  {Poisson}(2005)}]{Martel:2005ir}%
  \BibitemOpen
  \bibfield  {author} {\bibinfo {author} {\bibfnamefont {K.}~\bibnamefont
  {Martel}}\ and\ \bibinfo {author} {\bibfnamefont {E.}~\bibnamefont
  {Poisson}},\ }\bibfield  {title} {\bibinfo {title} {{Gravitational
  perturbations of the Schwarzschild spacetime: A Practical covariant and
  gauge-invariant formalism}},\ }\href
  {https://doi.org/10.1103/PhysRevD.71.104003} {\bibfield  {journal} {\bibinfo
  {journal} {Phys. Rev. D}\ }\textbf {\bibinfo {volume} {71}},\ \bibinfo
  {pages} {104003} (\bibinfo {year} {2005})},\ \Eprint
  {https://arxiv.org/abs/gr-qc/0502028} {arXiv:gr-qc/0502028} \BibitemShut
  {NoStop}%
\bibitem [{\citenamefont {Ishibashi}\ and\ \citenamefont
  {Kodama}(2011)}]{Ishibashi:2011ws}%
  \BibitemOpen
  \bibfield  {author} {\bibinfo {author} {\bibfnamefont {A.}~\bibnamefont
  {Ishibashi}}\ and\ \bibinfo {author} {\bibfnamefont {H.}~\bibnamefont
  {Kodama}},\ }\bibfield  {title} {\bibinfo {title} {{Perturbations and
  Stability of Static Black Holes in Higher Dimensions}},\ }\href
  {https://doi.org/10.1143/PTPS.189.165} {\bibfield  {journal} {\bibinfo
  {journal} {Prog. Theor. Phys. Suppl.}\ }\textbf {\bibinfo {volume} {189}},\
  \bibinfo {pages} {165} (\bibinfo {year} {2011})},\ \Eprint
  {https://arxiv.org/abs/1103.6148} {arXiv:1103.6148 [hep-th]} \BibitemShut
  {NoStop}%
\bibitem [{\citenamefont {Hui}\ \emph {et~al.}(2021)\citenamefont {Hui},
  \citenamefont {Joyce}, \citenamefont {Penco}, \citenamefont {Santoni},\ and\
  \citenamefont {Solomon}}]{Hui:2020xxx}%
  \BibitemOpen
  \bibfield  {author} {\bibinfo {author} {\bibfnamefont {L.}~\bibnamefont
  {Hui}}, \bibinfo {author} {\bibfnamefont {A.}~\bibnamefont {Joyce}}, \bibinfo
  {author} {\bibfnamefont {R.}~\bibnamefont {Penco}}, \bibinfo {author}
  {\bibfnamefont {L.}~\bibnamefont {Santoni}},\ and\ \bibinfo {author}
  {\bibfnamefont {A.~R.}\ \bibnamefont {Solomon}},\ }\bibfield  {title}
  {\bibinfo {title} {{Static response and Love numbers of Schwarzschild black
  holes}},\ }\href {https://doi.org/10.1088/1475-7516/2021/04/052} {\bibfield
  {journal} {\bibinfo  {journal} {JCAP}\ }\textbf {\bibinfo {volume} {04}},\
  \bibinfo {pages} {052}},\ \Eprint {https://arxiv.org/abs/2010.00593}
  {arXiv:2010.00593 [hep-th]} \BibitemShut {NoStop}%
\bibitem [{\citenamefont {Bernard}\ \emph {et~al.}(2017)\citenamefont
  {Bernard}, \citenamefont {Blanchet}, \citenamefont {Boh{\'e}}, \citenamefont
  {Faye},\ and\ \citenamefont {Marsat}}]{Bernard:2016wrg}%
  \BibitemOpen
  \bibfield  {author} {\bibinfo {author} {\bibfnamefont {L.}~\bibnamefont
  {Bernard}}, \bibinfo {author} {\bibfnamefont {L.}~\bibnamefont {Blanchet}},
  \bibinfo {author} {\bibfnamefont {A.}~\bibnamefont {Boh{\'e}}}, \bibinfo
  {author} {\bibfnamefont {G.}~\bibnamefont {Faye}},\ and\ \bibinfo {author}
  {\bibfnamefont {S.}~\bibnamefont {Marsat}},\ }\bibfield  {title} {\bibinfo
  {title} {{Energy and periastron advance of compact binaries on circular
  orbits at the fourth post-Newtonian order}},\ }\href
  {https://doi.org/10.1103/PhysRevD.95.044026} {\bibfield  {journal} {\bibinfo
  {journal} {Phys. Rev. D}\ }\textbf {\bibinfo {volume} {95}},\ \bibinfo
  {pages} {044026} (\bibinfo {year} {2017})},\ \Eprint
  {https://arxiv.org/abs/1610.07934} {arXiv:1610.07934 [gr-qc]} \BibitemShut
  {NoStop}%
\bibitem [{\citenamefont {Foffa}\ and\ \citenamefont
  {Sturani}(2020)}]{Foffa:2019eeb}%
  \BibitemOpen
  \bibfield  {author} {\bibinfo {author} {\bibfnamefont {S.}~\bibnamefont
  {Foffa}}\ and\ \bibinfo {author} {\bibfnamefont {R.}~\bibnamefont
  {Sturani}},\ }\bibfield  {title} {\bibinfo {title} {{Hereditary terms at
  next-to-leading order in two-body gravitational dynamics}},\ }\href
  {https://doi.org/10.1103/PhysRevD.101.064033} {\bibfield  {journal} {\bibinfo
   {journal} {Phys. Rev. D}\ }\textbf {\bibinfo {volume} {101}},\ \bibinfo
  {pages} {064033} (\bibinfo {year} {2020})},\ \bibinfo {note} {[Erratum:
  Phys.Rev.D 103, 089901 (2021)]},\ \Eprint {https://arxiv.org/abs/1907.02869}
  {arXiv:1907.02869 [gr-qc]} \BibitemShut {NoStop}%
\bibitem [{\citenamefont {Blanchet}\ \emph {et~al.}(2020)\citenamefont
  {Blanchet}, \citenamefont {Foffa}, \citenamefont {Larrouturou},\ and\
  \citenamefont {Sturani}}]{Blanchet:2019rjs}%
  \BibitemOpen
  \bibfield  {author} {\bibinfo {author} {\bibfnamefont {L.}~\bibnamefont
  {Blanchet}}, \bibinfo {author} {\bibfnamefont {S.}~\bibnamefont {Foffa}},
  \bibinfo {author} {\bibfnamefont {F.}~\bibnamefont {Larrouturou}},\ and\
  \bibinfo {author} {\bibfnamefont {R.}~\bibnamefont {Sturani}},\ }\bibfield
  {title} {\bibinfo {title} {{Logarithmic tail contributions to the energy
  function of circular compact binaries}},\ }\href
  {https://doi.org/10.1103/PhysRevD.101.084045} {\bibfield  {journal} {\bibinfo
   {journal} {Phys. Rev. D}\ }\textbf {\bibinfo {volume} {101}},\ \bibinfo
  {pages} {084045} (\bibinfo {year} {2020})},\ \Eprint
  {https://arxiv.org/abs/1912.12359} {arXiv:1912.12359 [gr-qc]} \BibitemShut
  {NoStop}%
\bibitem [{\citenamefont {Blanchet}\ \emph {et~al.}(2023)\citenamefont
  {Blanchet}, \citenamefont {Faye}, \citenamefont {Henry}, \citenamefont
  {Larrouturou},\ and\ \citenamefont {Trestini}}]{Blanchet:2023bwj}%
  \BibitemOpen
  \bibfield  {author} {\bibinfo {author} {\bibfnamefont {L.}~\bibnamefont
  {Blanchet}}, \bibinfo {author} {\bibfnamefont {G.}~\bibnamefont {Faye}},
  \bibinfo {author} {\bibfnamefont {Q.}~\bibnamefont {Henry}}, \bibinfo
  {author} {\bibfnamefont {F.}~\bibnamefont {Larrouturou}},\ and\ \bibinfo
  {author} {\bibfnamefont {D.}~\bibnamefont {Trestini}},\ }\bibfield  {title}
  {\bibinfo {title} {{Gravitational-Wave Phasing of Quasicircular Compact
  Binary Systems to the Fourth-and-a-Half Post-Newtonian Order}},\ }\href
  {https://doi.org/10.1103/PhysRevLett.131.121402} {\bibfield  {journal}
  {\bibinfo  {journal} {Phys. Rev. Lett.}\ }\textbf {\bibinfo {volume} {131}},\
  \bibinfo {pages} {121402} (\bibinfo {year} {2023})},\ \Eprint
  {https://arxiv.org/abs/2304.11185} {arXiv:2304.11185 [gr-qc]} \BibitemShut
  {NoStop}%
\bibitem [{\citenamefont {Ruijl}\ \emph {et~al.}(2020)\citenamefont {Ruijl},
  \citenamefont {Ueda},\ and\ \citenamefont {Vermaseren}}]{Ruijl:2017cxj}%
  \BibitemOpen
  \bibfield  {author} {\bibinfo {author} {\bibfnamefont {B.}~\bibnamefont
  {Ruijl}}, \bibinfo {author} {\bibfnamefont {T.}~\bibnamefont {Ueda}},\ and\
  \bibinfo {author} {\bibfnamefont {J.~A.~M.}\ \bibnamefont {Vermaseren}},\
  }\bibfield  {title} {\bibinfo {title} {{Forcer, a FORM program for the
  parametric reduction of four-loop massless propagator diagrams}},\ }\href
  {https://doi.org/10.1016/j.cpc.2020.107198} {\bibfield  {journal} {\bibinfo
  {journal} {Comput. Phys. Commun.}\ }\textbf {\bibinfo {volume} {253}},\
  \bibinfo {pages} {107198} (\bibinfo {year} {2020})},\ \Eprint
  {https://arxiv.org/abs/1704.06650} {arXiv:1704.06650 [hep-ph]} \BibitemShut
  {NoStop}%
\bibitem [{\citenamefont {Bini}\ \emph
  {et~al.}(2020{\natexlab{c}})\citenamefont {Bini}, \citenamefont {Damour},\
  and\ \citenamefont {Geralico}}]{Bini:2020wpo}%
  \BibitemOpen
  \bibfield  {author} {\bibinfo {author} {\bibfnamefont {D.}~\bibnamefont
  {Bini}}, \bibinfo {author} {\bibfnamefont {T.}~\bibnamefont {Damour}},\ and\
  \bibinfo {author} {\bibfnamefont {A.}~\bibnamefont {Geralico}},\ }\bibfield
  {title} {\bibinfo {title} {{Binary dynamics at the fifth and fifth-and-a-half
  post-Newtonian orders}},\ }\href
  {https://doi.org/10.1103/PhysRevD.102.024062} {\bibfield  {journal} {\bibinfo
   {journal} {Phys. Rev. D}\ }\textbf {\bibinfo {volume} {102}},\ \bibinfo
  {pages} {024062} (\bibinfo {year} {2020}{\natexlab{c}})},\ \Eprint
  {https://arxiv.org/abs/2003.11891} {arXiv:2003.11891 [gr-qc]} \BibitemShut
  {NoStop}%
\bibitem [{\citenamefont {Porto}\ and\ \citenamefont
  {Riva}(2026)}]{Porto:2026fsd}%
  \BibitemOpen
  \bibfield  {author} {\bibinfo {author} {\bibfnamefont {R.~A.}\ \bibnamefont
  {Porto}}\ and\ \bibinfo {author} {\bibfnamefont {M.~M.}\ \bibnamefont
  {Riva}},\ }\bibfield  {title} {\bibinfo {title} {{Black hole dynamics at
  fifth post-Newtonian order}},\ }\href
  {https://doi.org/10.1007/JHEP09(2026)075} {\bibfield  {journal} {\bibinfo
  {journal} {JHEP}\ }\textbf {\bibinfo {volume} {09}},\ \bibinfo {pages}
  {075}},\ \Eprint {https://arxiv.org/abs/2604.09545v3} {arXiv:2604.09545v3
  [gr-qc]} \BibitemShut {NoStop}%
\bibitem [{\citenamefont {Bern}\ \emph
  {et~al.}(2026{\natexlab{a}})\citenamefont {Bern}, \citenamefont {Herrmann},
  \citenamefont {Roiban}, \citenamefont {Ruf}, \citenamefont {Smirnov},
  \citenamefont {Smith},\ and\ \citenamefont {Zeng}}]{Bern:2025wyd}%
  \BibitemOpen
  \bibfield  {author} {\bibinfo {author} {\bibfnamefont {Z.}~\bibnamefont
  {Bern}}, \bibinfo {author} {\bibfnamefont {E.}~\bibnamefont {Herrmann}},
  \bibinfo {author} {\bibfnamefont {R.}~\bibnamefont {Roiban}}, \bibinfo
  {author} {\bibfnamefont {M.~S.}\ \bibnamefont {Ruf}}, \bibinfo {author}
  {\bibfnamefont {A.~V.}\ \bibnamefont {Smirnov}}, \bibinfo {author}
  {\bibfnamefont {S.}~\bibnamefont {Smith}},\ and\ \bibinfo {author}
  {\bibfnamefont {M.}~\bibnamefont {Zeng}},\ }\bibfield  {title} {\bibinfo
  {title} {{Scattering Amplitudes and Conservative Binary Dynamics at O(G5)
  without Self-Force Truncation}},\ }\href {https://doi.org/10.1103/zjcp-ssrw}
  {\bibfield  {journal} {\bibinfo  {journal} {Phys. Rev. Lett.}\ }\textbf
  {\bibinfo {volume} {137}},\ \bibinfo {pages} {021402} (\bibinfo {year}
  {2026}{\natexlab{a}})},\ \Eprint {https://arxiv.org/abs/2512.23654}
  {arXiv:2512.23654 [hep-th]} \BibitemShut {NoStop}%
\bibitem [{\citenamefont {Porto}(2026)}]{Porto:2026eae}%
  \BibitemOpen
  \bibfield  {author} {\bibinfo {author} {\bibfnamefont {R.~A.}\ \bibnamefont
  {Porto}},\ }\href@noop {} {\bibinfo {title} {{From Boundary Data to Bound
  States V: Nonlocal-in-time effects}}} (\bibinfo {year} {2026}),\ \Eprint
  {https://arxiv.org/abs/2612.37714} {arXiv:2612.37714 [hep-th]} \BibitemShut
  {NoStop}%
\bibitem [{\citenamefont {Bini}\ \emph {et~al.}(2021)\citenamefont {Bini},
  \citenamefont {Damour}, \citenamefont {Geralico}, \citenamefont {Laporta},\
  and\ \citenamefont {Mastrolia}}]{Bini:2020rzn}%
  \BibitemOpen
  \bibfield  {author} {\bibinfo {author} {\bibfnamefont {D.}~\bibnamefont
  {Bini}}, \bibinfo {author} {\bibfnamefont {T.}~\bibnamefont {Damour}},
  \bibinfo {author} {\bibfnamefont {A.}~\bibnamefont {Geralico}}, \bibinfo
  {author} {\bibfnamefont {S.}~\bibnamefont {Laporta}},\ and\ \bibinfo {author}
  {\bibfnamefont {P.}~\bibnamefont {Mastrolia}},\ }\bibfield  {title} {\bibinfo
  {title} {{Gravitational scattering at the seventh order in $G$: nonlocal
  contribution at the sixth post-Newtonian accuracy}},\ }\href
  {https://doi.org/10.1103/PhysRevD.103.044038} {\bibfield  {journal} {\bibinfo
   {journal} {Phys. Rev. D}\ }\textbf {\bibinfo {volume} {103}},\ \bibinfo
  {pages} {044038} (\bibinfo {year} {2021})},\ \Eprint
  {https://arxiv.org/abs/2012.12918} {arXiv:2012.12918 [gr-qc]} \BibitemShut
  {NoStop}%
\bibitem [{\citenamefont {Brunello}\ \emph
  {et~al.}(2026{\natexlab{c}})\citenamefont {Brunello}, \citenamefont
  {De~Angelis}, \citenamefont {Kosower}, \citenamefont {Roiban},\ and\
  \citenamefont {Teng}}]{Brunello:2026gii}%
  \BibitemOpen
  \bibfield  {author} {\bibinfo {author} {\bibfnamefont {G.}~\bibnamefont
  {Brunello}}, \bibinfo {author} {\bibfnamefont {S.}~\bibnamefont
  {De~Angelis}}, \bibinfo {author} {\bibfnamefont {D.~A.}\ \bibnamefont
  {Kosower}}, \bibinfo {author} {\bibfnamefont {R.}~\bibnamefont {Roiban}},\
  and\ \bibinfo {author} {\bibfnamefont {F.}~\bibnamefont {Teng}},\ }\href@noop
  {} {\bibinfo {title} {{Scattering gravitational waveform at $G^4$ order in
  the small-velocity expansion}}} (\bibinfo {year} {2026}{\natexlab{c}}),\
  \Eprint {https://arxiv.org/abs/2612.18886} {arXiv:2612.18886 [hep-th]}
  \BibitemShut {NoStop}%
\bibitem [{\citenamefont {Bern}\ \emph
  {et~al.}(2026{\natexlab{b}})\citenamefont {Bern}, \citenamefont {Jackman},
  \citenamefont {Mansfield},\ and\ \citenamefont {Ruf}}]{Bern:2026oqp}%
  \BibitemOpen
  \bibfield  {author} {\bibinfo {author} {\bibfnamefont {Z.}~\bibnamefont
  {Bern}}, \bibinfo {author} {\bibfnamefont {A.}~\bibnamefont {Jackman}},
  \bibinfo {author} {\bibfnamefont {G.}~\bibnamefont {Mansfield}},\ and\
  \bibinfo {author} {\bibfnamefont {M.~S.}\ \bibnamefont {Ruf}},\ }\href@noop
  {} {\bibinfo {title} {{Classical Gravitational Scattering from the
  Ultraviolet and the Absence of Calabi-Yau Integrals in the Conservative
  Sector at $O(G^5)$}}} (\bibinfo {year} {2026}{\natexlab{b}}),\ \Eprint
  {https://arxiv.org/abs/2603.15383} {arXiv:2603.15383 [hep-th]} \BibitemShut
  {NoStop}%
\bibitem [{\citenamefont {Bern}\ \emph
  {et~al.}(2026{\natexlab{c}})\citenamefont {Bern}, \citenamefont {Roiban},
  \citenamefont {Ruf}, \citenamefont {Sergola}, \citenamefont {Smith},
  \citenamefont {Wilhelm},\ and\ \citenamefont {Zeng}}]{Bern:2026ygf}%
  \BibitemOpen
  \bibfield  {author} {\bibinfo {author} {\bibfnamefont {Z.}~\bibnamefont
  {Bern}}, \bibinfo {author} {\bibfnamefont {R.}~\bibnamefont {Roiban}},
  \bibinfo {author} {\bibfnamefont {M.~S.}\ \bibnamefont {Ruf}}, \bibinfo
  {author} {\bibfnamefont {M.}~\bibnamefont {Sergola}}, \bibinfo {author}
  {\bibfnamefont {S.}~\bibnamefont {Smith}}, \bibinfo {author} {\bibfnamefont
  {M.}~\bibnamefont {Wilhelm}},\ and\ \bibinfo {author} {\bibfnamefont
  {M.}~\bibnamefont {Zeng}},\ }\href@noop {} {\bibinfo {title} {{Binary Black
  Hole Dynamics at Fifth Order in Newton's Constant}}} (\bibinfo {year}
  {2026}{\natexlab{c}}),\ \Eprint {https://arxiv.org/abs/2612.21281}
  {arXiv:2612.21281 [hep-th]} \BibitemShut {NoStop}%
\bibitem [{\citenamefont {Monteiro}(2026{\natexlab{b}})}]{Monteiro:2026vgu}%
  \BibitemOpen
  \bibfield  {author} {\bibinfo {author} {\bibfnamefont {R.}~\bibnamefont
  {Monteiro}},\ }\href@noop {} {\bibinfo {title} {{Exact static two-body
  gravitational potential at second self-force order}}} (\bibinfo {year}
  {2026}{\natexlab{b}}),\ \Eprint {https://arxiv.org/abs/2612.38792}
  {arXiv:2612.38792 [gr-qc]} \BibitemShut {NoStop}%
\end{thebibliography}%
\end{document}